\documentclass[a4paper,fleqn]{cas-sc}
\usepackage[numbers,sort&compress]{natbib}
\usepackage{amsmath,amssymb}
\usepackage{graphicx}
\usepackage{booktabs}
\usepackage{multirow}
\usepackage{float}
\usepackage{subcaption}
\usepackage{comment}
\usepackage{tikz}
\usetikzlibrary{arrows.meta,positioning,calc,fit,backgrounds,shapes.geometric}

\ExplSyntaxOn
\cs_set:Npn \__make_tbl_caption:nn #1#2
{
  \l_tbl_align_tl
  \skip_vertical:N \l_tbl_abovecap_skip
  {\parbox{ \dimexpr(\l_tbl_width_dim)}
    {\centering\sffamily\small\textbf{\color{scolor}#1}\par#2\par\vskip4pt}}
  \skip_vertical:N \l_tbl_belowcap_skip
}
\ExplSyntaxOff

\begin{document}
\let\WriteBookmarks\relax
\def\floatpagepagefraction{1}
\def\textpagefraction{.001}

\shorttitle{Tolerance-constrained RL for AMR}
\shortauthors{Y. Tao et al.}

\title[mode = title]{Tolerance-constrained reinforcement learning for adaptive mesh refinement}

\author[1,2,3]{Yihan Tao}[orcid=0009-0009-9855-8072]
\ead{yihan.tao@rwth-aachen.de}
\affiliation[1]{organization={School of Aeronautics, Northwestern Polytechnical University},
            city={Xi'an},
            postcode={710072},
            country={China}}

\affiliation[2]{organization={International Joint Institute of Artificial Intelligence on Fluid Mechanics, Northwestern Polytechnical University},
             city={Xi'an},
             postcode={710072},
             country={China}}

\affiliation[3]{organization={National Key Laboratory of Aircraft Configuration Design, Northwestern Polytechnical University},
             city={Xi'an},
             postcode={710072},
             country={China}}

\author[4]{Miro Gondrum}[orcid=0000-0002-2796-6644]
\ead{m.gondrum@aia.rwth-aachen.de}
\affiliation[4]{organization={Chair of Fluid Mechanics and Institute of Aerodynamics, RWTH Aachen University},
            city={Aachen},
            country={Germany}}

\author[4]{Matthias Meinke}[orcid=0000-0003-4812-8495]
\ead{m.meinke@aia.rwth-aachen.de}

\author[1,2,3]{Jiaqing Kou}[orcid=0000-0002-0965-5404]
\cormark[1]
\ead{jqkou@nwpu.edu.cn}

\cortext[1]{Corresponding author}

\begin{abstract}
Adaptive mesh refinement (AMR) in flow solvers rests on sensor thresholds conventionally fixed from experience, although their optimal values change as the flow evolves. This work schedules these thresholds dynamically by tolerance-constrained reinforcement learning. A softplus barrier on the windowed drag error and a normalized mesh-cost term place the optimum at the coarsest schedule that meets a prescribed tolerance. The agent runs as a separate parallel program coupled non-intrusively to the production solver m-AIA, driving its lattice Boltzmann and compressible finite-volume discretizations. Three reinforcement-learning algorithms are compared against systematically tuned fixed-weight baselines on four cases. Proximal policy optimization (PPO) alone learns an actively modulating schedule in the cylinder and transonic cases by intermittent coarsening. At $Re=100$, it holds the tolerance over three times its trained horizon without violation. Its Reynolds generalization window ($Re\in[70,110]$) is predictable offline from the inherent accuracy of the underlying meshes. On a separated airfoil ($Re_c=1000$), only the most expensive fixed weight is compliant; beyond it, timing alone saves: $92\%$ against $7\%$ in-tolerance steps for a cheaper one. In the transonic case ($M=0.85$), tuned fixed weights crash the solver, always at the same location. The learned schedule alone completes the nine-condition Reynolds sweep with $13$--$19\%$ cell savings. Transferred zero-shot to an engineering-scale three-dimensional cylinder ($9.6$ million reference cells), it saves $53\%$ of cells without violation, undercutting the transferred optimal fixed weight in cells and wall time. Tolerance-constrained threshold scheduling thus qualifies learned AMR control for engineering-scale deployment.
\end{abstract}


\maketitle
\makeatletter
\gdef\@pdfauthor{Yihan Tao, Miro Gondrum, Matthias Meinke, Jiaqing Kou}
\gdef\@pdfsubject{Tolerance-constrained reinforcement learning for adaptive mesh refinement}
\makeatother

\section{Introduction}\label{sec:intro}

High-fidelity computational fluid dynamics (CFD) has become a routine design tool in aerospace, energy, and marine engineering, and its computational cost is dominated by mesh resolution~\citep{slotnick2014cfd,anderson1995computational}. For convection-dominated flows this cost is poorly spent on uniform meshes, because the discretization error concentrates in localized, evolving structures: vortices, shocks, and shear layers~\citep{lomax2001fundamentals}. Adaptive mesh refinement (AMR) exploits this localization, concentrating resolution where the flow demands it, and has become a standard route to reconciling accuracy with cost~\citep{berger1984adaptive,plewa2005adaptive}.

AMR is realized in three forms, distinguished by what they adapt. h-adaptation subdivides or merges cells where feature sensors flag the flow, is compatible with most discretizations, and is the form implemented in production finite-volume solvers such as OpenFOAM, Fluent, and SU2~\citep{weller1998openfoam,economon2016su2}. p-adaptation raises the local interpolation order on a fixed mesh, converging exponentially for smooth solutions but fragile at discontinuities~\citep{orszag1979spectral}. r-adaptation redistributes a fixed cell budget~\citep{brackbill1982adaptive,dwyer1980adaptive}. This work concerns threshold-driven h-adaptation, the form that large-scale solvers expose.

In practice, h-adaptation is governed by a small set of global parameters, chiefly the refinement strength of the marking thresholds and the adaptation interval. The two trade accuracy against cost on complementary axes: the strength decides how much of the domain is refined, the interval how promptly the mesh follows the flow. Conventionally, both are fixed in advance from experience and passed to the solver as constants; production AMR frameworks such as AMReX expose them as user-set inputs in exactly this form~\citep{zhang2019amrex}. Their optimal values, however, are not constant: refinement at the current time alters the subsequent flow evolution, which in turn changes the future mesh distribution and cost, so selecting these parameters is a temporally coupled sequential decision problem~\citep{yang2023reinforcement,keppens2003adaptive}. A fixed setting therefore cannot remain optimal as the flow evolves; what the task calls for is dynamic, closed-loop scheduling of the thresholds.

Machine learning offers a natural framework for such closed-loop decisions, and learned refinement control has become an active direction~\citep{brunton2020machine,kochkov2021machine}. The dominant line trains per-cell policies: Yang et al.~\citep{yang2023reinforcement} formulate AMR as a Markov decision process in which an agent makes refinement decisions cell by cell, Foucart et al.~\citep{foucart2023deep} extend such control to time-dependent local h-refinement, Freymuth et al.~\citep{freymuth2023swarm} treat each cell as an independent agent, and Obiols-Sales et al.~\citep{obiolssales2023adarnet} rank the required refinement level of each cell with an autoencoder. A second route learns the refinement criterion itself: Zhu et al.~\citep{zhu2025unstructured} mark cells by equation residuals of physics-informed network predictions~\citep{raissi2019physics}, and Kang et al.~\citep{kang2027residual} drive dynamic refinement of bluff-body wake flows with a heteroscedastic residual model. Closest to the present work, Huergo et al.~\citep{huergo2025reinforcement} schedule a global refinement strength by reinforcement learning (RL) in p-adaptation. Our own earlier study demonstrated the feasibility of this route at production scale: a PPO agent scheduling the refinement strength of the lattice Boltzmann solver used here delivered substantial mesh and wall-time savings at comparable accuracy on cylinder and airfoil benchmarks~\citep{tao2026rlamr}. Its reward, however, encoded accuracy and cost as a weighted sum, it trained a single algorithm on a single discretization, and the boundaries of its generalization were left unmapped. Beyond AMR, RL has matured in adjacent flow problems such as active control of the cylinder wake~\citep{rabault2019artificial,chen2022review} and navigation in simplified urban flows~\citep{tonti2025navigation}, with dedicated guidelines and platforms for its use in fluid mechanics now available~\citep{viquerat2022review,lagemann2026hydrogym}. Zero-shot generalization of trained policies is, at the same time, a recognized open problem in RL itself~\citep{kirk2023survey}, commonly attacked by randomizing the training conditions~\citep{tobin2017domain} or by explicit cross-domain transfer~\citep{yan2025crossdomain} rather than by charting where a fixed policy remains valid.

These studies establish the potential of learned refinement decisions, but four gaps separate them from large-scale CFD practice. First, most formulations are demonstrated on research codes or model problems; coupling with production parallel flow solvers, which must exchange observations and actions across solver partitions at every decision step, has rarely been addressed. Second, per-cell policies are trained and evaluated mainly on steady or simplified flows, whereas industrial h-adaptive simulations expose a small number of global parameters that must be scheduled as the flow evolves. Third, the accuracy--cost trade-off is typically encoded through hand-tuned reward weights whose choice is itself unprincipled, and the training cost of the coupled solver--agent loop is seldom quantified. Finally, whether a single trained policy generalizes across operating conditions, and where the boundaries of such generalization lie, remains largely unexamined.

The present work addresses these gaps by asking three questions that, to our knowledge, have not been answered jointly. First, \emph{how can the refinement strength be scheduled with an explicit accuracy guarantee}, rather than through an ad hoc accuracy--cost trade-off whose weighting itself becomes a tuning parameter? We answer this with a tolerance-constrained reward that encodes the engineering specification directly: stay within a prescribed drag-error tolerance at minimum mesh cost. Second, \emph{where are the generalization boundaries of a trained scheduling policy}, and can they be predicted before deployment? The answer comes from systematic zero-shot sweeps across Reynolds number and horizon length, together with transfer tests across geometry and across the spatial dimension and discretization of an engineering deployment. Third, \emph{does the learned saving itself transfer}? When the policy is pushed beyond its boundaries, does it fail toward cheap-but-wrong meshes or toward expensive-but-accurate ones? This question, which decides whether learned AMR control is deployable at all, is answered by transferring one two-dimensionally trained policy to a three-dimensional engineering configuration in which the flow itself remains spanwise invariant, so that the test isolates the numerical and deployment shift rather than a new flow regime.

The main contributions are as follows.
\begin{enumerate}
\item A \emph{tolerance-constrained reward} for mesh scheduling that combines a softplus accuracy barrier, a short error window, and a normalized cost term, placing the learned optimum at the coarsest schedule satisfying a prescribed error tolerance.
\item A \emph{solver-in-the-loop scheduling framework} built on the multiple-program multiple-data (MPMD) interface that \citet{lagemann2026hydrogym} first coupled to the production multiphysics solver m-AIA for flow control: one identical implementation drives the AMR modules of a lattice Boltzmann and a compressible finite-volume discretization, in two and three dimensions, at up to $128$ solver ranks.
\item A \emph{deterministic evaluation protocol} with horizons up to three times the trained length. Under it, a controlled three-algorithm comparison (PPO, DDPG, TD3, three seeds each) identifies PPO as the only algorithm to produce an actively modulating, tolerance-compliant schedule in the cylinder and transonic cases, while the off-policy methods either settle at the refine-everything corner or saturate; the airfoil case adds a healthy off-policy exception (Section~\ref{sec:naca}).
\item The \emph{accuracy-horizon effect}: training episodes must outlive the error incubation of coarse meshes, otherwise the learned policy collects cost savings whose accuracy cost materializes only after the episode ends; extending the episode from $10$ to $22$ actions reduces out-of-horizon tolerance violations from $25/50$ to $2/50$.
\item Two distinct \emph{generalization morphologies}, each benchmarked against systematically tuned fixed-weight baselines that prior RL--AMR studies do not run: in the incompressible case, a parametric window ($Re\in[70,110]$) set by the inherent accuracy of the underlying meshes and predictable offline; in the transonic case, an \emph{accuracy--economy--survival trilemma}, in which the learned schedule is the only one completing all nine sweep conditions.
\end{enumerate}

The remainder of the paper is organized as follows. Section~\ref{sec:method} describes the solver, the baseline AMR machinery, the tolerance-constrained decision process, the observation design, the algorithms, and the solver--agent coupling. Section~\ref{sec:case1} demonstrates the framework on the incompressible cylinder and derives the cost-lever criterion; Section~\ref{sec:sweep1} maps the trained policy's Reynolds generalization window. Section~\ref{sec:naca} escalates the framework to a separated airfoil over a three-level hierarchy, where the static compliance frontier collapses onto the refinement corner. Section~\ref{sec:case2} presents the transonic case with the accuracy-horizon effect, margin-based generalization, and a stability limit that the tolerance reward does not account for. Section~\ref{sec:case3} reports the engineering-scale dimensional transfer. Section~\ref{sec:discussion} synthesizes the findings and their limitations, and Section~\ref{sec:conclusions} concludes. Appendices collect solver and training settings with the multi-seed repetitions, the computational cost, the ablation evidence behind the reward safeguards, the signal-processing methods, the crash forensics, and a cross-geometry transfer study on a fluidic-pinball configuration.

\section{Methodology}\label{sec:method}

\subsection{CFD solver}\label{sec:solver}
m-AIA is a multiphysics solver framework developed by the Institute of Aerodynamics at RWTH Aachen University. It includes a mature Cartesian mesh-adaptation module for efficient flow simulation in complex geometries~\citep{maia2024}. This study uses the lattice Boltzmann method (LBM) and finite volume method (FVM) implemented in this framework for the numerical simulations.

\subsubsection{Lattice Boltzmann method}\label{sec:lbm}
The LBM is a numerical method based on a mesoscopic kinetic description, with the particle distribution function as its primary variable. It describes fluid evolution through the collision and streaming of particle distribution functions in a discrete velocity space and recovers the corresponding governing equations at the macroscopic scale~\citep{kruger2017lattice,chen1998lattice}. The continuous Boltzmann equation can be written as
\begin{equation}
\frac{\partial f}{\partial t} + \mathbf{v}\cdot\nabla f = \Omega(f),
\label{eq:boltzmann}
\end{equation}
where $f(\mathbf{x},\mathbf{v},t)$ is the particle distribution function at position $\mathbf{x}$, velocity $\mathbf{v}$, and time $t$, and $\Omega(f)$ is the collision operator that models changes in the particle distribution caused by molecular collisions. Applying a multiscale asymptotic expansion, such as the Chapman--Enskog expansion, to the continuous Boltzmann equation recovers the Navier--Stokes equations in the macroscopic limit, thereby linking the mesoscopic kinetic description to continuum fluid mechanics. Alternatively, discretizing the Boltzmann equation in velocity space and introducing the corresponding model simplifications yields the lattice Boltzmann equation~\citep{qian1992lattice}. Chapman--Enskog analysis likewise shows that the discrete model recovers the Navier--Stokes equations at the macroscopic scale. Its standard evolution is usually divided into collision and streaming steps, which can be written together as
\begin{equation}
f_i(\mathbf{x}+\mathbf{c}_i\Delta t,\ t+\Delta t)=f_i(\mathbf{x},t)+\Omega_i(f),
\label{eq:lbe}
\end{equation}
where $f_i$ is the particle distribution function in the $i$th discrete velocity direction, $\mathbf{c}_i$ is the corresponding discrete velocity, $\Delta t$ is the time step, and $\Omega_i$ is the discrete collision term in that direction. The two-dimensional nine-velocity (D2Q9) model is used for two-dimensional problems. The macroscopic density $\rho$ and velocity $\mathbf{u}$ are obtained from the low-order moments of the distribution function:
\begin{equation}
\rho=\sum_i f_i, \qquad \rho\mathbf{u}=\sum_i \mathbf{c}_i f_i.
\label{eq:moments}
\end{equation}
The m-AIA LBM solver implements several collision operators, including the single-relaxation-time BGK model, the multiple-relaxation-time MRT model, and cumulant- and entropy-based formulations. This study uses the classical Bhatnagar--Gross--Krook (BGK) single-relaxation-time model~\citep{bhatnagar1954model}. The model assumes that the particle distribution function relaxes toward the local equilibrium distribution $f_i^{\mathrm{eq}}$ at a uniform relaxation frequency $\omega_{\mathrm{BGK}}$, giving the collision term
\begin{equation}
\Omega_i=\omega_{\mathrm{BGK}}\left(f_i^{\mathrm{eq}}-f_i\right).
\label{eq:bgkcollision}
\end{equation}
In lattice units, the relaxation frequency $\omega_{\mathrm{BGK}}$ and effective kinematic viscosity $\nu_{\mathrm{eff}}$ satisfy
\begin{equation}
\omega_{\mathrm{BGK}}=\frac{\Delta t\, c_s^2}{\nu_{\mathrm{eff}}+\tfrac{1}{2}\Delta t\, c_s^2},
\label{eq:omegabgk}
\end{equation}
where $c_s$ is the lattice speed of sound. The equilibrium distribution function is generally expressed as a second-order Hermite expansion~\citep{shan2006kinetic}:
\begin{equation}
f_i^{\mathrm{eq}}=w_i\rho\left[1+\frac{\mathbf{c}_i\cdot\mathbf{u}}{c_s^2}+\frac{(\mathbf{c}_i\cdot\mathbf{u})^2}{2c_s^4}-\frac{\mathbf{u}\cdot\mathbf{u}}{2c_s^2}\right],
\label{eq:feq}
\end{equation}
where $w_i$ is the weight associated with the corresponding discrete velocity direction. Equation~\eqref{eq:feq} truncates the equilibrium distribution at the second order of the Hermite expansion, introducing a truncation error proportional to the square of the Mach number, namely $O(M^2)$, where $M$ is the Mach number~\citep{kruger2017lattice,nie2008galilean,marie2009comparison}. Consequently, this low-order, efficient velocity discretization limits the effective range of the model to low-Mach-number flows. A higher-order Hermite expansion can further reduce this truncation error and extend the method to higher Mach numbers, but at the cost of a larger velocity set and greater computational expense.

For numerical stability at higher Reynolds numbers, the cumulant-based collision model implemented in m-AIA can be selected. Unlike the BGK model, which uses a single relaxation frequency in distribution-function space, the cumulant model first transforms the distribution function into statistical cumulant space and then relaxes cumulants of different orders toward their equilibrium values at their respective relaxation frequencies. The post-collision cumulants can be written as
\begin{equation}
c_\alpha^{*}=c_\alpha+\omega_\alpha\left(c_\alpha^{\mathrm{eq}}-c_\alpha\right),
\label{eq:cumulant}
\end{equation}
where $c_\alpha$ and $c_\alpha^{\mathrm{eq}}$ are the $\alpha$th cumulant and its equilibrium value, respectively, and $\omega_\alpha$ is the corresponding relaxation frequency. Following Geier et al., all relaxation frequencies are set to 1 except the viscosity-controlling frequency, which is set to $\omega_{\mathrm{BGK}}$~\citep{geier2017cumulant}. This treatment improves stability in high-Reynolds-number flow simulations while maintaining consistency with the macroscopic viscosity parameters.

\subsubsection{Finite volume method}\label{sec:fvm}
The FVM is a numerical method based on macroscopic conservation laws, with conserved quantities such as mass, momentum, and energy as its primary variables. It solves the integral governing equations directly over discrete control volumes and updates the conserved variables within each cell by computing the convective and viscous fluxes across the control-volume faces, thereby strictly conserving mass, momentum, and energy at the discrete level~\citep{anderson1995computational,lomax2001fundamentals}. The m-AIA finite volume solver uses the compressible Navier--Stokes equations as its governing equations, whose integral form is
\begin{equation}
\frac{\partial}{\partial t}\int_{V} Q\,\mathrm{d}V+\oint_{\partial V}\left(\mathbf{F}_{c}-\mathbf{F}_{v}\right)\cdot\mathbf{n}\,\mathrm{d}S=0,
\label{eq:nsint}
\end{equation}
where $Q$ is the vector of conserved variables, $\mathbf{F}_{c}$ and $\mathbf{F}_{v}$ are the inviscid (convective) and viscous flux tensors, respectively, $V$ is the volume of the control volume, $\partial V$ is its boundary, and $\mathbf{n}$ is the outward unit normal to the boundary. For the two-dimensional problems considered here, the vector of conserved variables is
\begin{equation}
Q=\left(\rho,\ \rho u,\ \rho v,\ \rho E\right)^{\top},
\label{eq:consvars}
\end{equation}
where $\rho$ is the density, $u$ and $v$ are the two velocity components, and $E$ is the specific total energy. The solver uses the ideal-gas equation of state with the nondimensional convention $T=\gamma p/\rho$, where $\gamma$ is the specific-heat ratio and is set to 1.4 in this study. The pressure can therefore be recovered from the conserved variables as
\begin{equation}
p=(\gamma-1)\left[\rho E-\tfrac{1}{2}\rho|\mathbf{u}|^2\right], \qquad |\mathbf{u}|^2=u^2+v^2.
\label{eq:eos}
\end{equation}
The freestream conditions are uniquely determined from the Mach number $M$ through isentropic relations. Denoting the freestream temperature, density, and pressure by $T_\infty$, $\rho_\infty$, and $p_\infty$, respectively, gives
\begin{equation}
T_\infty=\frac{1}{1+\tfrac{1}{2}(\gamma-1)M^2}, \quad
\rho_\infty=T_\infty^{1/(\gamma-1)}, \quad
p_\infty=\frac{T_\infty^{\gamma/(\gamma-1)}}{\gamma}, \quad
u_\infty=M\,T_\infty^{1/2}.
\label{eq:freestream}
\end{equation}
On this basis, the Reynolds number $Re$, together with the reference length (the cylinder diameter $D$) and the freestream kinematic viscosity, determines the viscous scale throughout the domain, while the angle of attack $\alpha$ resolves the freestream velocity into the coordinate directions. Spatial discretization of Eq.~\eqref{eq:nsint} for each Cartesian control volume gives the semi-discrete form
\begin{equation}
V_c\frac{\mathrm{d}Q_c}{\mathrm{d}t}=-\sum_{\mathrm{faces}}\left(\mathbf{F}_{c}-\mathbf{F}_{v}\right)_f\cdot\mathbf{S}_f,
\label{eq:semidiscrete}
\end{equation}
where $Q_c$ is the cell-centered conserved variable and $\mathbf{S}_f=A_f\mathbf{n}_f$ is the area vector of face $f$, with $A_f$ denoting the face area. Equation~\eqref{eq:semidiscrete} states that the rate of change of the conserved quantity in a cell equals the sum of the net fluxes across its faces. The inviscid flux is computed using a vector flux-splitting scheme from the advection upstream splitting method (AUSM) family~\citep{liou1993flux}, which separates the interface flux into a mass-flux term associated with the convective velocity and a pressure term. At each interface, the speed of sound $a=\sqrt{\gamma p/\rho}$ and Mach number $M=u_n/a$, where $u_n$ is the face-normal velocity, are computed from the left and right cell states $(\cdot)_L$ and $(\cdot)_R$. The interface Mach number and mass flux are then defined as
\begin{equation}
M_{LR}=\tfrac{1}{2}(M_L+M_R),
\label{eq:mlr}
\end{equation}
\begin{equation}
\dot{m}=\tfrac{1}{2}\,M_{LR}\left[(\rho a)_L+(\rho a)_R\right]+\tfrac{1}{2}\,\left|M_{LR}\right|\left[(\rho a)_L-(\rho a)_R\right].
\label{eq:massflux}
\end{equation}
The interface pressure is linearly split using the upwind coefficient $\chi$:
\begin{equation}
p_{LR}=p_L\left[\tfrac{1}{2}+\chi M_L\right]^{+}+p_R\left[\tfrac{1}{2}-\chi M_R\right]^{+}.
\label{eq:psplit}
\end{equation}
The $|M_{LR}|$ term in Eq.~\eqref{eq:massflux} already incorporates the upwind effect of the convective component, whereas $\chi$ acts only on the pressure-splitting term in Eq.~\eqref{eq:psplit} and controls artificial pressure dissipation. When $\chi=0$, $p_{LR}$ is the arithmetic mean of the left and right pressures, corresponding to a purely central formulation without artificial dissipation. When $\chi>0$, an upwind bias is introduced and the dissipation increases accordingly. In m-AIA, the parameter upwindCoefficient, namely $\chi$, is activated only at hanging nodes (coarse--fine interfaces) in the adaptive mesh and remains inactive on uniform meshes. On a uniform mesh, the actual control for artificial dissipation in the pressure splitting is globalUpwindCoefficient, whose default value is 0. Both parameters are set to $0$ in the two-dimensional cases, giving the least-dissipative central AUSM formulation consistent with the low numerical dissipation required for laminar separated flows; the three-dimensional case retains the central splitting on uniform regions but uses $\chi=0.5$ at the coarse--fine interfaces for robustness (Table~\ref{tab:solverfv}).

To achieve second-order spatial accuracy, the cell-centered variables are extrapolated to the interface by MUSCL linear reconstruction to obtain the left and right interface states:
\begin{equation}
Q_f^{L}=Q_c+\tfrac{1}{2}\varphi(\nabla Q)\Delta x.
\label{eq:muscl}
\end{equation}
MUSCL reconstruction is a classical construction for second-order Godunov-type finite volume schemes~\citep{vanleer1979towards}.
Here $\nabla Q$ is the cell gradient, obtained by central differencing in uniform Cartesian regions and by least-squares reconstruction in cut-cell regions, and $\varphi$ is the limiter coefficient. m-AIA uses the Venkatakrishnan limiter~\citep{venkatakrishnan1995convergence} to suppress nonphysical oscillations generated by reconstruction near shocks and strong shear layers. The viscous flux comprises the deviatoric stress tensor $\tau$ of a Newtonian fluid under the Stokes hypothesis with bulk viscosity $\mu_B=0$, together with the Fourier heat flux $q$:
\begin{equation}
\tau_{ij}=\mu\left(\frac{\partial u_i}{\partial x_j}+\frac{\partial u_j}{\partial x_i}\right)-\frac{2}{3}\delta_{ij}\frac{\partial u_k}{\partial x_k},
\label{eq:stress}
\end{equation}
\begin{equation}
q=-\frac{\lambda}{Pr\,(\gamma-1)}\frac{\partial T}{\partial x}, \qquad
\mu=\frac{T^{3/2}\left(1+S/T_0\right)}{T+S/T_0}.
\label{eq:sutherland}
\end{equation}
Sutherland's law is a widely used temperature-dependent transport-property model in compressible-flow computations~\citep{anderson1995computational}.
Here $\mu$ and $\lambda$ are the dynamic viscosity and thermal conductivity, respectively, and both follow Sutherland's law, where $S$ is the Sutherland constant and $T_0$ is the reference temperature. The Prandtl number $Pr$ is set to 0.72. The viscous flux is discretized at the interface using a five-point central scheme in two dimensions (three-point in the three-dimensional case, Table~\ref{tab:solverfv}), and the required gradients reuse the same cell slopes as Eq.~\eqref{eq:muscl}.

Time integration uses an explicit low-storage (2N-storage) Runge--Kutta method with the following five-stage, formally second-order update:
\begin{equation}
Q^{(k)}=Q^{n}-\alpha_k\Delta t\,\frac{1}{V_c}\sum_{\mathrm{faces}}\left(\mathbf{F}_{c}-\mathbf{F}_{v}\right)_f\cdot\mathbf{S}_f, \qquad k=1,\dots,5.
\label{eq:rk}
\end{equation}
The low-storage explicit Runge--Kutta scheme and its stability analysis are described by Kennedy et al.~\citep{kennedy2000lowstorage}.
The stage coefficients $\alpha_k$ are case-dependent (Table~\ref{tab:solverfv}), with $Q^{(0)}=Q^n$ and $Q^{n+1}=Q^{(5)}$. The linear stability range of the scheme depends on the spatial discretization and the spectral properties of the discrete operator; the per-case CFL numbers ($0.25$--$1$, Table~\ref{tab:solverfv}) lie within this range. The time step is determined adaptively from the directional CFL condition, taking the global minimum over all cells and processes:
\begin{equation}
\Delta t=\min_{d}\frac{CFL\cdot\Delta x}{|u_d|+a}, \qquad a=\sqrt{\gamma p/\rho},
\label{eq:cfl}
\end{equation}
where $a$ is the local speed of sound, $\Delta x$ is the cell width, and $d$ spans all coordinate directions.

\subsection{Baseline AMR method}\label{sec:amr}
The m-AIA AMR module uses an octree-based, cell-wise h-adaptation method that dynamically adjusts the local mesh resolution in complex geometries while providing strong numerical stability and parallel scalability. This type of hierarchical local refinement and error-driven mesh organization can be traced to classical local mesh-refinement methods~\citep{berger1984adaptive,berger1989local,babuska1978posteriori}. Unlike block-structured AMR, which uniformly refines an entire block, m-AIA uses the cell as the smallest unit of operation and subdivides or merges individual cells according to local flow features. The mesh is organized and stored using a quadtree in two dimensions or an octree in three dimensions~\citep{khokhlov1998fully,macneice2000paramesh,burstedde2011p4est}. Each cell stores the indices of its parent, children, and neighbors, together with its mesh level and coordinates. If the side length of a root cell at level 0 is $L_0$, the side length of a cell at level $l$ is
\begin{equation}
\Delta x_l=L_0/2^{\,l}.
\label{eq:dxlevel}
\end{equation}
In practice, the mesh is first generated up to a uniform base level $l_{\min}$, which serves as the background mesh; the adaptation module then refines or coarsens cells between $l_{\min}$ and a prescribed ceiling $l_{\max}$ according to local flow features, while a graded-tree constraint limits the level difference between face-sharing neighbors to one so that every coarse--fine interface consists of regular hanging nodes.

\paragraph{Sensor indicators}
Adaptive refinement is driven by physical sensors evaluated on all leaf cells. Continuous sensors combine a local feature-detection quantity with a level-dependent length weighting. For the vorticity sensor used throughout this study, the indicator of cell $i$ at level $l_i$ reads in two dimensions
\begin{equation}
\tau_i^{\omega}=\left|\frac{\partial v}{\partial x}-\frac{\partial u}{\partial y}\right|_i\,\Delta x_{l,i}^{3/2},
\label{eq:vortsensor}
\end{equation}
with the corresponding vorticity-magnitude form in three dimensions. The derivative sensor applies the same construction to the gradient magnitude of an arbitrary primitive variable $\phi$,
\begin{equation}
\tau_i^{\phi}=\left|\nabla\phi\right|_i\,\Delta x_{l,i}^{3/2},
\label{eq:derivsensor}
\end{equation}
and is used here with $\phi=p$ as a pressure-gradient (shock) sensor in the transonic case. The required first derivatives reuse the cell slopes of the MUSCL reconstruction in Eq.~\eqref{eq:muscl}, so sensor evaluation adds no additional gradient computations. The factor $\Delta x^{3/2}$ biases the indicator toward coarse cells carrying strong gradients: for a fixed feature strength, a cell that has already been refined returns a smaller indicator, which drives the marking toward an equidistribution of the scale-weighted feature content rather than refining the same structure indefinitely.

\paragraph{RMS normalization and weighted thresholds}
Because the magnitude of $\tau$ depends on the flow regime and the sensor type, the marking thresholds are renormalized by the instantaneous global root mean square of each sensor field,
\begin{equation}
\sigma_s=\sqrt{\frac{1}{N_s}\sum_{i=1}^{N_s}\left(\tau_i^{s}\right)^{2}},
\label{eq:rms}
\end{equation}
where $N_s$ is the number of cells flagged by sensor $s$ and the sum is reduced across all MPI ranks. The refinement and coarsening thresholds of sensor $s$ are then
\begin{equation}
T_s^{+}=w_s\,\sigma_s,
\qquad
T_s^{-}=\beta\,T_s^{+},\qquad \beta=0.2,
\label{eq:thresholds}
\end{equation}
where $w_s>0$ is the user-defined sensor refinement weight and $\beta$ is the coarsening ratio. The weight $w_s$ is the single global knob of the method: lowering $w_s$ lowers the marking threshold and refines a larger fraction of the domain, whereas raising $w_s$ concentrates the fine cells on the strongest features. The band $T_s^{-}<\tau<T_s^{+}$ acts as a hysteresis zone in which cells keep their current level, which prevents refine--coarsen limit cycles for cells whose indicator fluctuates near the threshold. Since $\sigma_s$ is recomputed at every adaptation call, the criterion is invariant to a uniform multiplicative rescaling of the sensor field; it is precisely this weight vector $\mathbf{w}=(w_1,\dots,w_S)$ that the reinforcement-learning agent schedules dynamically in this work (Section~\ref{sec:mdp}).

\paragraph{Marking logic}
A leaf cell $i$ at level $l_i$ is marked for refinement if any continuous sensor exceeds its refinement threshold,
\begin{equation}
R_i=\bigvee_{s}\left[\tau_i^{s}>T_s^{+}\right]\ \wedge\ \left(l_i<l_{\max}\right),
\label{eq:refinemark}
\end{equation}
whereas a parent cell $p$ at level $l_p\ge l_{\min}$ is coarsened only if all sensors on all of its children lie below the coarsening threshold,
\begin{equation}
C_p=\bigwedge_{c\,\in\,\mathrm{children}(p)}\ \bigwedge_{s}\left[\tau_c^{s}<T_s^{-}\right],
\label{eq:coarsenmark}
\end{equation}
i.e., refinement follows an OR rule and coarsening an AND rule, so that high resolution is retained wherever at least one sensor still detects a feature. Discrete sensors, such as the interface sensor that maintains a fixed refinement band of prescribed level around solid walls, bypass the threshold mechanism and force refinement of the flagged cells regardless of the continuous sensors. After marking, a consistency sweep fills isolated refinement holes and enforces the graded-tree constraint, and a global cell budget caps the total number of refined cells.

\paragraph{Refinement and coarsening operators}
When a cell at level $l$ is subdivided, the conservative state of each new child $c$ is initialized by a slope-limited linear prolongation from its parent,
\begin{equation}
Q_c=Q_p+\sum_{d=1}^{n_{\mathrm{dim}}} s_{c,d}\,\frac{\Delta x_{l+1}}{2}\,\frac{\partial Q}{\partial x_d}\bigg|_p,
\label{eq:prolongation}
\end{equation}
where $s_{c,d}\in\{-1,+1\}$ encodes the child octant and the conservative slopes are obtained from the same reconstruction as Eq.~\eqref{eq:muscl}; the prolongation preserves the parent mean and hence discrete conservation while providing second-order accurate child states. Conversely, when the children of a parent cell are removed, the parent state is restored by a volume-weighted restriction,
\begin{equation}
Q_p=\frac{\sum_{c} V_c\,Q_c}{\sum_{c} V_c},
\label{eq:restriction}
\end{equation}
which is exactly conservative, including for the cut cells intersected by embedded boundaries, where $V_c$ denotes the actual (cut) cell volume.

For the lattice Boltzmann solver the refinement operator is not a prolongation of conserved variables but an interpolation of the distribution functions at the coarse--fine interface, with the non-equilibrium part rescaled to preserve viscosity. m-AIA uses the hierarchically refined LB scheme of Eitel-Amor et al.~\citep{eitel2013lattice}, with the non-equilibrium rescaling of Dupuis and Chopard~\citep{dupuis2003theory}; coarsening applies the inverse operation. The marking, grading, and adaptation-interval logic above is shared by both discretizations.

\paragraph{Adaptation interval}
The complete marking--refine--coarsen cycle is triggered every $N_{\mathrm{adapt}}$ solver steps. Each call evaluates the sensors on the current solution, recomputes $\sigma_s$, applies Eqs.~\eqref{eq:thresholds}--\eqref{eq:coarsenmark}, executes the tree operations with the operators \eqref{eq:prolongation}--\eqref{eq:restriction}, and finally rebalances the cell load across MPI ranks by a space-filling-curve repartition. All quantities entering the criterion are therefore refreshed at every adaptation call, and the only persistent user inputs are the sensor set, the weight vector $\mathbf{w}$, the level bounds $(l_{\min},l_{\max})$, and the adaptation interval $N_{\mathrm{adapt}}$. In conventional practice $\mathbf{w}$ is fixed in advance from experience; the present work replaces this static choice by a learned closed-loop schedule.

\subsection{Tolerance-constrained Markov decision process}\label{sec:mdp}
Scheduling the sensor weights closes a loop around the adaptation module of Section~\ref{sec:amr}: the mesh influences the solution, the solution determines the sensor fields, and the agent resets the thresholds that convert those fields into mesh operations. We formalize this loop as a partially observable Markov decision process. An episode spans a fixed physical window of the developed flow. At each decision step $t$ the agent receives an observation $o_t$ (Section~\ref{sec:obs}), selects an action $a_t$, and the solver then advances $N_{\mathrm{sub}}$ time steps under the resulting weights, executing $N_{\mathrm{sub}}/N_{\mathrm{adapt}}$ adaptation calls, before the next decision. In the incompressible case one actuation covers $N_{\mathrm{sub}}=400$ solver steps with $N_{\mathrm{adapt}}=100$, i.e., four complete mesh-update cycles per action, so a decision acts on the adaptation schedule rather than on individual cell operations.

\paragraph{Action space}
The raw action is a bounded vector $a_t\in[-1,1]^{n_a}$ mapped affinely onto the sensor weights of Eq.~\eqref{eq:thresholds}. The incompressible case controls the single vorticity-sensor weight,
\begin{equation}
w_t = 2 + a_t \in [1,3],
\label{eq:actionmap}
\end{equation}
while the discrete interface sensor that protects the near-wall band bypasses the agent entirely, so the policy can redistribute wake resolution but cannot strip the boundary layer. The transonic case (Section~\ref{sec:case2}) exposes both continuous sensors, $\mathbf{w}_t=(w_\omega,w_p)_t = 3 + 2\,a_t \in [1,5]^2$, supplemented by a slew limiter $\lVert \mathbf{w}_t-\mathbf{w}_{t-1}\rVert_\infty \le 0.5$ that prevents threshold jumps from re-meshing large domain fractions within a single actuation. A side effect of this limiter on saturated exploration noise is analyzed in Section~\ref{sec:case2}.

\begin{figure}[pos=H]
\centering
\includegraphics{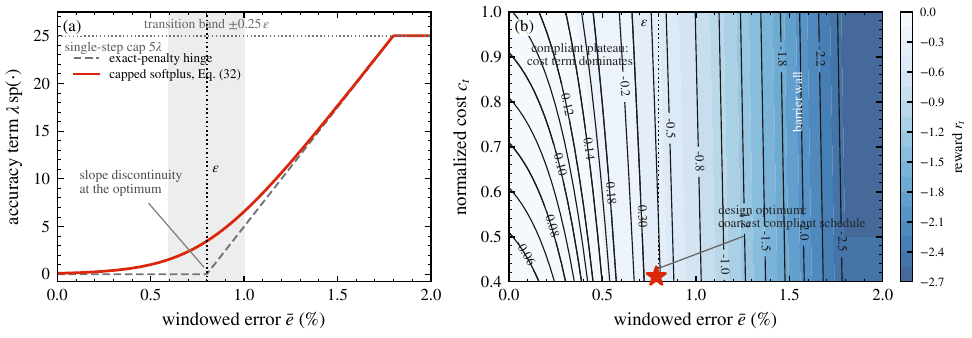}
\caption{The tolerance-constrained reward of Eq.~\eqref{eq:reward}. (a)~Accuracy term: the capped softplus barrier compared with the exact-penalty hard hinge it replaces (Appendix~\ref{app:run3}); the shaded band marks the $\pm0.25\,\varepsilon$ transition width, the dotted line the single-step cap. (b)~Iso-reward contours over the (windowed error, normalized cost) plane: inside the tolerance the cost term dominates and the contours stay nearly flat; near the tolerance they bend over within the transition band and steepen into the near-vertical barrier wall. The design optimum (star) is the coarsest compliant schedule at the plateau edge.}
\label{fig:reward}
\end{figure}

\paragraph{Tolerance-constrained reward}
The accuracy target is formulated as a constraint rather than a trade-off. Let $C_D(t)$ be the instantaneous drag coefficient on the adapted mesh and $C_D^{\mathrm{ref}}(t)$ the time-aligned value of a precomputed uniformly refined reference run at the ceiling level $l_{\max}$; the per-step relative error and its short moving average are
\begin{equation}
e_t=\frac{\lvert C_D(t)-C_D^{\mathrm{ref}}(t)\rvert}{C_D^{\mathrm{ref}}(t)},
\qquad
\bar e_t=\frac{1}{3}\sum_{k=0}^{2} e_{t-k},
\label{eq:error}
\end{equation}
where the three-step window suppresses the error spikes injected by individual adaptation calls and by vortex-shedding phase noise, which otherwise consume a large fraction of the tolerance budget. With the mesh cost $c_t=N_{\mathrm{cells}}(t)/N_{\mathrm{cells}}(0)$ normalized by the initial adapted mesh, the reward reads
\begin{equation}
r_t=-\frac{1}{10}\Bigl[\lambda\,\min\!\Bigl(\mathrm{sp}\Bigl(\tfrac{\bar e_t-\varepsilon}{0.25\,\varepsilon}\Bigr),\,5\Bigr)+\mu\,c_t\Bigr],
\qquad \mathrm{sp}(x)=\ln\!\left(1+e^{x}\right),
\label{eq:reward}
\end{equation}
with tolerance $\varepsilon=0.8\%$, barrier gain $\lambda=5$, and cost gain $\mu=1$. Inside the tolerance the barrier term is nearly flat and the agent purely minimizes the cell count; beyond it the softplus penalty grows steeply, so the intended optimum is the \emph{plateau edge}: the coarsest mesh schedule that still satisfies the constraint (Figure~\ref{fig:reward}). Each ingredient of Eq.~\eqref{eq:reward} is a safeguard that policy-gradient training requires under a constraint-type reward. An exact-penalty hinge $\max(0,\bar e_t-\varepsilon)$ would place a slope discontinuity of magnitude $\lambda/\varepsilon$ exactly at the optimum the policy is meant to converge to. Since the measured error carries a noise floor that nearly touches the tolerance, the reward gradient would then switch discontinuously under noise, and the constraint boundary would become a limit-cycle attractor. The softplus of width $0.25\,\varepsilon$ keeps the position of the barrier but makes its gradient Lipschitz continuous. The cap at $5$ bounds the single-step penalty so that an isolated error outlier cannot dominate the advantage estimates, and the global divisor rescales the per-step dynamic range to $O(1)$ critic targets. Because the lattice Boltzmann time step scales with the cell size, the per-cell work per unit physical time is not uniform across refinement levels; $c_t$ is therefore a mesh-state proxy, and measured wall times are reported separately where the distinction matters (Sections~\ref{sec:case1} and \ref{sec:case3}, Appendix~\ref{app:cost}). Appendix~\ref{app:run3} validates each safeguard by ablation: a training run with the unsafeguarded variant exhibits exactly the failure modes anticipated here.

\paragraph{Learning objective}
The construction of the observation vector $o_t$ from probe measurements and mesh-state scalars is deferred to Section~\ref{sec:obs}. Given $o_t$, the agent seeks a policy $\pi(a_t\mid o_t)$ that maximizes the expected discounted return over the episode horizon,
\begin{equation}
J(\pi)=\mathbb{E}_{\pi}\Bigl[\sum_{t=0}^{H-1}\gamma^{\,t}\,r_t\Bigr],
\qquad H=25,\quad \gamma=0.99,
\label{eq:objective}
\end{equation}
where the expectation runs over the exploration noise during training only: the environment transition (the solver advancing $N_{\mathrm{sub}}$ steps from a fixed restart snapshot under the weights $w_t$) is deterministic, so all stochasticity in the trained system stems from the policy itself. The deterministic evaluation protocol of Section~\ref{sec:algo} exploits this property.

\subsection{Observations and normalization}\label{sec:obs}
The agent observes the flow only through a sparse probe array, and the placement of this array is itself automated. Hand-placed probe boxes, the common practice in flow-control RL, encode the designer's prior about where the dynamics live; that prior is case-specific, silently suboptimal, and must be re-invented for every new configuration. We instead derive the probe layout directly from the physics of each case by a POD-based sparse sensor-placement procedure in the spirit of data-driven sensing~\citep{manohar2018data,drmac2016qdeim}. The procedure is executed once per case as an offline preprocessing step, on the same reference run that already provides $C_D^{\mathrm{ref}}$ in Eq.~\eqref{eq:error}. The procedure requires no manual coordinates at all: one and the same script generated the layouts for the incompressible cylinder, the transonic cylinder, and the fluidic-pinball transfer case of this paper. The incompressible case uses $35$ probes recording both velocity components, giving $70$ flow signals per decision step; the transonic case uses its own array described in Section~\ref{sec:case2}.

\begin{figure}[pos=t]
\centering
\includegraphics{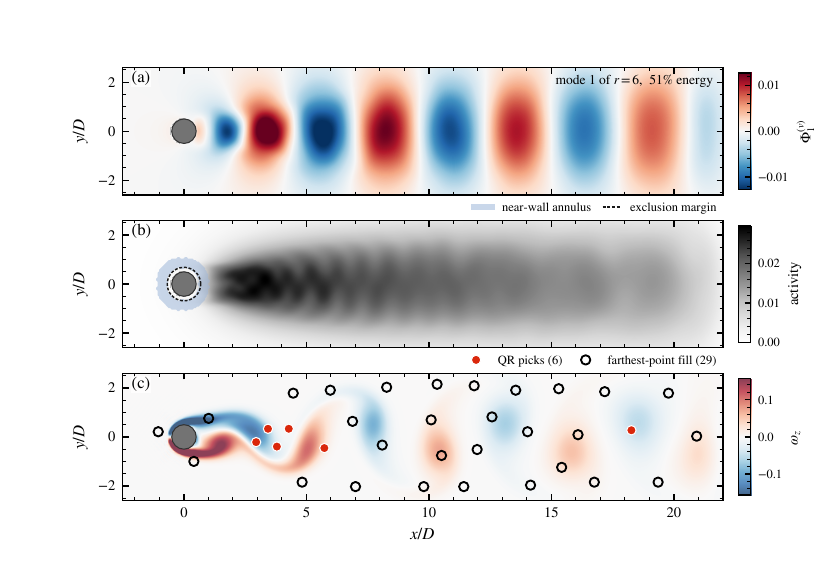}
\caption{Automated probe placement for the incompressible case (Section~\ref{sec:obs}). (a)~Leading POD mode of the transverse velocity from the snapshots of the uniformly refined reference run: the vortex-shedding structure, carrying $51\%$ of the fluctuation energy ($r=6$ modes retain $99\%$). (b)~Temporal activity (gray) with the wall gating: the hard exclusion margin of three cell widths around the solid (dashed) and the near-wall annulus merged back into the candidate pool (shaded). (c)~The resulting frozen array of $n_p=35$ probes on an instantaneous vorticity snapshot: the first $r$ probes are QR pivots on the mode subspace (filled), the remainder farthest-point fill (open).}
\label{fig:probes}
\end{figure}

\paragraph{POD--QR placement}
From $T$ velocity snapshots of the uniformly refined reference run, a fluctuation matrix $\mathbf{F}\in\mathbb{R}^{2N\times T}$ is assembled by stacking both velocity components of all $N$ cells and subtracting the temporal mean. Its economy-size singular value decomposition $\mathbf{F}=\boldsymbol{\Phi}\boldsymbol{\Sigma}\mathbf{V}^{\mathsf T}$ yields the POD modes, truncated at the data-driven rank
\begin{equation}
r=\min\Bigl\{k:\ \textstyle\sum_{j\le k}\sigma_j^2 \ge 0.99 \sum_{j}\sigma_j^2 \Bigr\},
\label{eq:podrank}
\end{equation}
so that the retained modes capture the energetically dominant coherent structures (the shedding modes in the unsteady cases) without a tunable cutoff. Each candidate cell $i$ is assigned the feature row $\mathbf{g}_i=\bigl[\Phi^u_{i,1},\dots,\Phi^u_{i,r},\,\Phi^v_{i,1},\dots,\Phi^v_{i,r}\bigr]\in\mathbb{R}^{2r}$ collecting its amplitude in every retained mode of both components. The first $r$ probes are then selected by a greedy column-pivoted QR factorization of the candidate feature matrix,
\begin{equation}
\mathbf{G}^{\mathsf T}\boldsymbol{\Pi}=\mathbf{Q}\mathbf{R},
\label{eq:qrpivot}
\end{equation}
whose pivot order $\boldsymbol{\Pi}$ picks, at each step, the cell that maximizes the conditioning of the sensed mode subspace, the near-optimal sparse-sensing heuristic of \citet{manohar2018data}. The remaining probes are added by a deterministic farthest-point rule that maximizes the minimum pairwise distance within the candidate region. The two stages are complementary: the QR picks guarantee that the leading dynamics are observable through a well-conditioned measurement matrix, while the max--min fill spreads the residual probe budget over the active region. The fill thereby hedges the layout against POD truncation error and against the regime shifts the agent itself induces when it re-meshes the flow.

\paragraph{Mesh- and geometry-aware gating}
Because the probes are evaluated on an \emph{adapting} mesh around an embedded geometry, the candidate set is gated by three constraints before selection. First, cells whose temporal activity $\bigl(\mathrm{var}(u)+\mathrm{var}(v)\bigr)^{1/2}$ falls below a fixed fraction of the domain maximum are discarded, confining the probes to the dynamically active wake instead of the quiescent far field. Second, a hard exclusion margin of three cell widths around every solid is enforced: near-wall cells are cut cells whose interpolation stencils change as the agent re-meshes, so a probe inside this band would couple its observation noise to the action itself. Third, a near-wall annulus outside that margin is merged back into the candidate pool regardless of the activity gate, so that boundary-layer information remains observable even when the activity criterion alone would favor the wake. The same gating transferred unchanged to the pinball geometry, where only two probes required displacement out of the enlarged solid region. The layout machinery, like the policy it feeds, is case-agnostic. Probe sets are generated once per case and then frozen for all algorithms, seeds, and evaluation runs; Figure~\ref{fig:probes} shows the three stages for the incompressible case.

\paragraph{Observation vector, augmentation, and normalization}
Flow probes alone, however, render the tolerance task strongly partially observable: the reward of Eq.~\eqref{eq:reward} depends on the mesh state and on the accumulated error history, neither of which is encoded in instantaneous velocity samples. The observation is therefore augmented by a small set of $O(1)$ state scalars exposed by the environment, and the full vector presented to the policy reads
\begin{equation}
o_t=\mathcal{N}\Bigl[\,
u(\mathbf{x}_1,t),\,v(\mathbf{x}_1,t),\,\dots,\,u(\mathbf{x}_{n_p},t),\,v(\mathbf{x}_{n_p},t),\;
a_{t-1},\;
5\,(c_t-1),\;
\tfrac{1}{3}\min\!\bigl(\bar e_t/\varepsilon,\,6\bigr)
\,\Bigr]\in\mathbb{R}^{2n_p+3},
\label{eq:obsvec}
\end{equation}
where $\mathbf{x}_1,\dots,\mathbf{x}_{n_p}$ are the probe locations selected above ($n_p=35$, hence $o_t\in\mathbb{R}^{73}$, in the incompressible case; the two-action transonic case appends both previous actions). The trailing scalars (previous action, cell ratio, and windowed error against the tolerance) are exactly the quantities the reward of Eq.~\eqref{eq:reward} depends on. They are pre-scaled to $O(1)$ by construction: a cell-count deviation of $\pm20\%$ and a windowed error at the tolerance edge map to $\pm1$ and $1/3$, respectively. This augmentation closes the loop between the reward definition and the information available to the policy; removing it degrades every algorithm tested, since the agent can no longer distinguish a cheap compliant mesh from an expensive one at an identical flow phase.

The operator $\mathcal{N}[\cdot]$ in Eq.~\eqref{eq:obsvec} normalizes every channel by fixed per-channel means and standard deviations computed offline from the reference chain (identity entries for the pre-scaled scalar block), stored alongside the probe coordinates, and treated as part of the model checkpoint. Keeping the normalization frozen, rather than running-estimated, makes deterministic evaluations exactly reproducible and is essential for the transfer experiments reported later. A policy moved to a new Reynolds number or a new geometry must be paired with its training-time normalization, otherwise the observation distribution shift is conflated with the physics shift one is trying to measure.

\subsection{Algorithms and deterministic evaluation protocol}\label{sec:algo}

\begin{figure}[pos=b]
\centering
\includegraphics{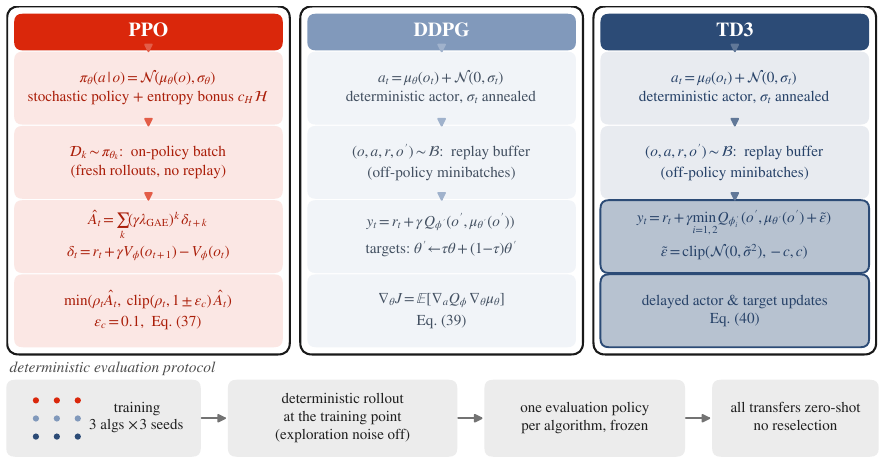}
\caption{The three actor--critic algorithms and the evaluation protocol of Section~\ref{sec:algo}. Top: update structure of PPO, DDPG, and TD3 under the identical reward, observation, and actuation interface; the TD3 safeguards over DDPG (twin critics with the $\min$ target, delayed actor updates, target-policy smoothing) are highlighted. Bottom: the deterministic evaluation protocol, in which each algorithm is trained with three seeds, evaluated deterministically at the training point, and represented by one frozen policy in every subsequent transfer.}
\label{fig:algos}
\end{figure}

Three model-free actor--critic algorithms are trained on the identical interface: PPO as the on-policy baseline, and DDPG and TD3 as off-policy deterministic-policy methods. All agents share the same observation, action, and reward definitions, the same multilayer-perceptron backbone ($2\times256$ units, Mish activations), and the same episode budget; algorithm-specific hyperparameters are listed in Appendix~\ref{app:settings}. Using three optimizers of different exploration character on one fixed task is deliberate: several of the findings reported later (degenerate optima, saturation pathologies, unsafe transfer) are properties of the algorithm--reward interaction rather than of the task alone. Only a controlled comparison can attribute them. Figure~\ref{fig:algos} summarizes the three update structures and the common deterministic evaluation protocol.

\paragraph{PPO}
Proximal policy optimization~\citep{schulman2017proximal} maintains a stochastic Gaussian policy $\pi_\theta(a_t\mid o_t)$ whose mean and (state-dependent) standard deviation are network outputs, squashed onto the action bounds. After each batch of experience collected under the previous parameters $\theta_{\mathrm{old}}$, the policy is updated by maximizing the clipped surrogate
\begin{equation}
L^{\mathrm{CLIP}}(\theta)=\mathbb{E}_t\Bigl[\min\bigl(\rho_t(\theta)\,\hat A_t,\;
\mathrm{clip}\bigl(\rho_t(\theta),\,1-\epsilon_c,\,1+\epsilon_c\bigr)\,\hat A_t\bigr)\Bigr]
+ c_H\,\mathbb{E}_t\bigl[\mathcal{H}[\pi_\theta](o_t)\bigr],
\qquad
\rho_t(\theta)=\frac{\pi_\theta(a_t\mid o_t)}{\pi_{\theta_{\mathrm{old}}}(a_t\mid o_t)},
\label{eq:ppoclip}
\end{equation}
where the clipping radius $\epsilon_c=0.1$ bounds the per-update policy shift, the entropy bonus $c_H\,\mathcal{H}$ sustains exploration, and the advantage estimates $\hat A_t$ are computed by generalized advantage estimation~\citep{schulman2015high} with $\lambda_{\mathrm{GAE}}=0.97$,
\begin{equation}
\hat A_t=\sum_{k=0}^{H-1-t}(\gamma\lambda_{\mathrm{GAE}})^{k}\,\delta_{t+k},
\qquad
\delta_t=r_t+\gamma V_\phi(o_{t+1})-V_\phi(o_t),
\label{eq:gae}
\end{equation}
with a learned value function $V_\phi$ trained on the same batches. Because one batch equals one episode in our protocol, every PPO update sees exactly one traversal of the physical window. Exploration is intrinsic to the stochastic policy; a structural lower bound on the policy standard deviation prevents premature collapse, and the entropy coefficient is kept small ($c_H=0.01$) so that the bonus cannot inflate the variance unboundedly.

\paragraph{DDPG}
Deep deterministic policy gradient~\citep{lillicrap2016continuous} learns a deterministic actor $a_t=\mu_\theta(o_t)$ together with a critic $Q_\phi(o_t,a_t)$ from a replay buffer of past transitions. The critic regresses onto the bootstrapped target built from slowly updated target networks $(\mu_{\theta'},Q_{\phi'})$,
\begin{equation}
y_t=r_t+\gamma\,Q_{\phi'}\bigl(o_{t+1},\,\mu_{\theta'}(o_{t+1})\bigr),
\qquad
\nabla_\theta J \approx \mathbb{E}\bigl[\nabla_a Q_\phi(o_t,a)\big|_{a=\mu_\theta(o_t)}\,\nabla_\theta\mu_\theta(o_t)\bigr],
\label{eq:ddpg}
\end{equation}
where the second expression is the deterministic policy gradient used for the actor, and the target networks track the online ones by Polyak averaging $\theta'\leftarrow\tau\theta+(1-\tau)\theta'$. Exploration is extrinsic: zero-mean Gaussian noise is added to $\mu_\theta(o_t)$ during data collection, with a standard deviation annealed linearly over the training budget. DDPG's known weakness is critic overestimation: the single critic's errors are propagated through the $\max$-like bootstrap and then exploited by the actor. This weakness is directly visible in the saturation pathologies reported later.

\paragraph{TD3}
Twin-delayed DDPG~\citep{fujimoto2018addressing} retains the DDPG architecture but adds three stabilizers aimed precisely at that overestimation. Two independent critics are trained and the smaller prediction forms the target (clipped double-$Q$ learning); the target action is smoothed by clipped noise so that the critic cannot exploit narrow spurious peaks; and the actor (plus target networks) is updated only every other critic update,
\begin{equation}
y_t=r_t+\gamma\,\min_{i=1,2}\,Q_{\phi_i'}\bigl(o_{t+1},\,\mu_{\theta'}(o_{t+1})+\tilde\epsilon\bigr),
\qquad
\tilde\epsilon=\mathrm{clip}\bigl(\mathcal{N}(0,\tilde\sigma^2),\,-c,\,c\bigr),
\label{eq:td3}
\end{equation}
with $\tilde\sigma=0.2$ and $c=0.5$ in units of the normalized action. Exploration noise is annealed as for DDPG. In the experiments that follow, the TD3--DDPG pair thus acts as a controlled ablation of the overestimation safeguards, while the TD3--PPO pair contrasts deterministic replay-based learning against on-policy stochastic optimization under one identical tolerance task.

\paragraph{Episode protocol}
Each episode is executed as an independent MPMD launch coupling one Python rank to the parallel solver. The solver restarts every episode from a single frozen snapshot of the statistically developed flow, with the mesh reset to the same baseline-adapted state, so that episodes differ only through the agent's actions and all learning signal stems from the mesh schedule rather than from drifting initial conditions. The network weights, optimizers, replay buffer, and the target networks of the off-policy methods persist across episodes through a checkpoint that is written after every episode. A crashed episode is simply discarded and training resumes from the last checkpoint, which makes multi-day training runs robust to isolated solver failures. Because the initial state is identical in every episode, the random-number state is advanced with the training progress and decorrelated across restarts. A fixed seed would otherwise replay an identical exploration sequence onto the identical initial condition and silently collapse the effective sample diversity.

\paragraph{Deterministic evaluation}
Training-time returns are not comparable across algorithms: PPO's return includes entropy-driven stochastic actions, while DDPG and TD3 act under annealed additive noise, so the same policy quality yields systematically different training curves. All quantitative statements in this paper are therefore based on a separate deterministic protocol: selected checkpoints (the best-return and the final one) are rolled out with exploration disabled, using the frozen normalization of Section~\ref{sec:obs}, on horizons of $50$ and $75$ actions, two to three times the training episode length. The evaluation thus simultaneously probes policy quality and temporal extrapolation beyond the trained horizon. Each evaluation reports the full trajectory of the windowed error $\bar e_t$, the cell ratio $c_t$, and the resulting force statistics, rather than the scalar return alone; the reward of Eq.~\eqref{eq:reward} is a training signal, not a result metric.

\subsection{Solver--agent coupling at engineering scale}\label{sec:coupling}
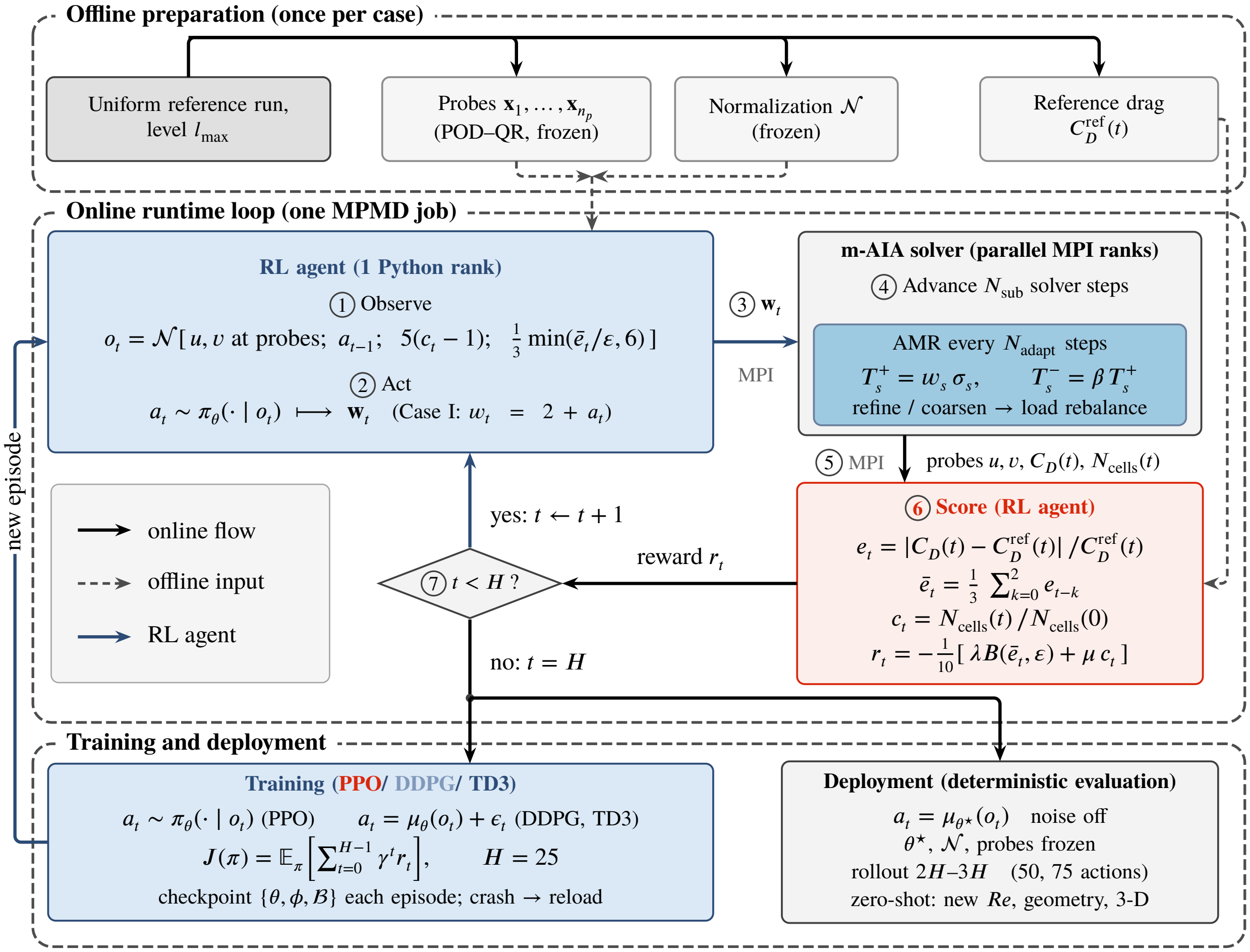
\begin{figure}[pos=H]
\centering
\definecolor{navy}{HTML}{2C4B76}%
\definecolor{steel}{HTML}{8199BB}%
\definecolor{redd}{HTML}{DA270B}%
\definecolor{paleblue}{HTML}{DBE9F6}
\definecolor{meshblue}{HTML}{9ECAE1}
\definecolor{neutral}{HTML}{F3F3F3}%
\newcommand{\figfont}{\fontencoding{T1}\fontfamily{qtm}\selectfont}%
\newcommand{\Eq}[1]{\mbox{\fontsize{9}{10}\selectfont$\displaystyle #1$}}%
\newcommand{\stepn}[1]{\tikz[baseline=-0.55ex]{\node[circle,draw=black!75,line width=.6pt,inner sep=0pt,
  minimum size=3.2mm,font=\figfont\fontsize{7.5}{7.5}\selectfont]{#1};}\hspace{.7mm}}%
\begin{tikzpicture}[x=1mm,y=-1mm,
  font=\figfont\fontsize{8}{9.5}\selectfont,
  process/.style={draw=black!75,line width=.7pt,rounded corners=1mm,fill=neutral,align=center,
    inner sep=1.6mm,outer sep=0pt},
  artifact/.style={process,fill=gray!7,draw=black!45},
  flow/.style={-{Stealth[length=2.1mm,width=1.6mm]},line width=1.2pt,draw=black,rounded corners=.8mm},
  offline/.style={flow,dashed,draw=black!70,line width=1.0pt,dash pattern=on 2.8pt off 1.8pt},
  group/.style={draw=black!70,line width=1pt,rounded corners=2.5mm,dash pattern=on 4pt off 1.6pt},
  grouptitle/.style={anchor=west,inner xsep=1.4mm,inner ysep=.3mm,fill=white,text=black,
    font=\figfont\fontsize{9}{10}\selectfont\bfseries},
  lab/.style={inner sep=.4mm,font=\figfont\fontsize{8}{9}\selectfont,align=center},
  lab9/.style={lab,font=\figfont\fontsize{9}{10}\selectfont},
  tag/.style={lab,font=\figfont\fontsize{7.5}{8.5}\selectfont,text=black!60},
  num/.style={circle,draw=black!75,fill=white,line width=.6pt,minimum size=3.4mm,inner sep=0pt,
    font=\figfont\fontsize{7.5}{7.5}\selectfont}]
\makeatletter
\def\S@9{\gdef\tf@size{9}\gdef\sf@size{7}\gdef\ssf@size{5}\math@fontstrue}%
\def\S@8{\gdef\tf@size{8}\gdef\sf@size{7}\gdef\ssf@size{5}\math@fontstrue}%
\makeatother

\draw[group] (4.7,1.0) rectangle (163.6,24.0);
\draw[group] (4.7,26.8) rectangle (163.6,93.6);
\draw[group] (4.7,96.4) rectangle (163.6,123.0);
\node[grouptitle] at (7.6,1.0) {Offline preparation (once per case)};
\node[grouptitle] at (7.6,26.8) {Online runtime loop (one MPMD job)};
\node[grouptitle] at (7.6,96.4) {Training and deployment};

\node[artifact,fill=gray!24,draw=black!75,text width=34mm,minimum height=11mm] (run) at (25.1,14.5)
  {Uniform reference run,\\ level $l_{\max}$};
\node[artifact,text width=32mm,minimum height=11mm] (probes) at (68.1,14.5)
  {Probes $\mathbf{x}_1,\dots,\mathbf{x}_{n_p}$\\ (POD--QR, frozen)};
\node[artifact,text width=26mm,minimum height=11mm] (norm) at (103.5,14.5)
  {Normalization $\mathcal{N}$\\ (frozen)};
\node[artifact,text width=28mm,minimum height=11mm] (ref) at (144.5,14.5)
  {Reference drag\\ $C_D^{\mathrm{ref}}(t)$};
\draw[flow] (run.north) -- (25.1,3.8) -- (144.5,3.8) -- (ref.north);
\draw[flow] (25.1,3.8) -| (probes.north);
\draw[flow] (68.1,3.8) -| (norm.north);

\node[process,fill=paleblue,draw=navy,text width=84mm,minimum height=29mm] (agent) at (50.3,43.70)
  {{\bfseries\textcolor{navy}{RL agent (1 Python rank)}}\\[1.4mm]
   \stepn{1}Observe\\[.3mm]
   \Eq{o_t=\mathcal{N}[\,u,v\ \text{at probes};\ a_{t-1};\ \ 5(c_t-1);\ \ \tfrac13\min(\bar e_t/\varepsilon,6)\,]}\\[1.6mm]
   \stepn{2}Act\\[.3mm]
   \Eq{a_t\sim\pi_\theta(\cdot\mid o_t)\ \longmapsto\ \mathbf{w}_t}\quad(Case I: $w_t=2+a_t$)};

\node[align=center,inner sep=0pt] (stitle) at (131.5,34.43)
  {{\bfseries m-AIA solver (parallel MPI ranks)}\\[1.3mm]\stepn{4}Advance $N_{\mathrm{sub}}$ solver steps};
\node[process,fill=meshblue,draw=navy!70,text width=46mm,inner sep=1.4mm] (amr) at (131.5,48.03)
  {AMR every $N_{\mathrm{adapt}}$ steps\\[.6mm]
   \Eq{T_s^{+}=w_s\,\sigma_s,\qquad T_s^{-}=\beta\,T_s^{+}}\\[.6mm]
   refine / coarsen $\to$ load rebalance};
\begin{scope}[on background layer]
  \node[process,fit=(stitle)(amr),inner xsep=2mm,inner ysep=1.3mm] (solver) {};
\end{scope}

\node[process,fill=redd!8,draw=redd,text width=50mm] (score) at (131.5,75.38)
  {{\bfseries\textcolor{redd}{\stepn{6}Score (RL agent)}}\\[1.2mm]
   \Eq{e_t=|C_D(t)-C_D^{\mathrm{ref}}(t)|\,/C_D^{\mathrm{ref}}(t)}\\[.4mm]
   \Eq{\bar e_t=\tfrac13\,\textstyle\sum_{k=0}^{2}e_{t-k}}\\[.4mm]
   \Eq{c_t=N_{\mathrm{cells}}(t)\,/N_{\mathrm{cells}}(0)}\\[.4mm]
   \Eq{r_t=-\tfrac{1}{10}[\,\lambda B(\bar e_t,\varepsilon)+\mu\,c_t\,]}};

\node[diamond,aspect=2.6,draw=black!75,line width=.7pt,fill=neutral,inner sep=.3mm,align=center]
  (decision) at (62,75.38) {\stepn{7}$t<H$\,?};

\draw[flow,draw=navy] (agent.east) -- (agent.east -| solver.west);
\node[lab] at (99.5,38.80) {\stepn{3}$\mathbf{w}_t$};
\node[tag] at (99.5,48.00) {MPI};
\draw[flow] (solver.south -| 119,0) -- (score.north -| 119,0);
\node[lab,anchor=west] at (121.4,59.53) {probes $u,v$, $C_D(t)$, $N_{\mathrm{cells}}(t)$};
\node[num] at (109.1,59.53) {5};
\node[tag,anchor=east] at (116.8,59.53) {MPI};
\draw[flow] (score.west) -- (decision.east);
\node[lab9] at (89.7,72.20) {reward $r_t$};
\draw[flow,draw=navy] (decision.north) -- (decision.north |- agent.south);
\node[lab9,anchor=west] at (64.2,66.60) {yes: $t\leftarrow t+1$};
\draw[black,line width=1.2pt,rounded corners=.8mm] (decision.south) -- (62,90.40) coordinate (jn);
\fill[black!75] (jn) circle (.55mm);
\node[lab9,anchor=west] at (64.2,85.60) {no: $t=H$};

\node[process,fill=paleblue,draw=navy,text width=84mm] (training) at (50.3,109.30)
  {{\bfseries\textcolor{navy}{Training (}\textcolor{redd}{PPO}\textcolor{navy}{ / }\textcolor{steel}{DDPG}\textcolor{navy}{ / TD3)}}\\[1.2mm]
   \Eq{a_t\sim\pi_\theta(\cdot\mid o_t)}\ (PPO)\qquad \Eq{a_t=\mu_\theta(o_t)+\epsilon_t}\ (DDPG, TD3)\\[.3mm]
   \Eq{J(\pi)=\mathbb{E}_{\pi}\Bigl[\textstyle\sum_{t=0}^{H-1}\gamma^{t}r_t\Bigr],\qquad H=25}\\[.7mm]
   checkpoint $\{\theta,\phi,\mathcal{B}\}$ each episode; crash $\to$ reload};
\node[process,text width=54mm] (deployment) at (131.5,109.30)
  {{\bfseries Deployment (deterministic evaluation)}\\[1.2mm]
   \Eq{a_t=\mu_{\theta^{\star}}(o_t)}\quad noise off\\[.3mm]
   $\theta^{\star}$, $\mathcal{N}$, probes frozen\\[.3mm]
   rollout $2H$--$3H$\quad (50, 75 actions)\\[.3mm]
   zero-shot: new $Re$, geometry, 3-D};
\draw[flow] (jn) -- (jn |- training.north);
\draw[flow] (jn) -- (jn -| deployment.north) -- (deployment.north);
\draw[flow,draw=navy] (training.west) -- (2.35,109.30) -- (2.35,43.70) -- (agent.west);
\node[rotate=90,fill=white,inner sep=.4mm,text=black,font=\figfont\fontsize{9}{10}\selectfont] at (2.35,63.30) {new episode};

\draw[offline] (probes.south) -- (68.1,22.0) -- (78,22.0);
\draw[offline] (norm.south) -- (103.5,22.0) -- (78,22.0);
\draw[offline] (78,22.0) -- (78,22.0 |- agent.north);
\draw[offline] (ref.east) -- (161.3,14.5) -- (161.3,75.38) -- (score.east);

\begin{scope}[font=\figfont\fontsize{9}{10}\selectfont]
  \node[draw=black!35,line width=.5pt,rounded corners=1mm,fill=black!4,inner sep=0pt,
        minimum width=36.5mm,minimum height=26mm] at (25.35,75.38) {};
  \draw[flow]                   (10.6,68.38) -- (17.6,68.38);  \node[anchor=west,inner sep=0pt] at (19.7,68.38) {online flow};
  \draw[offline]                (10.6,75.38) -- (17.6,75.38);  \node[anchor=west,inner sep=0pt] at (19.7,75.38) {offline input};
  \draw[flow,draw=navy]    (10.6,82.38) -- (17.6,82.38);  \node[anchor=west,inner sep=0pt] at (19.7,82.38) {RL agent};
\end{scope}
\end{tikzpicture}
\caption{Runtime flow of the tolerance-constrained RL--AMR framework. Offline, a uniformly refined reference run provides the reference drag, the probe layout and the observation normalization. Online, agent and solver run as one MPMD job: at each decision step the agent maps its observation to sensor refinement weights (Case I shown), the solver advances $N_{\mathrm{sub}}$ steps while the AMR module re-adapts the mesh every $N_{\mathrm{adapt}}$ steps, and probes, forces and the cell count return through a tag-based MPI channel. $B$ denotes the capped softplus barrier of Eq.~\eqref{eq:reward}. Training updates the policy and checkpoints after every episode; deployment runs the frozen policy deterministically.}
\label{fig:framework}
\end{figure}

A deliberate design goal of this work is that the learning loop closes around a \emph{production} solver, not a research surrogate. Agent and solver run as the two members of a single MPMD job: one Python rank hosting the RL library joins the global MPI communicator alongside the parallel solver ranks, and all interaction passes through a thin, tag-based command channel (Figure~\ref{fig:framework}). The channel uses the MPMD interface that \citet{lagemann2026hydrogym} first coupled to m-AIA for flow-control studies. The agent issues batched time-step budgets (one actuation grants $N_{\mathrm{sub}}$ solver steps in a single handshake) and queries probes, forces, cell counts, and the sensor weights at actuation boundaries only. The per-decision communication cost is therefore a few scalar messages, independent of the mesh size. The solver side consists of a compact command dispatcher attached to the existing run loop. The numerical kernels, the adaptation module of Section~\ref{sec:amr}, and the domain decomposition remain untouched, and the identical channel serves the lattice Boltzmann and the finite-volume discretizations in two and three dimensions.

In the present training runs the solver member ran on $23$--$128$ ranks with dynamic load balancing active, and the same interface sustained the $9.6$-million-cell three-dimensional reference computations of Section~\ref{sec:case3}. This coupling architecture is what separates the present study from RL--AMR demonstrations on research codes: every result below, including training, is produced by the same executable and the same adaptation pipeline that are used for routine production simulations with this solver.

\section{Case I: incompressible vortex street (Re=100, LBM)}\label{sec:case1}
The first case is the two-dimensional circular cylinder at $Re=100$ and $M=0.1$, computed with the lattice Boltzmann solver of Section~\ref{sec:lbm}. The configuration class follows our earlier feasibility study~\citep{tao2026rlamr}, moved from its steady $Re=20$ training point to the unsteady vortex street and driven by the tolerance reward in place of the weighted sum. The background mesh is uniform at level $l_{\min}=9$ with a discrete interface band at $l=10$ around the wall. The agent schedules the vorticity-sensor weight within the single adaptation band $9\leftrightarrow10$, acting every $400$ solver steps on the developed vortex street (solver steps $5000$--$15000$ per training episode). The accuracy reference is a uniformly refined $l=10$ run with $2.196\times10^{5}$ cells; the adapted baseline operates at about $8.3\times10^{4}$ cells, i.e., the conventional AMR of Section~\ref{sec:amr} already realizes a $62\%$ cell saving before any learning takes place. This deliberately simple configuration serves as the controlled testbed for the tolerance formulation; its limitations are themselves a result (Section~\ref{sec:lever}).

\begin{figure}[pos=t]
\centering
\includegraphics[width=0.7\textwidth]{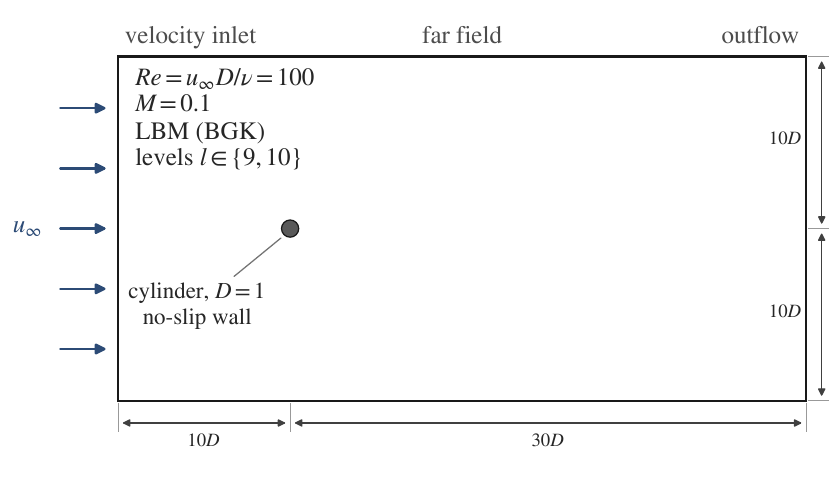}
\caption{Case I setup: two-dimensional cylinder ($D=1$, no-slip wall) in a $40D\times20D$ domain ($10D$ upstream, $30D$ downstream, $\pm10D$ lateral), velocity inlet at $M=0.1$ and $Re=100$, far-field lateral boundaries, outflow at the downstream boundary; LB discretization with refinement levels $l\in\{9,10\}$.}
\label{fig:case1setup}
\end{figure}

\subsection{Training dynamics}
\begin{figure}[pos=H]
\centering
\includegraphics[width=\linewidth]{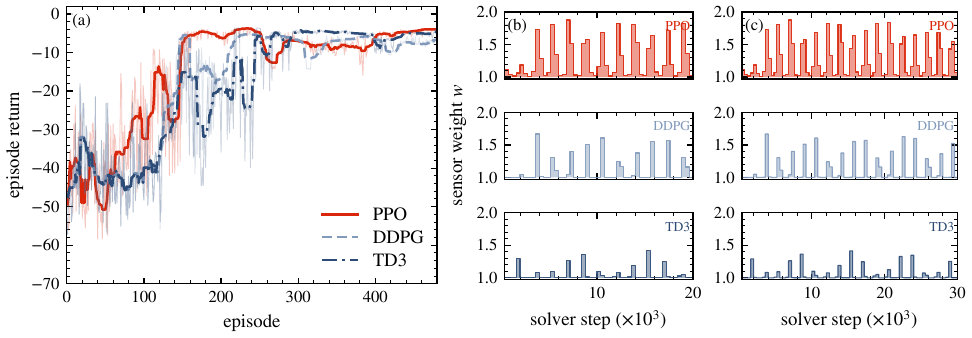}
\caption{(a) Training returns of the three evaluation policies (PPO seed $44$; DDPG and TD3 seed $42$; all nine seeds in Appendix~\ref{app:settings}), shown as $15$-episode rolling medians over the raw per-episode returns (faded; curves comparable within an algorithm only, Section~\ref{sec:algo}). (b,\,c) Action schedules of the frozen policies in the deterministic $50$- and $75$-action tests at $Re=100$, as held-value blocks above the refinement bound $w=1$, one strip per algorithm (each block spans its actuation window; exact values, unsmoothed).}
\label{fig:run4}
\end{figure}

All three algorithms completed the full budget of $480$ episodes ($12{,}000$ environment transitions) under the identical reward of Eq.~\eqref{eq:reward}; Figure~\ref{fig:run4}(a) shows the training returns as $15$-episode rolling medians, with the unsmoothed returns retained in the background. Consistent with the protocol argument of Section~\ref{sec:algo}, these curves are read only within an algorithm, not across algorithms. The PPO return contains entropy-driven action noise by construction, and the DDPG/TD3 returns contain annealed exploration noise, so the terminal gap between curves mixes policy quality with residual noise amplitude. Three qualitative regimes are nevertheless robust. TD3 settles onto a stable high-return plateau in the second half of the budget and remains there. DDPG reaches a comparable level earlier but repeatedly falls out of it, the signature of critic-overestimation episodes that the TD3 safeguards of Eq.~\eqref{eq:td3} suppress. PPO climbs out of the exploration regime earliest and finishes the budget at its best median level, with the episode-to-episode spread of its entropy-driven exploration persisting to the end, as the barrier term reacts to sub-percent error changes.

All three algorithms were additionally trained and deterministically tested with three independent seeds each; the full repetition matrix is documented in Appendix~\ref{app:settings} (Figure~\ref{fig:seeds}(a), Table~\ref{tab:re100seeds}). In the following, each algorithm is represented by a single evaluation policy, fixed by the deterministic training-point evaluation of Section~\ref{sec:algo} before any transfer experiment and frozen thereafter: PPO with seed~$44$, DDPG and TD3 with seed~$42$. Every result in the remainder of the paper is a zero-shot evaluation of these frozen policies.

\subsection{Deterministic tests beyond the trained horizon}
\begin{figure}[pos=H]
\centering
\includegraphics[width=\linewidth]{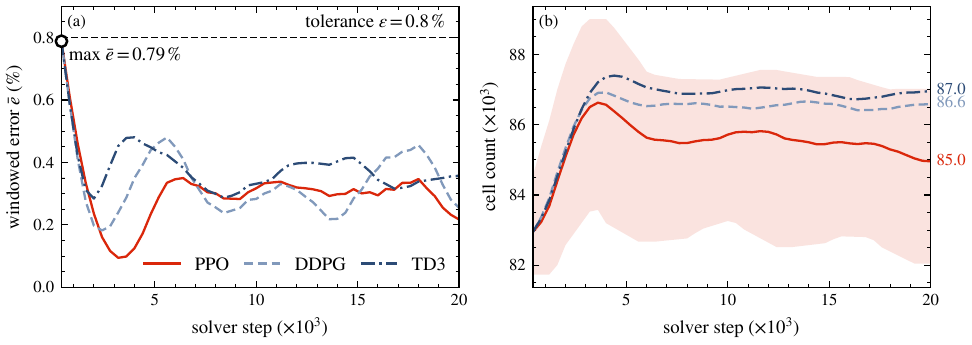}
\caption{Deterministic $50$-action rollouts at $Re=100$ (action schedules in Figure~\ref{fig:run4}(b); display smoothing per Appendix~\ref{app:stats}). (a) Windowed error against the tolerance $\varepsilon=0.8\,\%$; the circled point marks the maximum unsmoothed error, the start-up transient shared by all three policies ($\bar e=0.79\,\%$, Table~\ref{tab:test5075}). (b) Cell count; the shaded band is the min--max envelope of the PPO schedule, whose periodic deep coarsenings are resolved in Figure~\ref{fig:s44dyn}(b). The near-frozen DDPG/TD3 schedules sweep a similar instantaneous range ($82$--$88\times10^{3}$, shedding-phase mesh motion); their envelopes are omitted for clarity. Right-margin values are each curve's end level.}
\label{fig:test50}
\end{figure}

\begin{figure}[pos=H]
\centering
\includegraphics[width=\linewidth]{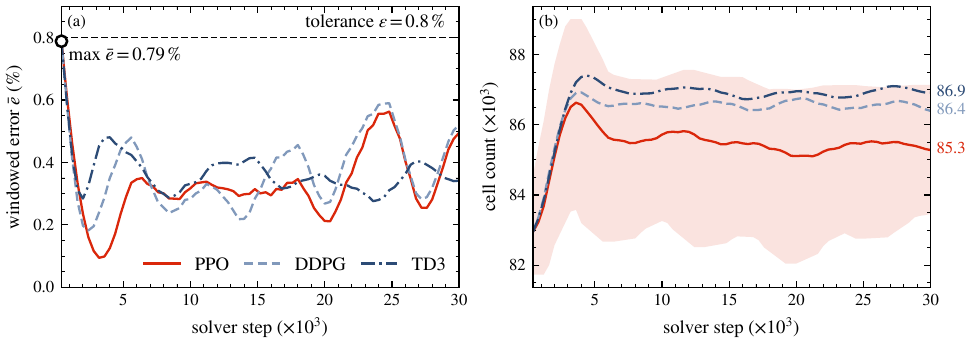}
\caption{As Figure~\ref{fig:test50}, for the $75$-action horizon (three times the trained horizon; action schedules in Figure~\ref{fig:run4}(c)). The TD3 policy shows no temporal degradation.}
\label{fig:test75}
\end{figure}

The final checkpoints were evaluated with the deterministic protocol of Section~\ref{sec:algo} on horizons of $50$ and $75$ actions, two and three times the trained horizon. Table~\ref{tab:test5075} summarizes the windowed error, the tolerance violations, and the mesh cost; Figure~\ref{fig:run4}(b,\,c) shows the executed action schedules, and Figures~\ref{fig:test50} and \ref{fig:test75} the error and mesh-cost trajectories.

\begin{table}[pos=H]
\caption{Deterministic evaluation at $Re=100$: windowed error $\bar e_t$ against the tolerance $\varepsilon=0.8\%$, number of violating steps, time-averaged weight, and cell count relative to the first adapted mesh.}
\label{tab:test5075}
\centering
\begin{tabular}{llccccc}
\hline
Horizon & Algorithm & $\langle\bar e\rangle$ & $\max\bar e$ & steps $\bar e>\varepsilon$ & $\langle w\rangle$ & $\langle c\rangle$ \\
\hline
50 actions & PPO  & $0.30\%$ & $0.79\%$ & $0/50$  & $1.26$ & $1.030$ \\
           & DDPG & $0.33\%$ & $0.79\%$ & $0/50$  & $1.10$ & $1.041$ \\
           & TD3  & $0.38\%$ & $0.79\%$ & $0/50$  & $1.05$ & $1.045$ \\
\hline
75 actions & PPO  & $0.33\%$ & $0.79\%$ & $0/75$  & $1.27$ & $1.030$ \\
           & DDPG & $0.37\%$ & $0.79\%$ & $0/75$  & $1.11$ & $1.042$ \\
           & TD3  & $0.36\%$ & $0.79\%$ & $0/75$  & $1.05$ & $1.046$ \\
\hline
\end{tabular}
\end{table}

All three policies satisfy the specification: zero tolerance violations on both horizons, with the worst windowed error ($0.79\%$, the shared first-window start-up transient) grazing the tolerance from below and no degradation when the horizon is extended to three times the trained length. The comparison is decided on the two remaining axes. The off-policy algorithms converge to near-frozen schedules (a $w\approx1$ baseline with shallow, infrequent excursions) that buy their compliance by sitting at the refine-everything corner. Among the three evaluation policies, only the PPO policy actively exploits the actuator: its weight sweeps $w\in[1.0,1.9]$. At equal, zero-violation compliance it attains both the lowest mean windowed error and the lowest mesh cost of the three, and it extrapolates unchanged to the $75$-action horizon. PPO is therefore carried through all subsequent tests as \emph{the} learned policy of this work; the near-static TD3 schedule reappears only where a conservative learned reference is instructive. The next two subsections examine how PPO converts activity into savings without touching the tolerance, and why the margin between the three policies is nevertheless only a few percent of the cells.

A methodological note concerns the Strouhal number. In our earlier study~\citep{tao2026rlamr} the shedding frequency appeared insensitive to the mesh schedule. With the $75$-action window ($30{,}000$ solver steps) and parabolic interpolation of the force-spectrum peak (Appendix~\ref{app:stats}), the differences become measurable: all three compliant rollouts reproduce the reference Strouhal number to within $0.2\%$ ($0.1688$ for PPO, $0.1696$ for TD3, $0.1688$ for DDPG vs.\ $0.1693$ for the reference). Short evaluation windows quantize this sensitivity away as a spectral-resolution artifact.

\subsection{The intermittent-coarsening mechanism}\label{sec:deploy}
\begin{figure}[pos=H]
\centering
\includegraphics[width=\linewidth]{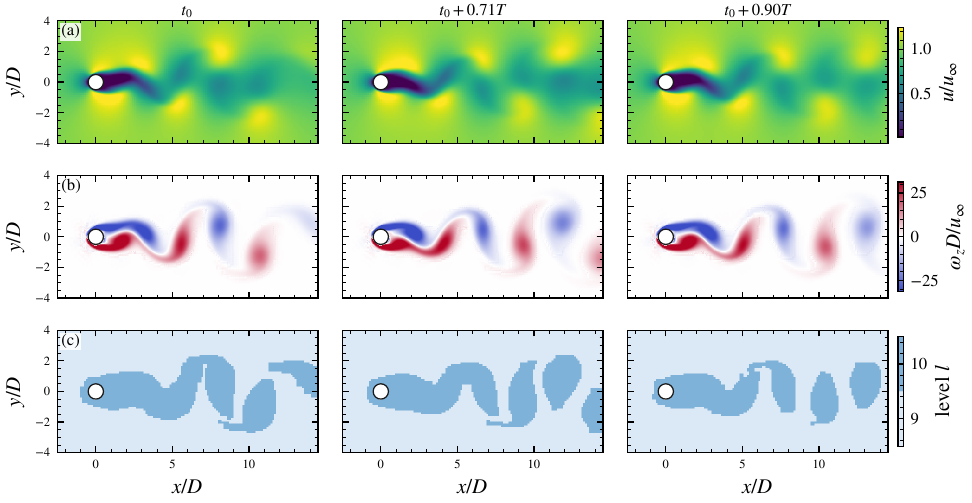}
\caption{Case I, deployed PPO policy at three shedding phases (columns; offsets mod the shedding period $T\approx1700$ solver steps). (a) Streamwise velocity $u/u_\infty$; (b) vorticity $\omega_z D/u_\infty$; (c) instantaneous refinement level: the $l=10$ region tracks the vortices as they form and convect downstream. Leaf-cell-resolution rendering of restart snapshots from the adaptive chain.}
\label{fig:case1field}
\end{figure}

\begin{figure}[pos=H]
\centering
\includegraphics[width=\linewidth]{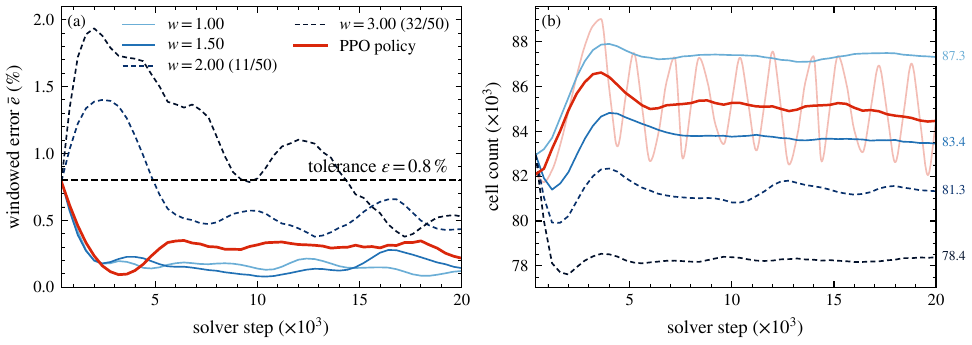}
\caption{The intermittent-coarsening mechanism of the learned (PPO) policy at $Re=100$ (identical chain, restart, and horizon for all schedules). (a) Windowed error: the policy (red) stays below the tolerance while static settings beyond $w=1.5$ (dashed) violate it. (b) Cell count: the policy's periodic excursions reach below the static compliance floor (dashed line), a region fixed weights can only occupy at the price of sustained violations. Display smoothing per Appendix~\ref{app:stats}; the PPO cell count keeps its per-window values; right-margin values are the static schedules' end levels.}
\label{fig:s44dyn}
\end{figure}

Figure~\ref{fig:s44dyn} dissects how the PPO policy converts actuator activity into savings. The schedule operates near the refine-everything corner but, every three to four actions, executes a deep coarsening excursion ($w$ up to $1.88$) before re-refining. Each excursion momentarily drops the mesh to $8.2$--$8.3\times10^{4}$ cells, \emph{below} the static compliance floor of $8.36\times10^{4}$. The policy thereby occupies, in short visits, a coarseness region that no fixed weight can occupy permanently: static settings at the equivalent mean cost ($w=1.75$--$2$) violate the tolerance on $11$--$39$ of $50$ steps (Section~\ref{sec:lever}). The error-feedback channel of the augmented observation (Section~\ref{sec:obs}) confirms that these excursions are informed rather than periodic replay: the windowed error rises toward the tolerance during each excursion and the schedule re-refines before it is crossed. In the stationary regime (discarding the shared start-up transient) this mechanism yields a mean windowed error of $0.30\%$ at $8.55\times10^{4}$ cells, against $0.36\%$ at $8.69\times10^{4}$ for the near-frozen TD3 schedule on the identical chain. Dynamic scheduling here is not a trade of accuracy against cost but an improvement in both, obtained by spending refinement where the flow phase needs it and reclaiming it where it does not. Figure~\ref{fig:case1field} shows the deployed schedule in physical space at three shedding phases: the $l=10$ region tracks each vortex as it forms, detaches, and convects downstream, expanding and contracting with the excursion cycle.

\subsection{Degenerate optimum and the cost-lever criterion}\label{sec:lever}
By the standards of the mesh-saving motivation, even the PPO policy operates close to the refine-everything corner: its excursions are deep but brief, and its mean cell count changes by only low single digits in percent. The explanation is quantitative. A static sweep of the weight over its full range $w\in[1,3]$ (identical chain, restart, and evaluation horizon) moves the time-averaged cell count by $10\%$ end to end, but only part of that range is admissible. Fixed weights up to $w=1.5$ hold the tolerance with zero violations, while every coarser setting violates it on $11$--$49$ of $50$ steps. The \emph{admissible} cost lever of the action space is therefore about $4\%$ ($8.70\times10^{4}$ cells at $w=1$ vs.\ $8.36\times10^{4}$ at the compliance boundary $w=1.5$). The measured solver wall time moves proportionally ($11.7$\,s vs.\ $10.6$\,s per $50$-action rollout on $40$ cores). Against this static baseline the learned schedules split the admissible range. The near-frozen off-policy schedules realize almost none of the admissible saving ($8.67\times10^{4}$ cells at $\langle w\rangle=1.05$ for TD3, with a directly timed rollout loop of $12.0$\,s): the barrier's asymmetry prices the saving below the risk of grazing the tolerance. The PPO policy instead captures $44\%$ of it ($8.55\times10^{4}$ cells, $\langle w\rangle=1.26$, $10$\,s rollout loop) through the intermittent excursions of Section~\ref{sec:deploy}, at identical zero-violation compliance. Even so, its \emph{mean} cost remains $2.3\%$ above the statically tuned optimum, and the rollout wall times of all compliant schedules agree to within the seconds-level timing resolution. On a lever this flat, dynamic scheduling changes how the savings are obtained, and improves the error while doing so, but cannot materially change how large they are.

Three ingredients conspire to make the lever this small: the adaptation band spans a single level, the discrete interface sensor keeps the near-wall band refined independently of $w$, and the vortical wake that the weight actually controls occupies a small fraction of an already coarse background mesh. On the reward side, a single tolerance violation costs $\lambda\,\mathrm{sp}(\cdot)\sim O(1)$, while the maximal attainable cost saving is $\mu\,\Delta c\approx0.04$. The optimum of Eq.~\eqref{eq:reward} under these numbers sits hard against the refine-everything corner. The learned policies did not fail to discover mesh saving: they correctly identified that, in this task, there is little to discover, and the PPO excursions capture most of what exists. The $62\%$ saving quoted above was delivered by the baseline AMR itself, before the agent acted.

This observation yields a design criterion that we found more valuable than the benchmark result itself: a tolerance-constrained mesh-scheduling task is well-posed only if the schedulable cost lever is large compared with the cost-equivalent of the error barrier near the operating point. As a rule of thumb, the cell count across the action range should vary by a factor approaching two before ``learned mesh saving'' is a meaningful claim. Where the lever is a few percent, the tolerance formulation collapses, correctly and uninformatively, onto the refine-everything corner. This criterion directly shaped the subsequent cases: the airfoil of Section~\ref{sec:naca} deepens the lattice Boltzmann hierarchy from one level to three, and the transonic configuration of Section~\ref{sec:case2} exposes two sensor weights over a deeper finite-volume hierarchy --- each giving the agent a substantial cost lever.

\section{Case I generalization: Reynolds-number sweep}\label{sec:sweep1}
\begin{figure}[pos=H]
\centering
\includegraphics[width=\linewidth]{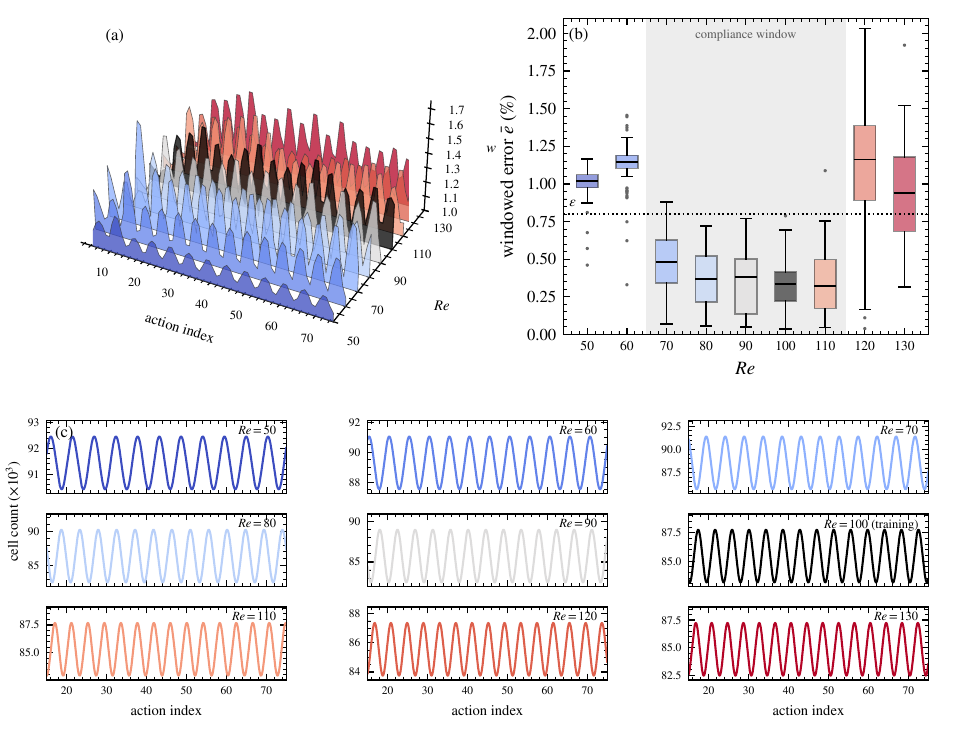}
\caption{Reynolds-number sweep of the $Re=100$-trained policy (display smoothing per Appendix~\ref{app:stats}). (a) Action trajectories as a three-dimensional waterfall over action index and Reynolds number; the training point is outlined in black. (b) Distribution of the windowed error at each Reynolds number (boxes: interquartile range and median; whiskers: $1.5\,$IQR; dotted line: tolerance $\varepsilon$): the generalization window $Re\in[70,110]$ (shaded) and the marginal grazing at its edges are directly visible. (c) Cell count at each Reynolds number, shown from the amplitude-settled region (action $\ge15$) as an equalized-amplitude sinusoid.}
\label{fig:sweep9}
\end{figure}

\begin{figure}[pos=H]
\centering
\includegraphics[width=0.5\linewidth]{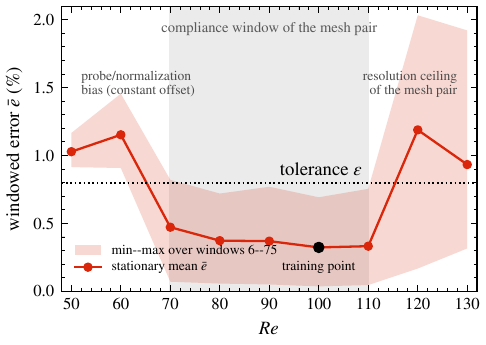}
\caption{Stationary windowed-error profile across the sweep: mean and min--max envelope over windows 6--75 at each Reynolds number. The generalization window (shaded) and the asymmetric failure mechanisms on both sides (constant low-$Re$ bias vs.\ high-$Re$ resolution deficit) are directly visible.}
\label{fig:sweep9err}
\end{figure}

To probe parametric generalization, the $Re=100$-trained policy was evaluated zero-shot (frozen weights, frozen probe layout, frozen normalization; Section~\ref{sec:obs}) at nine Reynolds numbers $Re\in\{50,60,\dots,130\}$, each against its own uniformly refined reference chain and over the $75$-action horizon. Table~\ref{tab:sweep9} and Figures~\ref{fig:sweep9}--\ref{fig:sweep9err} summarize the outcome; Section~\ref{sec:statictransfer} then calibrates it against fixed-weight baselines swept through the same protocol.

\begin{table}[pos=H]
\caption{Zero-shot Reynolds sweep of the $Re=100$-trained policy ($75$ actions). St$_{\pi}$/St$_{\mathrm{ref}}$ are the spectral-peak Strouhal numbers of the policy rollout and of the uniform reference.}
\label{tab:sweep9}
\centering
\begin{tabular}{ccccccc}
\hline
$Re$ & $\langle\bar e\rangle$ & $\max\bar e$ & steps $\bar e>\varepsilon$ & $\langle w\rangle$ & $\langle c\rangle$ & St$_{\pi}$ / St$_{\mathrm{ref}}$ \\
\hline
50  & $1.01\%$ & $1.17\%$ & $72/75$ & $1.12$ & $1.072$ & $0.1313$ / $0.1309$ \\
60  & $1.12\%$ & $1.46\%$ & $72/75$ & $1.20$ & $1.048$ & $0.1422$ / $0.1423$ \\
70  & $0.48\%$ & $0.88\%$ & $4/75$  & $1.28$ & $1.042$ & $0.1507$ / $0.1510$ \\
80  & $0.36\%$ & $0.72\%$ & $0/75$  & $1.22$ & $1.036$ & $0.1538$ / $0.1581$ \\
90  & $0.35\%$ & $0.77\%$ & $0/75$ & $1.25$ & $1.029$ & $0.1614$ / $0.1644$ \\
100 & $0.33\%$ & $0.79\%$ & $0/75$  & $1.27$ & $1.030$ & $0.1688$ / $0.1693$ \\
110 & $0.35\%$ & $1.09\%$ & $1/75$  & $1.28$ & $1.031$ & $0.1727$ / $0.1741$ \\
120 & $1.14\%$ & $2.03\%$ & $58/75$ & $1.22$ & $1.038$ & $0.1756$ / $0.1777$ \\
130 & $0.95\%$ & $1.92\%$ & $51/75$ & $1.28$ & $1.032$ & $0.1799$ / $0.1813$ \\
\hline
\end{tabular}
\end{table}

Three features of this sweep carry over to the later cases. First, the sweep is organized by a \emph{generalization window}, $Re\in[70,110]$, whose boundaries belong to the mesh pair rather than to the policy: beyond them ($Re\le60$, $Re\ge120$) the inherent bias of the maximally refined adaptive mesh against the uniform reference itself exceeds the tolerance, so compliance is unattainable for any schedule, static or learned. At both window edges the zero-shot policy remains essentially compliant ($4/75$ violating steps at $Re=70$ and $1/75$ at $Re=110$, with the Strouhal number tracked to within $0.8\%$). These are precisely the conditions at which the sweep-tuned static optimum fails on $74/75$ and $68/75$ steps (Section~\ref{sec:statictransfer}). Degradation beyond the window is graceful: the rollouts remain stable, the error settles onto a bounded plateau rather than diverging, and the vortex-shedding physics is preserved ($\mathrm{St}$ within $0.8\%$ even at $Re=130$).

Second, compliance inside the window is uniform at the interior points ($0/75$ violating steps at $Re=80$--$100$) and marginal only at the edges, where the worst windowed errors graze the tolerance ($4/75$ at $Re=70$, $1/75$ at $Re=110$). The schedules are genuinely probe-driven rather than replayed: the restart snapshot and action clock are identical across all nine runs, yet the excursion depth and timing reorganize with Reynolds number ($\langle w\rangle$ spans $1.12$--$1.28$ across the sweep). A memorized action sequence could not produce this response.

Third, the two failure sides outside the window have different mechanisms. At low Reynolds numbers the error trace is an almost constant offset slightly above tolerance: the fixed probe layout and normalization, calibrated on the $Re=100$ wake, misread the longer, more diffuse shedding pattern. The resulting schedule carries a systematic bias that no amount of refinement within the band removes. At high Reynolds numbers the flow develops scales that the $l=10$ ceiling cannot represent, so even the refine-everything corner is insufficient, a resolution limit of the task rather than of the policy. Consistently, the inherent accuracy of the \emph{static} maximally refined mesh, measured independently of any policy, deviates beyond the tolerance at the same Reynolds numbers at which every schedule fails. The generalization window is therefore predictable offline from the baseline bias curve, before any reinforcement learning is involved.

\subsection{Static baselines: tuned optima do not transfer, margins do}\label{sec:statictransfer}
\begin{figure}[pos=H]
\centering
\includegraphics{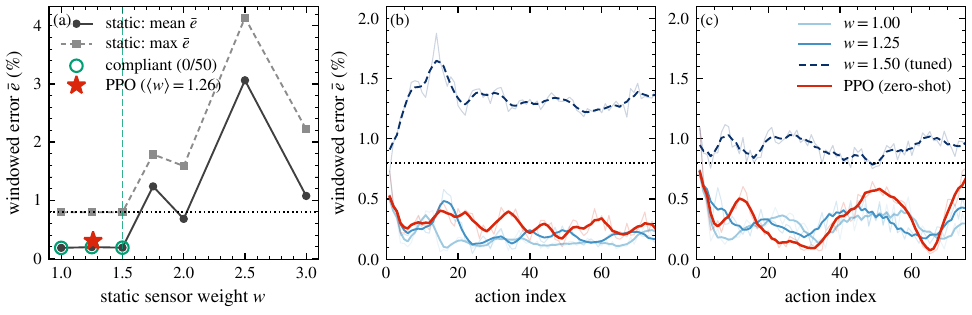}
\caption{Sweep-tuned static threshold versus the learned policy. (a) Static-weight sweep at the training point: $w=1.5$ is the optimal fixed weight (coarsest compliant setting); the learned policy matches its compliance at slightly higher mean cost. (b,c) The tuned optimum transferred to $Re=70$ and $Re=110$: the compliance boundary migrates to $w\in(1.25,1.5)$, stranding the zero-margin static optimum on the violating side with a constant silent error offset, while the zero-shot policy remains essentially compliant (display smoothing per Appendix~\ref{app:stats}; raw traces faint).}
\label{fig:statictransfer}
\end{figure}

The operational value of this window is calibrated against fixed-weight baselines, a comparison that, to our knowledge, no RL--AMR study reports. At the training point, the static sweep of Section~\ref{sec:lever} identifies $w=1.5$ as the optimal fixed weight: the coarsest setting that holds the tolerance with zero violations (Figure~\ref{fig:statictransfer}a). By that benchmark the learned policy is not superior at $Re=100$ in mean cost: it matches the compliance at a $2.3\%$ higher mean cell count, although its instantaneous excursions visit coarseness levels the static optimum cannot (Section~\ref{sec:deploy}). Transferred unchanged across the Reynolds sweep, however, the tuned optimum collapses: it remains compliant only at its tuning point and the immediate neighbor ($1/75$ violating steps at $Re=90$) and fails everywhere else \emph{inside} the policy's window ($74/75$ violating steps at $Re=70$ and $Re=80$, $68/75$ at $Re=110$; Figure~\ref{fig:statictransfer}b,c). The failure is silent: the error settles onto a constant systematic offset of $0.9$--$1.3\%$, with no instability and no signature that would flag it without reference access. The mechanism is structural, not accidental. Bracketing runs locate the compliance boundary of the weight axis at $w\in(1.25,1.5)$ at both $Re=70$ and $Re=110$. The boundary that sits at $w\approx1.5$ at the training point thus migrates with the Reynolds number, and the statically calibrated minimum-cost compliant setting is, \emph{by construction}, a zero-margin solution sitting exactly on that boundary. Beyond it the error rises steeply because the marginal cells are precisely the load-bearing wake resolution: at $Re=70$ the step from $w=1.25$ to $w=1.5$ removes only $2\%$ of the cells but raises the mean windowed error sixfold.

The same bracketing also sharpens what the learned layer contributes in this flat-lever setting: it shows that a \emph{margin-backed} fixed weight travels as far as the policy does. Static $w=1.25$, the tuned optimum backed off by one sweep increment, is compliant at every Reynolds number inside the policy's window ($0$--$1/75$ violating steps at $Re=70$--$110$). Outside the window it fails exactly where the policy fails, at comparable or lower cost. In this single-weight, flat-cost-lever task, what transfers across conditions is therefore not the tuning but the \emph{margin}. The learned policy's cross-condition behavior is operationally equivalent to carrying a one-increment margin automatically: at both window edges its probe-informed schedule operates at the cell-count equivalent of static $w\approx1.25$, on the compliant side of the migrating boundary.

The summary of Case~I is then threefold. A zero-margin tuned static is a point solution that fails silently off-design. A margin-backed static matches the policy wherever the cost lever is this flat. The learned layer's residual contribution is that it \emph{discovers} the required margin from the reward signal alone, without the per-condition bracketing runs (each requiring a reference solution) that located $w=1.25$ in the first place. Whether learned scheduling buys more than automatic margin selection is decided where margin has a real price and the weight space hides harder failure modes; that is the transonic comparison of Section~\ref{sec:tzhstatics}.

\section{Case II: separated airfoil flow over a deep refinement hierarchy (Re$_c$=1000, LBM)}\label{sec:naca}
The second case keeps the lattice Boltzmann solver and the single vorticity sensor of Case~I and changes what the cost-lever criterion of Section~\ref{sec:lever} found wanting in the cylinder task: the depth of the refinement hierarchy. A NACA0012 airfoil at $\alpha=16^\circ$ and $Re_c=1000$ sheds a fully separated wake over a three-level adaptation band $10\leftrightarrow12$, and the schedulable cell count spans a factor of $1.3$. The case delivers the lever the criterion asked for, and adds a finding the criterion could not anticipate: with the lever present, the static compliance frontier need not be a continuum at all. On this task it collapses onto a single constant weight --- the most expensive schedule in the action space --- and the learned schedules become the only compliant saving beyond that corner.

\subsection{Case setup and tolerance anchoring}\label{sec:nacasetup}
\begin{figure}[pos=t]
\centering
\includegraphics[width=0.7\textwidth]{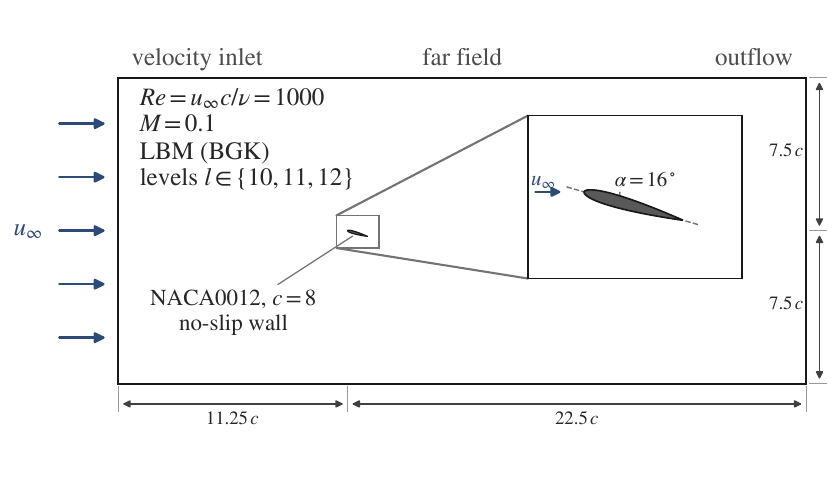}
\caption{Case II setup: NACA0012 airfoil ($c=8$, no-slip wall) at $\alpha=16^\circ$ and $Re_c=1000$ (training point), lattice Boltzmann discretization with refinement levels $l\in\{10,11,12\}$ and a fixed $l=12$ wall band of $0.375c$. The domain spans $11.25c$ upstream, $22.5c$ downstream, and $\pm7.5c$ laterally; inflow at $M=0.1$, far-field lateral boundaries, outflow downstream. Inset: airfoil close-up with the chord line and the geometric angle of attack against the axial inflow.}
\label{fig:nacasetup}
\end{figure}

The airfoil has chord $c=8$ lattice units with the angle of attack built into the surface triangulation (the inflow stays axial), and is computed with the BGK D2Q9 solver and interpolated bounce-back wall treatment~\citep{bouzidi2001momentum} of Case~I at $M=0.1$; the grid-refinement interface uses the Eitel-Amor scheme~\citep{eitel2013lattice}. The domain spans $11.25c$ upstream, $22.5c$ downstream, and $\pm7.5c$ laterally (Figure~\ref{fig:nacasetup}). The background mesh is uniform at $l_{\min}=10$; the sensor-controlled band extends to $l_{\max}=12$, and a fixed wall band of $0.375c$ around the airfoil is pinned at $l=12$ independently of the weight, the analogue of the cylinder's discrete interface band. The uniformly refined $l=12$ reference comprises $4.56\times10^6$ cells; the adapted chain operates at $\approx4\times10^5$ cells, so conventional AMR already delivers a $91\%$ saving before any learning. The observation is the probe design of Section~\ref{sec:obs} applied unchanged: $35$ POD--QR probes recording $(u,v)$, relocated around the airfoil wake, plus the three augmented state scalars ($73$ dimensions).

The coarsening floor is itself a sensor-visibility decision. An initially attempted $l_{\min}=9$ background biased the mean drag by $-8\%$ against the uniform reference, essentially uniformly over the whole weight range: the vorticity sensor cannot see the irrotational pressure field that the coarse background under-resolves, so no schedule could recover the bias. The floor was therefore raised to $l=10$ before any training. What a threshold policy can schedule is bounded by what its sensor can see; we treat this as part of the task specification rather than a solver detail.

The agent acts every $250$ solver steps (adaptation every $100$), scheduling $w=2+a\in[1,3]$. One training episode covers $30$ actions ($7{,}500$ steps, about three shedding periods) from a developed-flow snapshot; the drag reference is the uniform chain advanced over the identical window. Two protocol details differ from the earlier cases. First, the windowed error is a $K=10$ block window: the mean of the last ten actuation-block drags is compared against the reference block means ($\approx2{,}500$ steps, one shedding period), which makes the statistic shedding-phase independent; every schedule in this section, learned or static, is scored identically under it (Appendix~\ref{app:stats}). Second, each algorithm was trained once (seed $42$: $484$ episodes for PPO, $400$ each for DDPG and TD3) rather than over the multi-seed matrix of Case~I; the conclusions below rest not on seed repetition but on the deterministic long-horizon test. The tolerance $\varepsilon=3\%$ is anchored on pinned-weight probes at the episode start: constant $w=1$ sits at $\bar e\approx2.0\%$, constant $w=3$ at $\approx3.5\%$, so the intended optimum lies inside the band, just short of the violating plateau --- the same plateau-edge philosophy as the earlier cases.

\subsection{Training dynamics}
\begin{figure}[pos=H]
\centering
\includegraphics[width=0.9\linewidth]{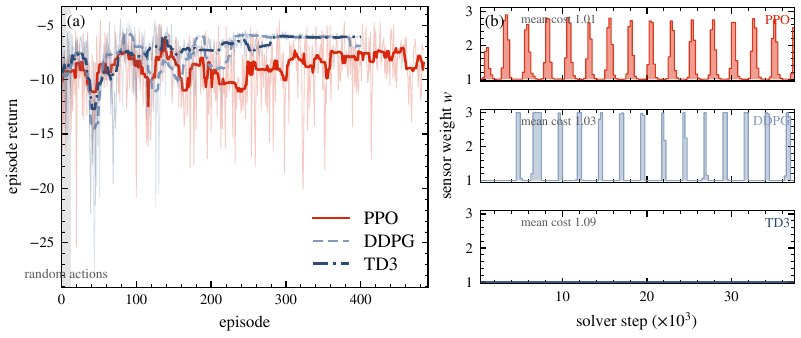}
\caption{(a) Training returns of the airfoil case (PPO $484$, DDPG and TD3 $400$ episodes; one seed per algorithm), shown as $15$-episode rolling medians over the raw returns. The annotated band marks the uniformly random-action warm-up of the off-policy runs (episodes $1$--$12$), retained in the data; curves comparable within an algorithm only (Section~\ref{sec:algo}). (b) Deployed action schedules of the deterministic $150$-action test of Section~\ref{sec:nacatest} (held-value blocks, one strip per algorithm, mean cost per strip): TD3 locks at the refinement bound; DDPG interleaves brief $w\approx3$ pulses into a $w\approx1$ baseline; PPO operates at $w\approx1$ with periodic lifts. Exact values, unsmoothed.}
\label{fig:nacatrain}
\end{figure}

Figure~\ref{fig:nacatrain}(a) shows the per-episode returns of the three training runs ($\approx21$\,s per episode on $1{+}40$ ranks; the three training runs ran concurrently on the node). The DDPG and TD3 curves begin with twelve uniformly random-action episodes, shown as an annotated band. In the mature regime (last fifty episodes) the three algorithms settle into separated operating regimes: TD3 converges onto the locked schedule $\langle w\rangle=1.01$ at mean cost $1.014$ and a $1.77\%$ mean windowed error; DDPG operates at $\langle w\rangle=1.24$ ($1.83\%$, cost $0.993$); PPO operates closest to the constraint at $\langle w\rangle=1.43$ ($2.12\%$, cost $0.966$). The barrier prices proximity to the tolerance accordingly, so the terminal return ordering (DDPG and TD3 above PPO) reflects risk preference as much as policy quality, and is again read only within curves. What the returns cannot show is whether each posture survives a longer horizon; that question decides the ranking.

\subsection{Deterministic test at five times the trained horizon}\label{sec:nacatest}
\begin{figure}[pos=H]
\centering
\includegraphics[width=\linewidth]{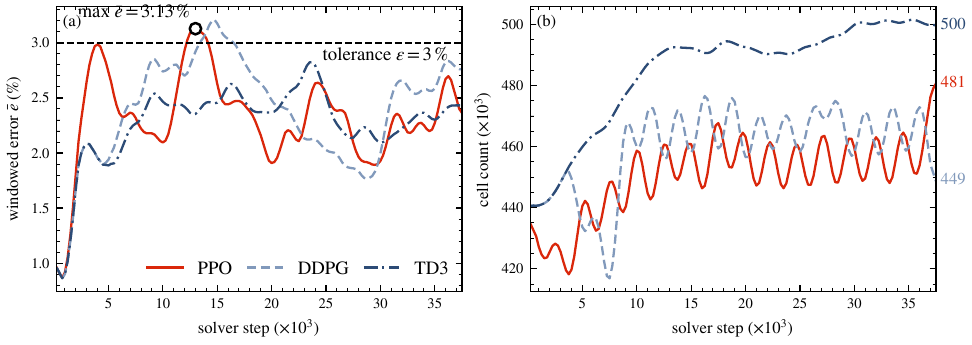}
\caption{Deterministic $150$-action airfoil test (action schedules in Figure~\ref{fig:nacatrain}(b); display smoothing per Appendix~\ref{app:stats}). (a) Windowed error against the tolerance $\varepsilon=3\%$; the circled point marks the maximum unsmoothed error. (b) Cell count with end levels: the wake growth beneath all schedules is the cost-side horizon effect of Section~\ref{sec:nacatest}.}
\label{fig:nacaerr}
\end{figure}

The final checkpoints were evaluated deterministically over $150$ actions ($37{,}500$ steps, five times the trained horizon) from a shared handoff grid, with identical restart, reference, and scoring for every schedule in Table~\ref{tab:nacatest150}. All deployed policies remain essentially compliant: the locked TD3 schedule violates once in $150$ actions; the DDPG and PPO schedules violate on $12/150$ each (Figure~\ref{fig:nacaerr}). The ranking is decided on cost: PPO's periodic-lift schedule ($\langle w\rangle=1.44$) runs at $\langle c\rangle=1.011$, DDPG's intermittent pulses at $1.030$, and TD3's locked corner at $1.088$ (Figure~\ref{fig:nacatrain}(b)).

The off-policy picture differs from the cylinder cases in one respect: the DDPG policy sustains a genuine intermittent-pulse schedule --- a $w\approx1$ baseline with brief $w\approx3$ excursions --- at full compliance parity with PPO, though $1.9\%$ more expensive. Modulation is therefore not exclusively reachable by the stochastic-policy algorithm; on this task a healthy off-policy run also finds it. TD3's locked-$w{=}1$ policy is the conservative reference. The fourth row of the table records a checkpoint-selection sensitivity rather than an algorithmic verdict: the runner-criterion ``best'' checkpoint (frozen near episode $52$; the training optimum near episode $290$ was not saved) is the weakest schedule of the table --- precisely the failure mode the deterministic pre-deployment protocol of Section~\ref{sec:algo} exists to catch.

\begin{table}[pos=H]
\caption{Deterministic $150$-action evaluation at $Re_c=1000$ ($\varepsilon=3\%$): deployed policies (top) and constant-weight baselines (bottom) under the identical chain, restart, reference, and scoring. The pinned $w=1.0$ chain and the locked TD3 policy produce statistically identical trajectories (integrated return $-41.98$ in both).}
\label{tab:nacatest150}
\centering
\begin{tabular}{llcccccc}
\hline
Schedule & & $\langle\bar e\rangle$ & $\max\bar e$ & steps $\bar e>\varepsilon$ & $\langle w\rangle$ & $\langle c\rangle$ \\
\hline
TD3 (final)          &  & $2.27\%$ & $3.02\%$ & $1/150$   & $1.00$ & $1.088$ \\
DDPG (final)         &  & $2.39\%$ & $3.30\%$ & $12/150$  & $1.38$ & $1.030$ \\
PPO (final)          &  & $2.32\%$ & $3.18\%$ & $12/150$  & $1.44$ & $1.011$ \\
PPO (best checkpoint)&  & $2.34\%$ & $4.05\%$ & $54/150$  & $1.45$ & $1.001$ \\
\hline
const $w=1.0$ &  & $2.27\%$ & $3.03\%$ & $1/150$   & $1.000$ & $1.088$ \\
const $w=1.5$ &  & $4.04\%$ & $4.54\%$ & $139/150$ & $1.500$ & $0.987$ \\
const $w=3.0$ &  & $4.05\%$ & $4.90\%$ & $137/150$ & $3.000$ & $0.834$ \\
\hline
\end{tabular}
\end{table}

The test also exposes a cost-side horizon effect, the complement of the accuracy horizon of Section~\ref{sec:horizon}. Over $37{,}500$ steps the separated wake lengthens, and even the locked $w=1$ schedule drifts from $4.46\times10^5$ to $5.02\times10^5$ cells (its last-ten-action cost reaches $1.12$). The training-era cost of $\approx1.0$ was an artifact of the $30$-action episode, which restarts from the same mesh each time: a short episode hides not only the delayed error of coarsening but the slow growth of the refined region itself. Episode sizing must therefore clear the slowest physical time scale the cost is meant to track, not only the error-incubation one.

\subsection{Static-frontier collapse: timing as the only compliant saving}\label{sec:nacafrontier}
\begin{figure}[pos=H]
\centering
\includegraphics[width=\linewidth]{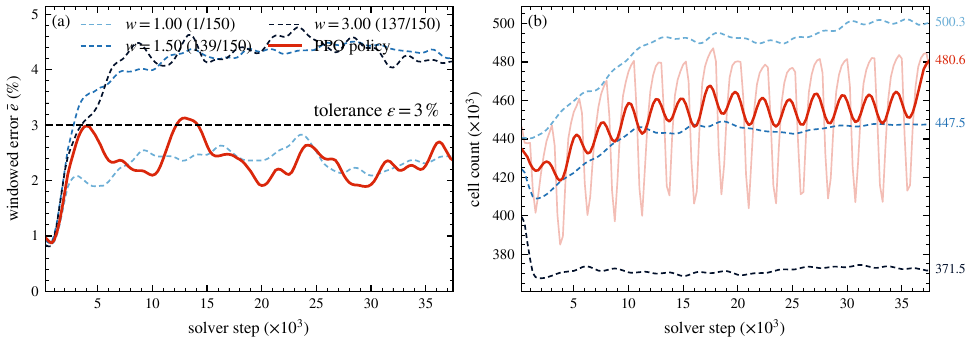}
\caption{Constant-weight baselines versus the deployed PPO schedule on the airfoil (identical chain, restart, reference, and horizon; $150$ actions; violation counts in parentheses; dashed curves violate; display smoothing per Appendix~\ref{app:stats}). (a) Windowed error: every constant $w>1$ violates, while the policy at essentially the same mean weight stays inside. (b) Cell count: the policy operates between the compliant $w=1$ and the failing $w\geq1.5$ schedules.}
\label{fig:nacaconstw}
\end{figure}

Three constant-weight chains ($w=1.0$, $1.5$, $3.0$) were run under the identical protocol --- same chain, restart, reference, and scoring, with the fixed action commanded at every step --- giving the static baseline the policy evaluations are compared against (Table~\ref{tab:nacatest150}, bottom; Figure~\ref{fig:nacaconstw}). The static sweep first answers the cost-lever criterion: the mean cost falls from $1.088$ at $w=1$ to $0.834$ at $w=3$, a full-lever ratio of $1.3\times$ in cell count, against the $4\%$ of Case~I. The lever this case was designed to expose exists.

It is nevertheless statically unusable beyond the first step. Constant $w=1$ is the only tested compliant schedule ($1/150$ violations) --- and it is simultaneously the most expensive schedule the action space offers. Constant $w=1.5$ already fails on $139/150$ actions, and its error has saturated: relaxing further to $w=3$ changes the mean windowed error from $4.04\%$ to $4.05\%$. The frontier between compliance and violation lies between $w=1$ and $w=1.5$, and it is crossed abruptly --- there is no static middle in which a fixed weight trades a little accuracy for a little economy.

The learned schedules occupy precisely that forbidden middle (Figure~\ref{fig:nacaconstw}). PPO, operating at $\langle w\rangle=1.44$ --- essentially the mean of the failing $w=1.5$ static --- holds $138/150$ compliant actions at $\langle c\rangle=1.011$: $2.4\%$ above the failing static, but $7.1\%$ below the only compliant one. DDPG reaches the same compliance at $1.030$. The mechanism is the intermittent coarsening of Section~\ref{sec:deploy} exercised on a substantial cost lever: the schedule operates at $w\approx1$ and lifts the weight as the windowed error builds toward the tolerance, reclaiming cells in windows the flow state identifies as tolerant --- timing, not weight selection, converts the lever into compliant savings. As a cross-check of the machinery, the pinned $w=1.0$ chain and the locked TD3 policy produce statistically identical trajectories down to the integrated return ($-41.98$ in both), an end-to-end confirmation that a trained saturated policy and a pinned constant command the same schedule.

\begin{figure}[pos=H]
\centering
\includegraphics[width=\linewidth]{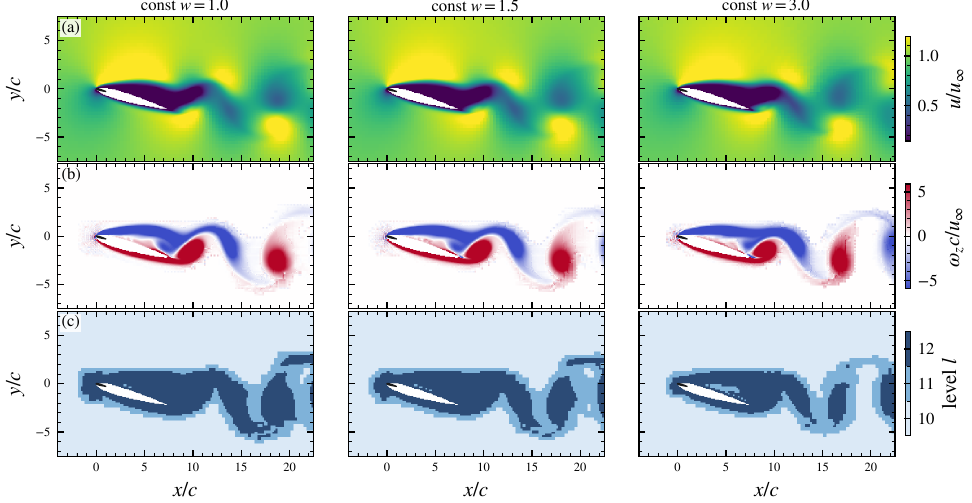}
\caption{End states of the three constant-weight airfoil chains after $150$ actions (solver step $67{,}502$; leaf-cell reconstruction from restart snapshots). (a) Streamwise velocity $u/u_\infty$; (b) vorticity $\omega_z c/u_\infty$; (c) instantaneous refinement level: relaxing $w$ from $1$ to $3$ strips the $l=12$ region from the outer wake down to the fixed wall band.}
\label{fig:nacafield}
\end{figure}

Figure~\ref{fig:nacafield} shows the field counterpart of the static sweep: the end states of the three constant-weight chains. At $w=1$ the finest level blankets the shear layers and the near wake; relaxing to $w=1.5$ strips it from the outer wake; at $w=3$ the $l=12$ region has retreated to the fixed wall band and the wake is carried by the coarser levels --- the geometric counterpart of the $1.3\times$ cost lever and of the error saturation beyond $w=1$. With the static frontier mapped, the remaining question is whether these findings survive a change of discretization and flow physics; the transonic case takes it up.

\section{Case III: transonic cylinder with dual-sensor control (M=0.85, FVM)}\label{sec:case2}
The third case was designed around the cost-lever criterion of Section~\ref{sec:lever}: a transonic circular cylinder at $M=0.85$ and $Re_D=240$, computed with the finite-volume solver of Section~\ref{sec:fvm}, with a refinement hierarchy deep enough and an action space wide enough that mesh saving is genuinely at stake.

\subsection{Case setup and dual-sensor action space}\label{sec:tzhsetup}
\begin{figure}[pos=t]
\centering
\includegraphics{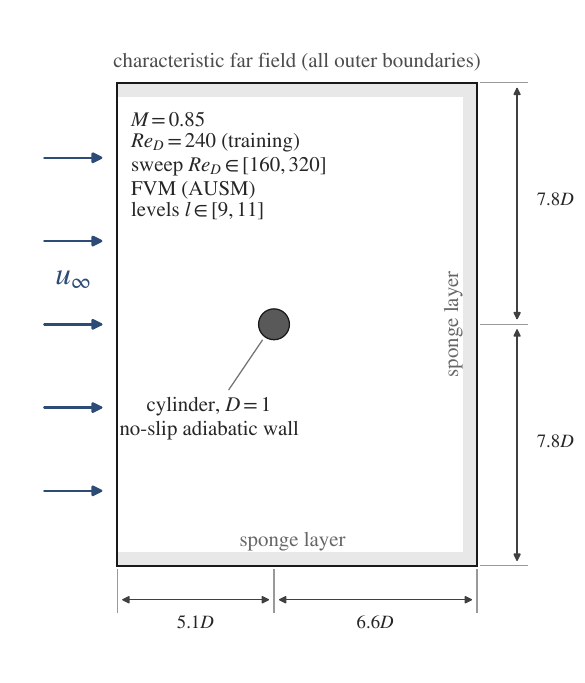}
\caption{Case III setup: transonic cylinder ($D=1$, no-slip adiabatic wall) at $M=0.85$, $Re_D=240$ (training point; zero-shot sweep over $Re_D\in[160,320]$), finite-volume discretization with refinement levels $l\in[9,11]$. The domain spans $5.1D$ upstream, $6.6D$ downstream, and $\pm7.8D$ laterally; all outer boundaries are characteristic far-field conditions, with sponge layers (shaded) on the downstream and lateral sides.}
\label{fig:case2setup}
\end{figure}

The configuration is sketched in Figure~\ref{fig:case2setup}. The flow combines periodic vortex shedding with moving shocks and shear-layer compression, so two continuous sensors are exposed to the agent: the vorticity sensor of Eq.~\eqref{eq:vortsensor} and the derivative sensor of Eq.~\eqref{eq:derivsensor} applied to the pressure. The agent controls both weights, $\mathbf{w}=(w_\omega,w_p)=3+2a\in[1,5]^2$, under the slew limit of Section~\ref{sec:mdp}, with the refinement ceiling at $l_{\max}=11$ and dynamic load balancing after every adaptation. One action spans $600$ solver steps ($3$ adaptation calls); an episode covers $22$ actions from a frozen developed-flow snapshot, about $1.9$ shedding periods. The observation uses $60$ POD--QR probes recording $(u,v,p)$, plus the four state scalars, giving $o_t\in\mathbb{R}^{184}$. The underlying configuration (boundary conditions and inflow treatment for the transonic regime) was ported from an in-house reference setup and validated against it ($St=0.172$, $\bar C_D\approx1.94$ at the training point).

The domain size is a deliberate choice for training affordability rather than a physical necessity: the compact domain keeps the adapted chains at $O(4\times10^5)$ cells, so that the hundreds of episodes of the training runs remain affordable. The choice is validated in Appendix~\ref{app:xldomain}: on a domain enlarged by a factor of two about the cylinder at identical physical resolution (every level raised by one), the reference drag level shifts by only $+0.44\%$, and the deployed policy transfers zero-shot to the enlarged domain with its operating point intact --- error at the $\varepsilon$ floor, unchanged cost plateau, and nearly coincident action trajectories. Training on the compact domain and evaluating on the enlarged one is therefore a sound protocol: the policy learns the flow, not the boundaries.

Two numbers define the task. The tolerance was calibrated from a static $w$-sweep at the episode start: the windowed-error floor is $0.017\%$ at $\mathbf{w}=(2,2)$ and rises through $\approx0.04\%$ at $\mathbf{w}=(3,3)$ to $0.08$--$0.24\%$ at $\mathbf{w}=(5,5)$. The tolerance is set at $\varepsilon=0.05\%$, again placing the intended optimum at the plateau edge. The same sweep fixes the cost anchors: $4.4\times10^{5}$ cells at $\mathbf{w}=(1,1)$ down to $1.74\times10^{5}$ at $(5,5)$, a cost lever of $\approx2.5\times$ in contrast to the $4\%$ of Case~I. Here, learned mesh saving is a meaningful objective.

\subsection{Training runs and saturation pathology}
\begin{figure}[pos=H]
\centering
\includegraphics[width=\linewidth]{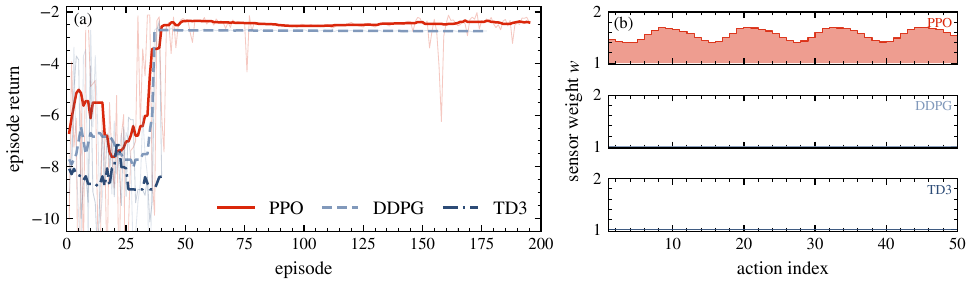}
\caption{(a)~Training curves of the $22$-action transonic run (rolling medians of raw returns; curves comparable within an algorithm only): TD3 and DDPG exhibit saturation collapses onto action-space corners; PPO converges to a modulating policy. (b)~The deployed $50$-action schedules of the three trained policies (deterministic rollouts, unsmoothed): PPO sustains a phase-locked modulation of the sensor weight, while the saturated TD3 and DDPG schedules pin at the refinement bound $w{=}1$.}
\label{fig:tzhtrain}
\end{figure}

Two complete training runs were performed. The first used $10$-action episodes; its deficiency is the subject of Section~\ref{sec:horizon}. The main run used $22$-action episodes, and its training curves are shown in Figure~\ref{fig:tzhtrain}; each algorithm was repeated over three independent seeds under the identical protocol, with all runs converging to the same return plateau within about $50$ episodes (Appendix~\ref{app:settings}, Figure~\ref{fig:seeds}(b)).

The algorithm picture of Case~I repeats in sharpened form. PPO is again the only algorithm that learns an actively modulating compliant schedule, while TD3 and DDPG suffered, across their runs, three independent saturation collapses: the actor output drifts onto the $\tanh$ bound, the deterministic policy pins at an action-space corner, and learning effectively stops. One TD3 seed additionally locked into a deterministically repeating crash trajectory, re-entering the same failed episode after every restart until reseeded. The slew limiter of Section~\ref{sec:mdp} aggravates this failure mode as a side effect: once the actor saturates, the additive exploration noise is largely absorbed by the rate limit before it reaches the solver. The replay buffer then stops containing informative counterfactuals precisely when the policy most needs them.

The deterministic $50$-action evaluations make the gap quantitative: the final TD3 and DDPG policies sit exactly at $\mathbf{w}=(1,1)$ for the entire rollout (the refine-everything corner), yielding compliant but expensive meshes ($3/50$ violating steps at $109\%$ of the initial cell count, i.e., zero saving). In Case~I, with its flat lever, that corner cost the off-policy methods only a few percent of the cells; here, with a substantial cost lever, it forfeits the task entirely. The stochastic-policy algorithm that kept exploring wins by a margin that grows with the lever.

\subsection{The accuracy-horizon effect}\label{sec:horizon}
\begin{figure}[pos=H]
\centering
\includegraphics{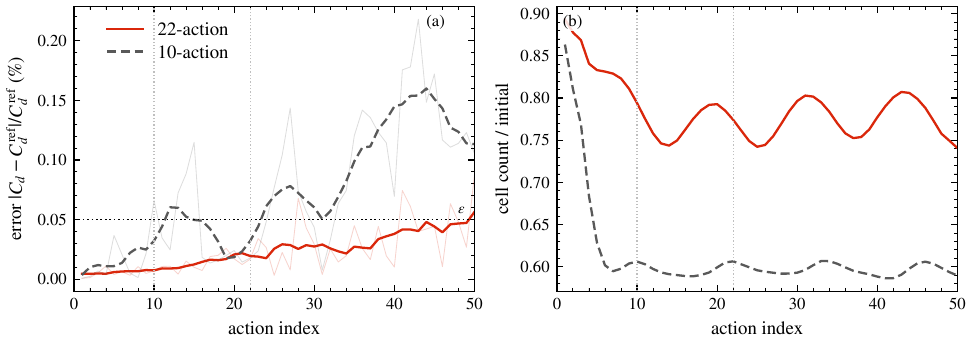}
\caption{Accuracy horizon effect: $50$-action deterministic rollouts of the $10$-action-trained policy versus the $22$-action-trained policy (error traces: 7-action moving average bold, raw faint). The short-horizon policy's cheap schedule accumulates error beyond its trained window; the long-horizon policy holds the tolerance with a moderate cost increase.}
\label{fig:tzhhorizon}
\end{figure}

The first run produced a policy that looked excellent on its own horizon and failed beyond it. Evaluated over $50$ actions, the policy trained on $10$-action episodes violates the tolerance on $25/50$ steps while operating very cheap meshes ($61\%$ of the initial cell count); the policy trained on $22$-action episodes, evaluated identically, violates on $2/50$ steps at $81\%$ (Figure~\ref{fig:tzhhorizon}). The mechanism is an \emph{accuracy horizon}: on a freshly coarsened mesh the drag error does not appear instantly. The solution degrades over roughly one shedding period as under-resolved structures advect through the wake, so roughly ten actions pass before the asymptotic error of a coarse schedule becomes visible in $\bar e_t$. A $10$-action episode therefore never shows the agent the delayed consequence of its own coarsening: the training-time error landscape is systematically optimistic, and the learned policy collects cost savings whose accuracy cost materializes only after the episode ends. Extending the horizon to $22$ actions brings this cost inside the episode, and the policy immediately learns to account for it. The practical rule is that the episode must exceed the physical memory of the worst admissible mesh: in this flow, roughly one shedding period of error incubation plus enough steps for the barrier term to integrate the consequence.

\subsection{Phase-locked modulation policy}\label{sec:phaselock}
\begin{figure}[pos=H]
\centering
\includegraphics[width=\linewidth]{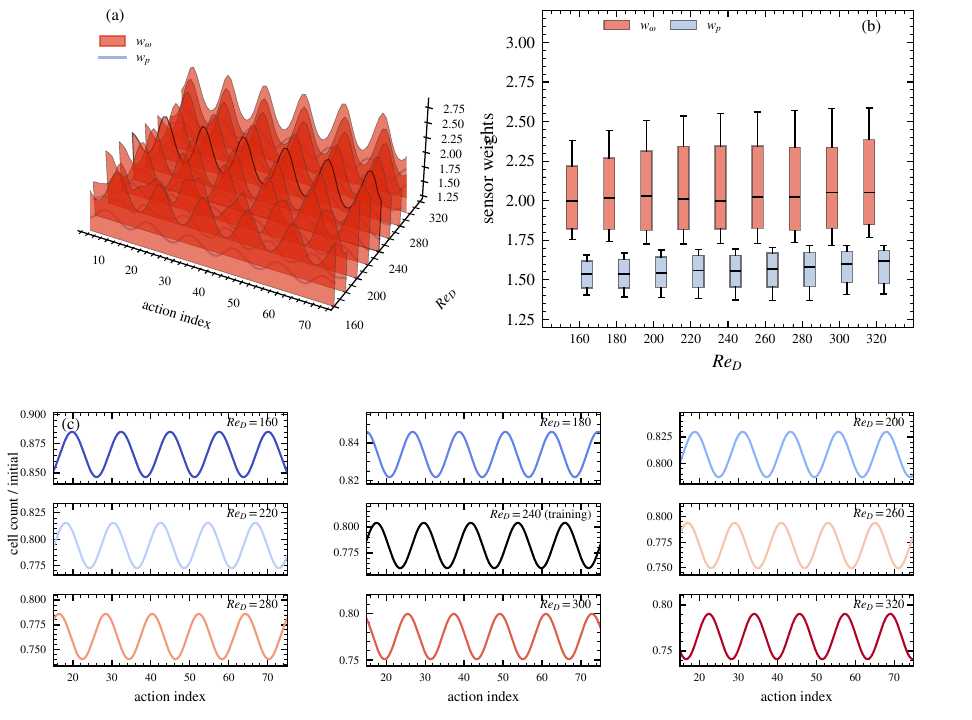}
\caption{Action schedules of the PPO policy across the Reynolds sweep (display smoothing per Appendix~\ref{app:stats}). (a) Both sensor weights as a three-dimensional waterfall over action index and $Re_D$: filled ridges show $w_\omega$ with the $w_p$ trajectory overlaid on each ridge plane; the training point is outlined in black. The period stretching with the local shedding period (phase fan: ridge crests drifting across $Re_D$) and the phase locking of the two weights are directly visible. (b) Per-$Re_D$ distributions of both weights (boxes: interquartile range and median; whiskers: $1.5\,$IQR): the modulation amplitude is Reynolds-invariant. (c) Cell count relative to the initial mesh at each $Re_D$, shown from the amplitude-settled region (action $\ge15$) as an equalized-amplitude sinusoid.}
\label{fig:tzhactions}
\end{figure}

The deployed PPO policy is not a static compromise weight: it modulates both weights periodically, locked to the vortex-shedding phase (Figure~\ref{fig:tzhactions}). With $\approx6$ actions per half shedding period (one vortex detachment, one drag-oscillation cycle), the policy tightens the thresholds as each vortex detaches and the shear layer carries the dominant error production, and relaxes them in between. Two observations establish that this is closed-loop behavior rather than a memorized clock pattern. First, across the Reynolds sweep of Section~\ref{sec:tzhsweep} the modulation amplitude is invariant while its period stretches with the local shedding period, visible in Figure~\ref{fig:tzhactions} as the ridge crests drifting across $Re_D$ (a phase fan). The policy follows the flow it observes, not the action index. Second, the same fan collapses when plotted against shedding phase instead of action count. This is the dual-sensor analogue of the intermittent-release behavior of Case~I, now expressed as a continuous limit cycle because the tighter tolerance leaves no slack for discrete release events.

\begin{figure}[pos=H]
\centering
\includegraphics{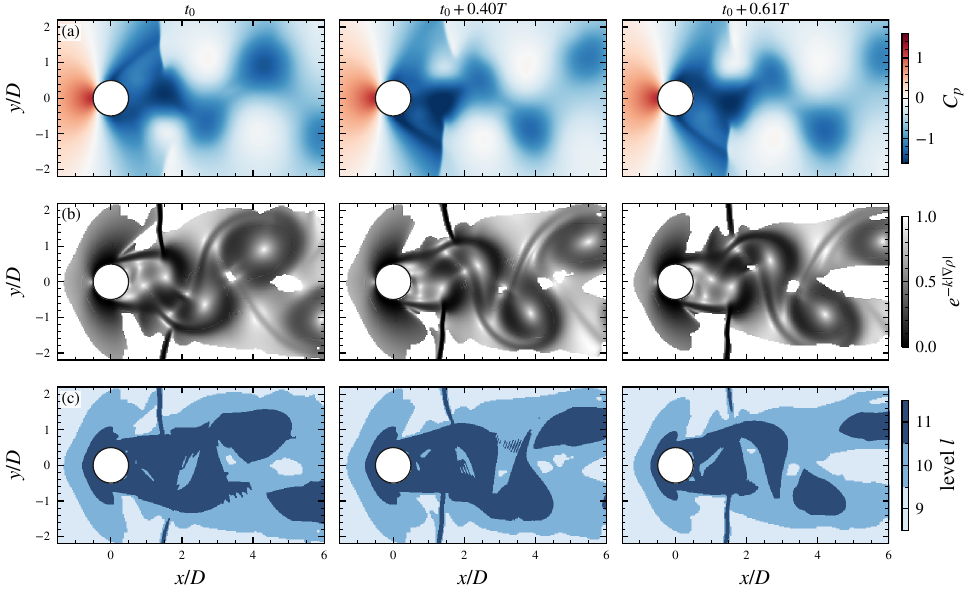}
\caption{Case III, deployed dual-sensor policy at three shedding phases (columns; offsets mod the shedding period $T=7141$ solver steps). (a) Pressure coefficient $C_p$; (b) numerical schlieren $e^{-k|\nabla\rho|}$; (c) instantaneous refinement level: the $l=11$ band tracks the $\lambda$-shock, the separating shear layers, and the vortex cores simultaneously. Leaf-cell-resolution rendering of restart snapshots from the training-point chain.}
\label{fig:case2field}
\end{figure}

What this modulation is \emph{for} is not obvious from the training point alone; the fixed-weight comparison of Section~\ref{sec:tzhstatics} will show that its contribution is not accuracy (a frozen weight at the policy's mean beats it pointwise) but solver survival across the operating range. Figure~\ref{fig:case2field} shows the controlled fields at three shedding phases: the $l=11$ band locks simultaneously onto the $\lambda$-shock, the separating shear layers, and the convecting vortex cores, the visual counterpart of the two sensors' division of labor.

\subsection{Reynolds sweep: margin-based generalization}\label{sec:tzhsweep}
\begin{figure}[pos=H]
\centering
\includegraphics{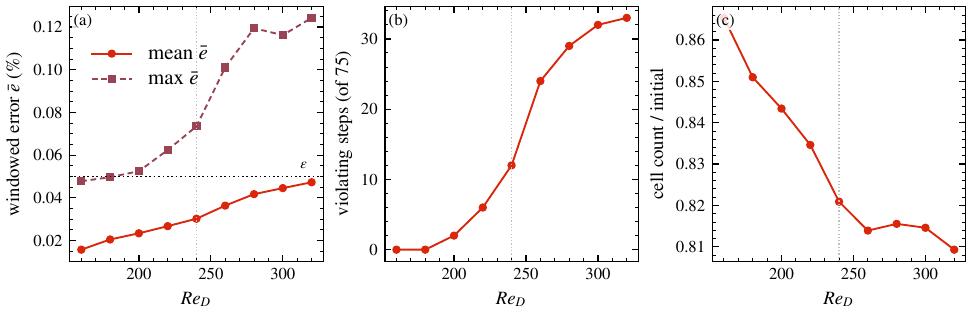}
\caption{Nine-point Reynolds sweep summary of the transonic PPO policy: (a) mean and maximum windowed error against the tolerance; (b) violating steps; (c) mean cell count relative to the initial mesh.}
\label{fig:tzhsweep}
\end{figure}

\begin{figure}[pos=H]
\centering
\includegraphics{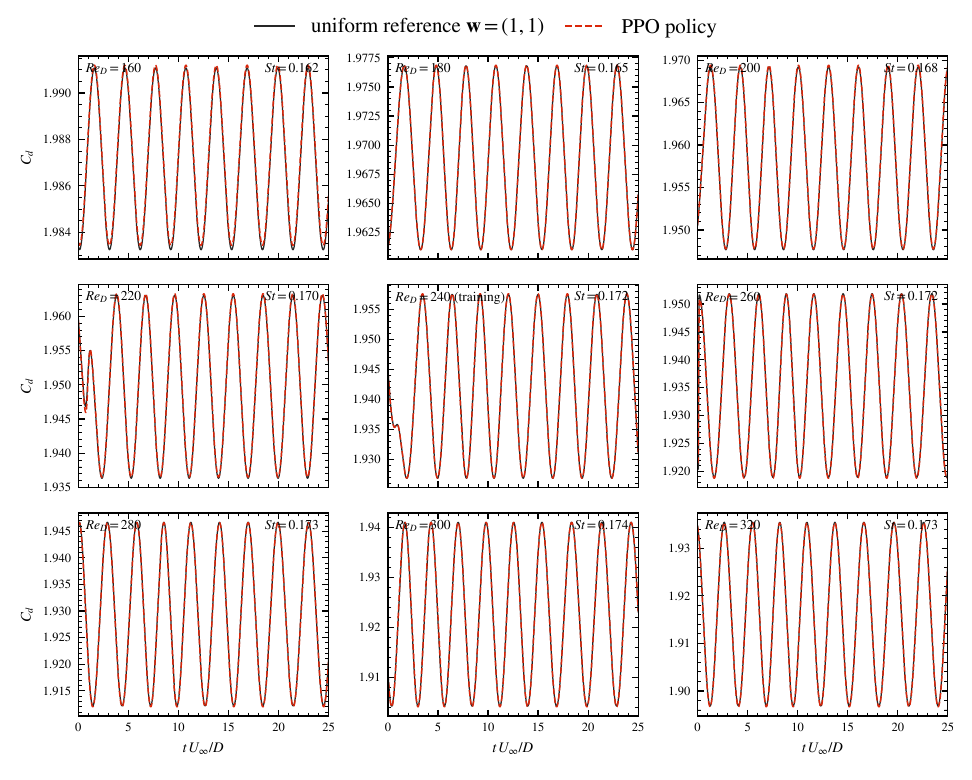}
\caption{Drag histories across the sweep, band-pass reconstructed at the shedding frequency with equalized amplitude for display (true frequency and phase preserved; identical processing for policy and reference signals, which also removes the common-mode domain-acoustic oscillation of period $\approx33{,}500$ steps; Appendix~\ref{app:stats}). All quantitative errors and Strouhal numbers in the text are computed from the unprocessed signals.}
\label{fig:tzhcd}
\end{figure}

The $Re_D=240$-trained PPO policy was evaluated zero-shot at nine Reynolds numbers $Re_D\in\{160,180,\dots,320\}$ over $75$ actions, each against its own uniform reference chain (Table~\ref{tab:tzhsweep}, Figure~\ref{fig:tzhsweep}). A measurement note: the raw transonic drag signals carry a slow $\pm1\%$ oscillation with a $\approx33{,}500$-step period, identified as a domain acoustic standing mode (it modulates lift and drag coherently and appears identically in the uniform references). The quantitative comparison removes this common mode from both signals before the error is formed (Appendix~\ref{app:stats}), and the force figures state explicitly where this filtering is applied. Figure~\ref{fig:tzhcd} shows the reconstructed drag histories for the nine conditions under this processing.

\begin{table}[pos=H]
\caption{Zero-shot Reynolds sweep of the $Re_D=240$-trained PPO policy ($75$ actions, $\varepsilon=0.05\%$). The policy completes all nine conditions; at $Re_D=180$ it operates beyond the fixed-weight stability threshold of Section~\ref{sec:blindspot}.}
\label{tab:tzhsweep}
\centering
\begin{tabular}{ccccccc}
\hline
$Re_D$ & $\langle\bar e\rangle$ & $\max\bar e$ & steps $\bar e>\varepsilon$ & $\langle w_\omega\rangle$ & $\langle w_p\rangle$ & $\langle c\rangle$ \\
\hline
160 & $0.016\%$ & $0.048\%$ & $0/75$  & $2.03$ & $1.54$ & $0.865$ \\
180 & $0.020\%$ & $0.051\%$ & $0/75$  & $2.05$ & $1.54$ & $0.851$ \\
200 & $0.023\%$ & $0.053\%$ & $2/75$  & $2.07$ & $1.55$ & $0.843$ \\
220 & $0.027\%$ & $0.062\%$ & $6/75$  & $2.08$ & $1.55$ & $0.835$ \\
240 & $0.030\%$ & $0.074\%$ & $12/75$ & $2.08$ & $1.56$ & $0.821$ \\
260 & $0.036\%$ & $0.101\%$ & $24/75$ & $2.09$ & $1.56$ & $0.814$ \\
280 & $0.042\%$ & $0.119\%$ & $29/75$ & $2.09$ & $1.56$ & $0.816$ \\
300 & $0.045\%$ & $0.116\%$ & $32/75$ & $2.09$ & $1.58$ & $0.815$ \\
320 & $0.047\%$ & $0.124\%$ & $33/75$ & $2.13$ & $1.58$ & $0.809$ \\
\hline
\end{tabular}
\end{table}

The generalization pattern differs qualitatively from Case~I. There, the policy \emph{adapted}: the weight tracked the Reynolds number inside a window and failed on both sides of it. Here the mean weights are nearly Reynolds-invariant ($\langle w_\omega\rangle=2.03$--$2.13$ across a factor-two Reynolds range): the policy carries a fixed schedule-plus-margin, and the sweep simply spends that margin monotonically. Toward lower Reynolds numbers the flow is easier to resolve than the training point, so compliance \emph{improves} beyond the training performance ($0/75$ at $Re_D=160$ vs.\ $12/75$ at the training point). Toward higher Reynolds numbers the fixed schedule falls progressively short ($33/75$ at $Re_D=320$), with the mean error growing smoothly and roughly linearly in $Re_D$. The degradation is monotone and asymmetric, with no window and no self-flagging action signature: the action statistics barely move. Margin-based generalization of this kind is benign on the easy side and silently insufficient on the hard side. This is acceptable when, as here, the error trace itself is monitored, but it offers none of the out-of-distribution self-diagnostics that the adaptive policy of Case~I provided. One sweep condition, $Re_D=180$, additionally probes a boundary of a different nature: the policy remains compliant there, but every fixed-weight baseline crashes, which is the subject of Section~\ref{sec:blindspot}.

\subsection{A stability limit that the tolerance reward does not account for (Re$_D$=180)}\label{sec:blindspot}
At $Re_D=180$, inside the otherwise benign low-Reynolds side of the sweep, the solver's stability boundary enters the explored weight range. Every fixed-weight baseline crashes there (Table~\ref{tab:tzhstatics}), and the failures are strictly reproducible: the crashed chains terminate with an invalid state at the same physical location, a shear-layer cell at $(x,y)\approx(10.36,4.24)$, coincident with a location of strong acoustic reflection at this Reynolds number. A fixed-weight bracketing isolates a sharp stability threshold between $(1.5,1.2)$ and $(1.7,1.35)$: $\mathbf{w}=(2.5,2.0)$, $(2.0,1.5)$, and $(1.7,1.35)$ all crash, while $(1.5,1.2)$ completes all $75$ actions with zero violations. The learned policy operates near $\mathbf{w}\approx(2.1,1.6)$, on the statically \emph{unstable} side of that threshold, and nevertheless completes the condition with zero violations (Table~\ref{tab:tzhsweep}).

The diagnosis matters more than the incident. The tolerance reward of Eq.~\eqref{eq:reward} encodes \emph{accuracy}: every term is a function of the drag error and the cell count. Numerical \emph{stability} appears nowhere in it, and at the training point this omission is invisible because every schedule in the explored range is stable: the margin between the accuracy optimum and the stability boundary is wide, and the agent never learns that the boundary exists. $Re_D=180$ is the Reynolds number at which that unobserved boundary migrates into the operating range of the learned schedule. That the policy survives the passage is owed to its phase-locked modulation, which keeps this cell from accumulating an invalid state (Section~\ref{sec:tzhstatics}). The reward never selected for this behavior directly and therefore cannot guarantee it under further shift. For deployment, the result argues for treating mesh scheduling as a constrained-RL problem with an explicit stability margin, by penalizing proximity to invalid states or by bounding the schedulable weights with an offline-certified stability envelope (as our fixed-weight bracketing does post hoc), rather than relying on an accuracy tolerance to keep the solver implicitly safe. We record this as a general caveat for tolerance-style rewards in solver-in-the-loop learning: \emph{a reward that only sees accuracy will spend stability margin as if it were free}. The next subsection maps at how many conditions of the sweep this same cell terminates the fixed-weight schedules, including at the training point itself.

\subsection{Fixed-weight baselines: the accuracy--economy--survival trilemma}\label{sec:tzhstatics}
The static-baseline question of Section~\ref{sec:statictransfer} is repeated here, where margin has a real price. Three fixed weight pairs were run under the identical protocol (same restarts, phases, and references as the policy evaluations; $75$ actions, $24$ ranks): $\mathbf{w}=(2.0,1.5)$, the policy's own mean operating point frozen; $\mathbf{w}=(2.5,2.0)$, a cheaper setting; and, at the training point, $\mathbf{w}=(3.0,3.0)$, which the short calibration sweep of Section~\ref{sec:tzhsetup} had rated marginally compliant. Static errors are quoted on the raw signals, the policy's on the common-mode-filtered signals of Appendix~\ref{app:stats}; the filtering can only improve the static numbers, so the comparison below is conservative in the baselines' favor.

At the training point the statics dominate wherever they survive. $(2.0,1.5)$ holds the tolerance on all $75$ actions with a mean windowed error of $0.006\%$ (five times below the policy) at $3\%$ fewer cells, and $(2.5,2.0)$ undercuts the policy's cell count by $17\%$ at fewer violations ($8/75$ vs.\ $12/75$). The third baseline tells the other half of the story: $(3.0,3.0)$, rated compliant by the episode-start calibration, coarsens the mesh to $2.1\times10^{5}$ cells and then crashes the solver at action $64$, in the same shear-layer cell as the $Re_D=180$ fixed-weight failures of Section~\ref{sec:blindspot}. This abrupt stability limit is thus present in the weight axis of the training point itself, invisible to short calibrations for the same reason coarse-mesh error is invisible to short episodes (Section~\ref{sec:horizon}): its incubation outlives the calibration window.

\begin{table}[pos=H]
\caption{Fixed-weight baselines versus the learned policy across the Reynolds sweep ($75$ actions; windowed error against $\varepsilon=0.05\%$; static errors raw, policy errors common-mode filtered). Crashed entries give the action at which the solver aborted; all crashes occur in the same cell.}
\label{tab:tzhstatics}
\centering
\begin{tabular}{cllllll}
\hline
$Re_D$ & \multicolumn{2}{c}{static $(2.0,1.5)$} & \multicolumn{2}{c}{static $(2.5,2.0)$} & \multicolumn{2}{c}{PPO policy} \\
\hline
160 & \emph{crash} & action $5$   & $0.052\%$ & $37/75$ & $0.016\%$ & $0/75$ \\
180 & \emph{crash} &              & \emph{crash} & action $10$ & $0.020\%$ & $0/75$ \\
200 & $0.006\%$ & $0/75$ & \emph{crash} & action $39$ & $0.023\%$ & $2/75$ \\
220 & $0.007\%$ & $0/75$ & \emph{crash} & action $5$  & $0.027\%$ & $6/75$ \\
240 & $0.006\%$ & $0/75$ & $0.024\%$ & $8/75$  & $0.030\%$ & $12/75$ \\
260 & $0.007\%$ & $0/75$ & $0.019\%$ & $3/75$  & $0.036\%$ & $24/75$ \\
280 & $0.010\%$ & $0/75$ & $0.019\%$ & $4/75$  & $0.042\%$ & $29/75$ \\
300 & $0.012\%$ & $2/75$ & $0.022\%$ & $8/75$  & $0.045\%$ & $32/75$ \\
320 & $0.011\%$ & $2/75$ & $0.019\%$ & $8/75$  & $0.047\%$ & $33/75$ \\
\hline
survival & \multicolumn{2}{c}{$7/9$} & \multicolumn{2}{c}{$6/9$} & \multicolumn{2}{c}{$9/9$} \\
\hline
\end{tabular}
\end{table}

Across the sweep (Table~\ref{tab:tzhstatics}) the pattern sharpens into a trilemma between accuracy, economy, and survival. Wherever the accurate baseline $(2.0,1.5)$ survives, it beats the policy pointwise by a factor of three to five in mean error with near-zero violations. But it crashes at both low-Reynolds conditions: at $Re_D=160$ it fails within five actions, a condition the policy completes with the best result of the entire sweep ($0/75$). The cheap baseline $(2.5,2.0)$ crashes across the middle of the sweep ($Re_D=180$, $200$, $220$) yet survives at $160$; the survival map is non-monotonic in \emph{both} the weight and the Reynolds number, every crash occurs in the same cell, and nothing in the surviving runs' behavior indicates how close a run is to this stability limit. Mapping this landscape consumed seventeen baseline chains and five solver crashes: a calibration effort more expensive than it appears, and one that must be repeated, with crash risk, at every new operating condition. The learned policy is the only schedule in the comparison that completes all nine conditions, degrades gracefully where it degrades, and succeeds precisely where both baselines fail.

The comparison also resolves the role of the phase-locked modulation of Section~\ref{sec:phaselock}. On accuracy it is a liability: the modulation perturbs the mesh relative to the reference chain and costs the policy its pointwise-error comparison against every surviving static. Its function is survival. At $Re_D=160$ the static schedule frozen at the policy's \emph{own mean weights} crashes within five actions, while the policy, visiting the same weights on its shedding-locked cycle, completes all $75$. The periodic re-tightening of the thresholds evidently keeps this cell from accumulating the invalid state that kills the constant schedule. The learned modulation is thus best understood not as an accuracy optimization but as a stability-margin behavior that the accuracy-only reward selected for indirectly, through the crash-mediated censoring of training episodes (crashed episodes are discarded; schedules that survive train on). What the learned layer buys in this task is therefore neither pointwise accuracy nor minimum cost, but the only commodity no fixed weight in our comparison could offer: survival across the operating range.

\section{Case IV: engineering-scale dimensional transfer to a three-dimensional cylinder}\label{sec:case3}
The sweeps of Sections~\ref{sec:sweep1} and \ref{sec:tzhsweep} probed generalization along a single physical parameter. The final case stacks a different kind of shift: spatial dimension, discretization, boundary treatment, and parallel deployment, rather than a new flow regime. At $Re=100$ the circular-cylinder wake is spanwise invariant: the spanwise-periodic three-dimensional simulation reproduces the same two-dimensional shedding dynamics, and three-dimensional wake modes are not expected below $Re\approx190$~\citep{williamson1996vortex}. The case therefore asks whether the learned saving survives the numerical realization of the same physics at engineering scale---a deployment question---rather than whether it generalizes to three-dimensional flow physics; physical generalization across Reynolds number is assessed in Section~\ref{sec:sweep1}, and a genuinely three-dimensional regime is left to future work. The experiment answers the deployment question affirmatively, and more: the three-dimensional configuration is the first on which the Case~I policy faces a genuine cost lever (Section~\ref{sec:lever}), and the transferred schedule converts it into its largest saving.

\begin{figure}[pos=t]
\centering
\includegraphics{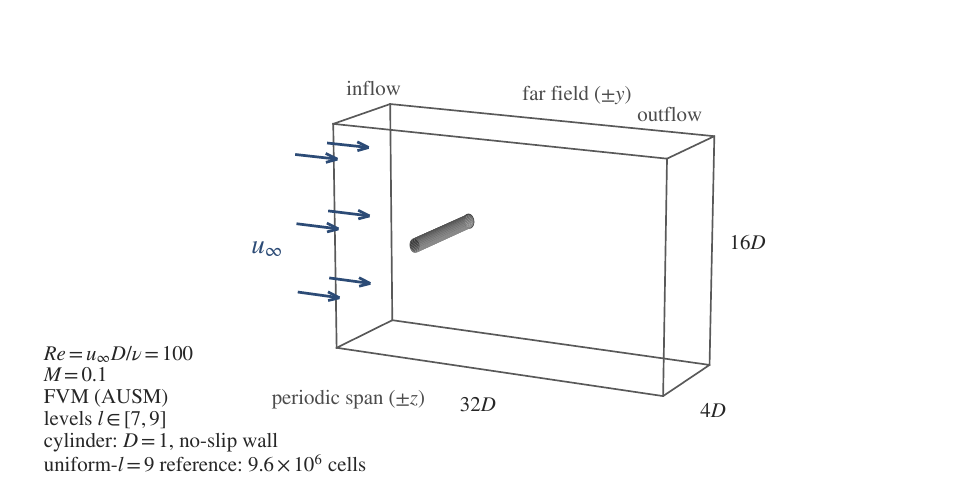}
\caption{Case IV setup: three-dimensional circular cylinder ($D=1$, no-slip wall) in a $32D\times16D\times4D$ domain ($8.1D$ upstream, $23.9D$ downstream, $\pm8D$ lateral, periodic span), inflow at $M=0.1$ and $Re=100$, finite-volume discretization with refinement levels $l\in[7,9]$; the uniform-$l=9$ reference mesh contains $9.6\times10^{6}$ cells. The wake is spanwise invariant at $Re=100$.}
\label{fig:case3setup}
\end{figure}

\subsection{Configuration}
The configuration is sketched in Figure~\ref{fig:case3setup}. The target is the spanwise-periodic circular cylinder at $Re=100$ and $M=0.1$, computed with the compressible finite-volume solver of Section~\ref{sec:fvm} on a cut-cell Cartesian mesh, the same solver family and adaptation pipeline used in production simulations, now in three dimensions. The domain spans $32D\times16D\times4D$ with periodic boundaries in the spanwise direction, resolved at a uniform ceiling level $l_{\max}=9$ ($\Delta x=D/16$). The uniformly refined reference chain comprises $9{,}555{,}904$ cells and was advanced over the full evaluation window on $128$ solver ranks to provide the drag reference of Eq.~\eqref{eq:error}. The adaptive chain, driven by the vorticity sensor plus the fixed near-wall interface band exactly as in Case~I, starts from a maximally refined adapted mesh of $9.3\times10^{5}$ cells, a $90\%$ reduction already realized by the baseline AMR before any learning enters. Unlike the single-level band of Case~I, the three-dimensional adaptation spans two refinement levels, so the sensor weight commands an order-of-magnitude larger admissible cell range: by the cost-lever criterion of Section~\ref{sec:lever}, this is the first configuration in which ``learned mesh saving'' is a meaningful claim for the transferred policy. The evaluation protocol is unchanged: $50$ actions of $400$ solver steps on the statistically developed wake, tolerance $\varepsilon=0.8\%$ on the windowed spanwise-averaged drag error against the uniform reference.

The policy under test is the Case~I PPO checkpoint, transferred with zero modification: frozen network weights, the frozen two-dimensional observation normalization, and the frozen POD probe layout of Section~\ref{sec:obs}, extended to three dimensions by placing the $35$ probes in the spanwise mid-plane. Nothing in the policy, the reward machinery, or the probe set was retrained or retuned for the three-dimensional flow. The near-static TD3 policy of Section~\ref{sec:case1} was transferred identically and serves as the conservative learned reference. A third comparator transfers the \emph{calibration} instead of the policy: the sweep-tuned optimal fixed weight $w=1.5$ of Section~\ref{sec:statictransfer}, applied unchanged under the identical evaluation protocol. This is the engineering alternative to learned scheduling, granted its full two-dimensional tuning without re-calibration.

\subsection{The savings survive the dimensional shift}
\begin{figure}[pos=H]
\centering
\includegraphics{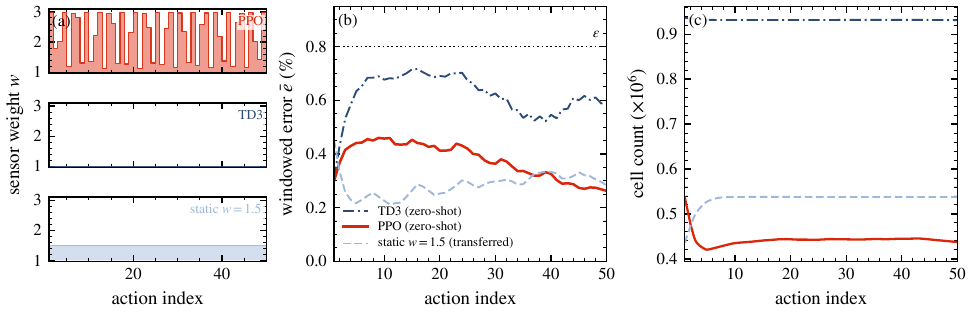}
\caption{Engineering-scale dimensional transfer (three-dimensional cylinder; spanwise-invariant flow at $Re=100$; $50$ actions; display smoothing per Appendix~\ref{app:stats}, $7/5/3$-action windows for the cell counts, actions unsmoothed). (a) Action schedule: the PPO policy's per-action weights sustain deep intermittent coarsening, the TD3 reference freezes at the refinement bound, and the transferred two-dimensionally tuned static holds $w=1.5$. (b) Windowed drag error against the tolerance (all three compliant on all $50$ actions). (c) Cell count from the solver-side (halo-free) accounting: the PPO schedule operates at a $53\%$ mean reduction relative to the adapted restart mesh, undercutting the transferred static calibration.}
\label{fig:c3dfv}
\end{figure}

\begin{figure}[pos=H]
\centering
\includegraphics{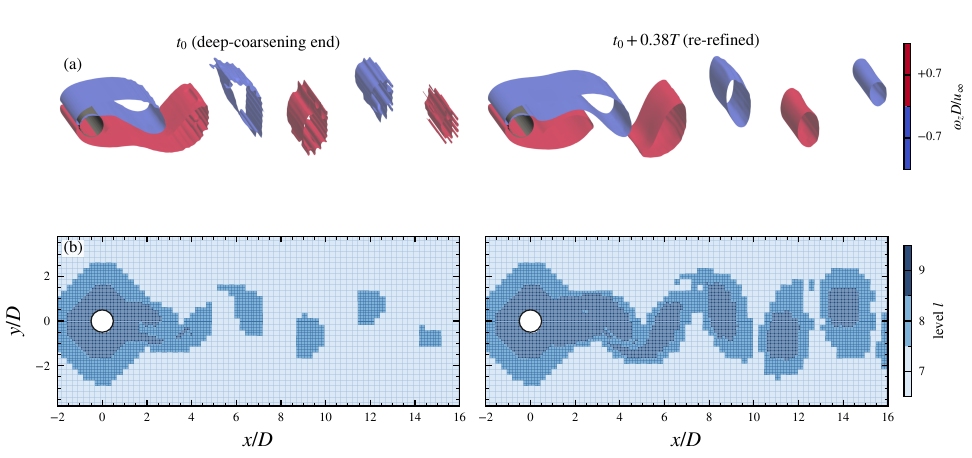}
\caption{Instantaneous flow field and adapted mesh at two instants of the deterministic transfer rollout, $0.38T$ apart ($T\approx1063$ steps, estimated from the spectral peak of the windowed lift series). (a)~Isosurfaces of spanwise vorticity $\omega_z D/u_\infty=+0.7$ (red) and $-0.7$ (blue) at the deep-coarsening end of action~8 ($t_0$, $3.3\times10^{5}$ cells) and at the re-refined end of action~9 ($t_0+0.38T$, $7.3\times10^{5}$ cells). Fields are reconstructed from the solver restart files, rasterized onto a uniform level-9 grid, and lightly smoothed for rendering. (b)~The corresponding adapted mesh in the $z=0$ plane, colored by refinement level: at the coarsened instant the level-9 region has retreated to the near wake, whereas after re-refinement the level-9 band again tracks the vortex cores far downstream.}
\label{fig:c3dfvfield}
\end{figure}

Figure~\ref{fig:c3dfv} summarizes the three transferred schedules. The PPO policy retains full mesh authority under the strongest distribution shift of this study: it sustains the intermittent-coarsening rhythm learned in two dimensions, now exercised over the deeper hierarchy. $48\%$ of the actions drive the weight above $w=2.5$ and $34\%$ return it below $1.5$, sweeping $w\in[1.13,2.99]$ with a mean of $2.22$. The mesh responds over the full admissible range: from the maximally refined $9.31\times10^{5}$ cells of the restart, the solver-side cell count (halo-free solver accounting) averages $4.39\times10^{5}$ over the rollout and reaches $3.24\times10^{5}$ at the deepest excursions. This is a $53\%$ mean reduction relative to the adapted starting mesh, on top of the $90\%$ already realized by the baseline AMR. The accuracy ledger shows this saving is not purchased with the tolerance: the windowed drag error never exceeds $0.584\%$ over all $50$ actions ($0/50$ violations, mean $0.379\%$), well inside the $0.8\%$ specification. Figure~\ref{fig:c3dfvfield} shows the flow-field counterpart of one such excursion: at the deep-coarsening end of action~8 the downstream rollers are resolved on visibly coarser cells (the corrugation of the vorticity isosurfaces is the local resolution made visible). $0.38T$ later, the re-refined level-9 band again carries smooth vortex cores far into the wake.

The conservative reference makes the same point by contrast. The transferred TD3 schedule freezes at the refinement bound ($w\in[1.0000,1.0003]$ throughout): it is equally compliant ($0/50$, mean windowed error $0.622\%$, maximum $0.770\%$) but forfeits the entire saving, holding $9.3\times10^{5}$ cells within $\pm1\%$ for the whole rollout. The two transfers bracket the behavioral envelope of tolerance-trained policies under severe shift: both protect the constraint, but only the actively modulating policy carries its saving across the dimensional gap. It does so precisely where the hierarchy is deep enough to reward it. That the windowed error of the coarsened rollout is simultaneously \emph{lower} than that of the maximally refined one underlines a point familiar from Section~\ref{sec:deploy}: against a uniform-mesh reference, maximal refinement of the adaptive band is not the accuracy optimum, and the learned schedule exploits this.

The transferred static calibration completes the comparison from the practitioner's side. The two-dimensionally tuned $w=1.5$ is fully compliant here as well ($0/50$, mean windowed error $0.281\%$, maximum $0.450\%$) and recovers much of the available saving, settling at $5.38\times10^{5}$ cells ($-42\%$). The zero-shot policy nevertheless dominates it on every cost axis: the settled static mesh carries $22\%$ more cells than the policy's rollout average ($5.38\times10^{5}$ against $4.39\times10^{5}$), and the complete $50$-action protocol costs the static $12\%$ more measured wall time at identical rank counts ($2385$\,s against $2138$\,s). The asymmetry of prerequisites sharpens the point. The static setting exists only because a per-weight calibration sweep (each run requiring reference access) located it at the two-dimensional training point, and nothing guaranteed in advance that this tuning would remain compliant across the dimensional shift. The policy required no calibration beyond the single reference run that defines the tolerance itself, no adjustment, and arrives cheaper. Where Case~I found a margin-backed static matching the policy on a flat cost lever (Section~\ref{sec:statictransfer}), the deep hierarchy reverses the verdict: once the admissible cell range is wide, a single transferred threshold leaves a systematic share of the savings unrealized. It must hold one weight for all flow states, while the policy re-coarsens whenever the instantaneous state allows it.

\section{Discussion}\label{sec:discussion}

\paragraph{Four cases, three constraints}
The four case studies expose the three constraints that bound tolerance-driven mesh scheduling. The \emph{temporal} constraint is the accuracy horizon of Section~\ref{sec:horizon}: the training episode must contain the delayed consequences of coarsening, otherwise the optimizer is shown a systematically optimistic error landscape; the airfoil adds the cost-side complement, whose episodes must also outlive the slow growth of the refined region itself (Section~\ref{sec:nacatest}). The \emph{accuracy} constraint is the tolerance itself, and the evaluations show it can be enforced robustly: zero violations over extended horizons in Case~I, $92\%$ in-tolerance steps at five times the trained horizon in Case~II, two violating actions in fifty in Case~III, and zero windowed violations in the engineering-scale dimensional transfer. The \emph{validity} constraint is the one the reward cannot see: the stability boundary of Section~\ref{sec:blindspot}, which parameter shift moves into the operating range unobserved, and whose cost the fixed-weight crash map of Section~\ref{sec:tzhstatics} makes explicit. The three constraints are ordered by visibility: the horizon is fixed by protocol design, the tolerance is observed through the reward, and the stability margin is observed by neither. The practical recipe is correspondingly layered: size the episode to the physics, let the barrier enforce the tolerance, and certify a stability envelope offline where operation beyond the training regime is anticipated.

\paragraph{A ladder of physical generalization and engineering transfer}
Ordering the transfer experiments by the magnitude of the shift yields a consistent ladder. Under mild parametric shift the policy \emph{adapts}: across the Case~I sweep the excursion schedule reorganizes with the flow, remains essentially compliant at both window edges, and the window boundary itself is predictable offline from the baseline bias curve. Under moderate shift the policy \emph{carries its margin}: the transonic schedule is Reynolds-invariant, overspending on the easy side and falling monotonically short on the hard side, with no self-flagging signature in the action statistics. The fixed-weight baselines of Section~\ref{sec:tzhstatics} show that this margin-carrying, unimpressive pointwise, is the decisive asset. Statics that beat the policy wherever they survive crash the solver at conditions the policy completes, so graceful monotone degradation is purchased exactly where fixed schedules fail catastrophically. Under the severe deployment shift the outcome depends on what was learned. The actively modulating policy \emph{carries its saving} across the dimensional and discretization gap of the engineering deployment: a $53\%$ saving at zero violations in Section~\ref{sec:case3}, its largest, delivered exactly where the refinement hierarchy is deepest, undercutting even the transferred sweep-tuned static threshold in both cells and wall time. The near-static schedules instead \emph{collapse conservatively} onto the refine-everything corner, forfeiting savings while preserving the constraint (the TD3 reference of Section~\ref{sec:case3}; the healthy transfers of Appendix~\ref{app:pinball}). This extreme rung is an engineering shift, not a physical one: the flow remains spanwise invariant at $Re=100$, so what transfers is the control behavior across solver realization and parallel scale, not across a new flow regime. The geometry transfer of Appendix~\ref{app:pinball} supplies the complementary physical shift: there the healthy policies collapse conservatively onto the refinement bound, so the exercise isolates the fail-safe direction rather than a savings claim.

Where collapse occurs, its direction is not accidental. The barrier term of Eq.~\eqref{eq:reward} is steep on one side of the optimum and nearly flat on the other, so any policy trained to its edge sits next to an asymmetric penalty landscape. When out-of-distribution observations inject uncertainty into the actor, the gradient geometry it has internalized pushes it toward the flat, compliant side. The single counterexample strengthens the reading: the one policy that collapsed to the \emph{unsafe} coarse side in the pinball transfer (Appendix~\ref{app:pinball}) is precisely the DDPG run whose critic pathology had already been flagged in-distribution. A deterministic pre-deployment rollout identifies such policies at negligible cost. The fail-safe direction of degradation is thus an emergent property of healthy tolerance-trained policies. It should be verified, not assumed, and the deterministic protocol of Section~\ref{sec:algo} is exactly that verification.

\paragraph{Limits of pointwise tolerance under chaotic dynamics}
A final boundary is set by the flow itself. Repeating transonic rollouts with identical weight schedules from identical restarts, differing only in domain partitioning, yields drag trajectories whose pointwise relative difference grows to $0.05$--$0.075\%$ after roughly forty actions. This is the deterministic-chaos decorrelation floor of the configuration, and it is of the same order as the $0.05\%$ tolerance itself. Pointwise error control against a reference trajectory is therefore meaningful only within a finite comparison horizon; beyond it, only statistical fidelity (mean loads, spectral peaks) is a well-posed target. The same reasoning justifies two protocol choices made throughout. The windowed error of Eq.~\eqref{eq:error} compares statistically stationary levels rather than phase-locked instants, and the long-horizon claims of this paper are stated as violation counts and force statistics rather than trajectory overlap. For the same reason, the transonic force signals were decontaminated of a domain-acoustic standing mode (period $\approx33{,}500$ steps, amplitude $\pm1\%$) that modulates policy and reference chains coherently. The identification and common-mode removal are documented in Appendix~\ref{app:stats}, and all filtered figures state the operation explicitly.

\paragraph{Why a learned policy rather than classical feedback control}
A single global weight invites a simpler proposal: close a classical feedback loop (integral control or extremum seeking) on the measured windowed error and regulate $w$ toward the tolerance. Three properties of the task resist this. First, the plant is slow and dead-timed. The error consequence of a coarsening act emerges only after the incubation period quantified in Section~\ref{sec:horizon}, and it is read through a windowed statistic on a signal whose chaotic decorrelation floor, measured above, approaches the tolerance itself. A feedback law on such a signal must be detuned toward quasi-static behavior, and in that limit it reproduces the fixed-weight schedules already benchmarked. On the airfoil those schedules have no compliant member short of the most expensive corner (Section~\ref{sec:nacafrontier}), so the quasi-static limit is not merely suboptimal but infeasible at the target tolerance. Second, the response surface is hostile to local search. Section~\ref{sec:tzhstatics} maps solver-fatal instability pockets distributed non-monotonically in the weight--Reynolds plane. Perturb-and-observe adaptation on the live solver, the operating principle of extremum seeking, therefore probes exactly the terrain in which the static sweep crashed five of seventeen chains. Third, and decisive for the savings, the learned policies act on flow-state information rather than on the error alone. The intermittent coarsening of Section~\ref{sec:deploy} and the phase-locked modulation of Section~\ref{sec:phaselock} release resolution in windows the flow state identifies as tolerant, \emph{before} any error signal could command it. The deep excursions from which the Case~IV saving is assembled are precisely the moves a quasi-steady error regulator cannot risk. Reinforcement learning is used here not as ornament but as the one framework that combines three requirements: delayed credit assignment over the incubation horizon, exploration confined to a training phase where a failed episode costs a restart rather than a production run, and a probe-conditioned policy that acts ahead of the error.

\paragraph{Limitations}
Six limitations bound the present conclusions. First, the agent schedules \emph{global} sensor weights, the knobs production AMR pipelines actually expose, rather than per-cell refinement decisions. This choice is what makes solver coupling and three-dimensional scale reachable, but it caps the attainable savings at what threshold scheduling can express; the cost-lever criterion of Section~\ref{sec:lever} should be applied before expecting learned savings on a new task. Second, both training and the windowed-error feedback used in evaluation require a one-time uniformly refined reference run per case; replacing the offline reference by online error estimators is the natural path to fully reference-free deployment. Third, the accuracy constraint is enforced on a single integral quantity, the drag; richer tolerance vectors (lift spectra, local probes) fit the same barrier construction but are untested here. Fourth, stability remains outside the reward; Section~\ref{sec:blindspot} argues for constrained-RL formulations or offline-certified weight envelopes as the principled remedy. Fifth, a surviving well-tuned fixed weight remains a strong pointwise-error baseline at its tuning point; the airfoil exhibits the complementary regime, where the static frontier collapses and no such baseline exists. The learned schedule's advantages (margin, survival, and transferred savings) are cross-condition properties, and the practitioner should choose accordingly. Sixth, the dimensional transfer is exercised at $Re=100$, where the cylinder wake is spanwise invariant. It certifies deployment across dimension, discretization, and parallel scale, not generalization to three-dimensional flow physics; a spanwise-unsteady regime above the three-dimensional transition is left to future work.

\section{Conclusions}\label{sec:conclusions}
This work formulated the dynamic scheduling of AMR sensor thresholds as a tolerance-constrained reinforcement-learning problem, coupled the agent non-intrusively to the production multiphysics solver m-AIA, and evaluated the resulting policies across discretizations, parameters, horizons, geometries, and spatial dimensions. The main findings are as follows.

In answer to the three questions of Section~\ref{sec:intro}: the first two findings address how the refinement strength can be scheduled with an explicit accuracy guarantee; the fourth maps the generalization boundaries and their offline predictability; and the third and fifth, together with the pinball fail-safe study of Appendix~\ref{app:pinball}, answer whether the learned saving transfers and how failure is directed.

\begin{enumerate}
\item The tolerance-constrained reward (softplus accuracy barrier, short error window, normalized cost) trains reliably where an exact-penalty hinge formulation does not (Appendix~\ref{app:run3}). It places the learned optimum at the intended plateau edge: the coarsest schedule satisfying the accuracy specification.
\item Enforcement is robust: the incompressible policy holds the tolerance with zero violations at three times its trained horizon, the airfoil policy sustains $92\%$ in-tolerance steps at five times its trained horizon, and the transonic policy reduces out-of-horizon violations from $25/50$ to $2/50$, at a $19\%$ cell saving, once the episode is extended past the error-incubation time of coarse meshes. The accuracy-horizon effect is a general protocol requirement for solver-in-the-loop learning, and the airfoil adds its cost-side complement: episodes must also outlive the growth of the refined region the cost is meant to track.
\item What learned scheduling buys is decided by the task, not by the algorithm, and systematically tuned fixed-weight baselines are required to see it. Where the cost lever is flat ($4\%$, Case~I), a margin-backed static matches the policy and the learned layer reduces to automatic margin discovery. Where the lever is substantial but static compliance collapses (the $1.3\times$ airfoil lever, Case~II, whose only compliant constant weight is its most expensive schedule), the benefit of the learned schedule then rests entirely on timing: it holds $92\%$ versus $7\%$ in-tolerance steps at the violating static's mean weight, at $2.4\%$ additional cost. Where the lever is real ($2.5\times$, Case~III), the comparison is an accuracy--economy--survival trilemma: tuned statics beat the policy pointwise wherever they survive, but crash the solver unpredictably, though always in the same cell, non-monotonically in both weight and Reynolds number. The learned schedule is the only one completing all nine conditions and wins outright where both baselines fail. Its phase-locked modulation, a pointwise-accuracy liability, is identified as the stability-margin behavior that keeps it alive.
\item Zero-shot generalization comes in two morphologies, a parametric window ($Re\in[70,110]$) and margin-based monotone degradation, with the window boundaries set by the inherent accuracy of the underlying meshes and therefore predictable offline. Accuracy-only rewards leave numerical stability unaccounted for, a gap visible in the fixed-weight crash map and in the bracketed stability threshold at $Re_D=180$, which argues for offline-certified weight envelopes or explicit stability constraints in deployment.
\item The learned saving survives the strongest deployment shift of the study. Transferred zero-shot from two to three dimensions at a $9.6$-million-cell engineering scale, where the flow remains spanwise invariant, the policy sustains its intermittent-coarsening schedule over the deeper refinement hierarchy and operates at $53\%$ fewer cells than the adapted starting mesh with zero tolerance violations: its largest saving, delivered exactly where the cost-lever criterion predicts it. A conservatively collapsed near-static policy transferred alongside is equally compliant but forfeits the entire saving. The transferred two-dimensionally tuned fixed weight, the strongest static alternative available without new calibration, stays compliant yet $22\%$ costlier in cells and $12\%$ in wall time. The deep hierarchy is where learned scheduling first strictly dominates every transferable baseline.
\end{enumerate}

Together these results support a deployment picture in which conventional AMR delivers the bulk of the savings ($60$--$91\%$ in the present cases) and the learned layer converts a hand-tuned static threshold into a specification-driven controller. The controller's value is concentrated where fixed thresholds are weakest: it discovers its own margin, survives across the operating range where tuned statics crash without warning, and converts deep refinement hierarchies into savings of roughly half the cells under zero-shot transfer, all without surrendering the tolerance. Where a stable fixed weight is already known and certified for a target condition, it remains a strong pointwise baseline; the learned layer is bought for the conditions where that knowledge does not exist or is expensive to obtain. Extending the action space toward spatially varying weights, replacing the offline reference by online error estimators, and folding stability margins explicitly into the constraint set are the natural next steps.

\section*{Acknowledgements}
This work was supported by the National Natural Science Foundation of China (Grant No. 52602671) and the National Natural Science Foundation of China Excellent Young Scientists Fund (Overseas).

\section*{CRediT authorship contribution statement}
\textbf{Yihan Tao:} Data curation, Writing -- original draft, Visualization, Validation, Software, Investigation, Methodology, Formal analysis. \textbf{Miro Gondrum:} Methodology, Software, Conceptualization, Validation. \textbf{Matthias Meinke:} Conceptualization, Methodology. \textbf{Jiaqing Kou:} Conceptualization, Methodology, Formal analysis, Data curation, Writing -- review \& editing, Project administration, Supervision.

\section*{Declaration of competing interest}
The authors declare that they have no known competing financial interests or personal relationships that could have appeared to influence the work reported in this paper.

\section*{Data availability}
The TAMR implementation, case configurations, solver property files, reference drag trajectories, and probe/normalization data are openly available at \url{https://github.com/rwth-tao/TAMR}. The m-AIA solver is openly available at \url{https://doi.org/10.5281/zenodo.13350586}. The restart and flow-field snapshots are generated with m-AIA and are available from the corresponding author upon reasonable request.

\appendix
\section{Training settings and multi-seed repetitions}\label{app:settings}
All agents share the network backbone and protocol of Section~\ref{sec:algo}; Table~\ref{tab:hyper} lists the algorithm hyperparameters of the incompressible campaign. The transonic campaign uses the identical settings except for the task-level quantities given in Section~\ref{sec:case2} (horizon $22$, actuation $600$ steps, two actions, tolerance $0.05\%$). The airfoil campaign of Section~\ref{sec:naca} likewise uses the identical settings with task-level quantities $30$ actions of $250$ steps, tolerance $3\%$, and a single seed per algorithm. DDPG shares the TD3 column without the twin-critic, target-smoothing, and delayed-update safeguards.

\begin{table}[pos=H]
\caption{Algorithm hyperparameters of the incompressible campaign.}
\label{tab:hyper}
\centering
\begin{tabular}{llll}
\hline
 & TD3 / DDPG & & PPO \\
\hline
actor / critic learning rate & $3\times10^{-4}$ & learning rate (annealed) & $3\times10^{-4}$ \\
replay buffer / batch & $1500$ / $128$ & minibatches / epochs per episode & $5$ / $5$ \\
update-to-data ratio & $2.0$ & clip radius $\epsilon_c$ & $0.1$ \\
critic-only warm-up & $900$ frames & GAE $\lambda_{\mathrm{GAE}}$ & $0.97$ \\
initial random frames & $300$ & entropy coefficient $c_H$ & $0.01$ \\
Polyak factor & $0.995$ & & \\
policy delay (TD3) & $2$ & & \\
target noise / clip (TD3) & $0.2$ / $0.5$ & & \\
exploration $\sigma$ (annealed) & $1.0\rightarrow0.1$ & & \\
\hline
\multicolumn{4}{l}{shared: $\gamma=0.99$, MLP $2\times256$ (Mish), horizon $25$, one batch $=$ one episode, Adam ($\epsilon=10^{-8}$)}\\
\hline
\end{tabular}
\end{table}

\begin{figure}[pos=H]
\centering
\includegraphics[width=\linewidth]{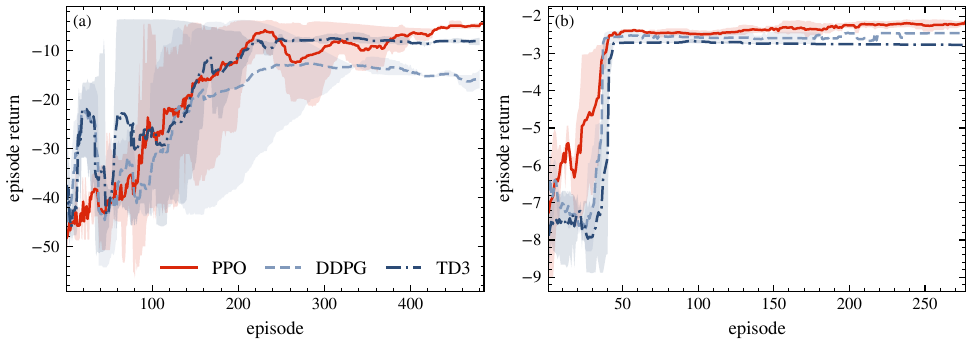}
\caption{Multi-seed training returns of the three algorithms, shown as the mean (bold) and min--max band over the three seeds ($15$-episode rolling medians). (a)~Incompressible campaign. (b)~Transonic campaign, where early-terminated seeds narrow the band (saturation collapses, Section~\ref{sec:case2}).}
\label{fig:seeds}
\end{figure}

\paragraph{Multi-seed repetitions}
Every algorithm of both campaigns was trained with three independent seeds ($42$--$44$) under otherwise identical settings. Figure~\ref{fig:seeds}(a) shows the incompressible training returns and the cross-seed spread; Figure~\ref{fig:seeds}(b) the transonic returns, where all nine runs reach the same plateau within about $50$ episodes and the early-terminated off-policy curves correspond to the saturation collapses discussed in Section~\ref{sec:case2}. Table~\ref{tab:re100seeds} lists the deterministic $50$-action evaluation of all nine incompressible policies. The matrix documents the seed-level variability of each algorithm and underlies the selection of the evaluation policies used in the main text (PPO seed~$44$; DDPG and TD3 seed~$42$).

\begin{table}[pos=H]
\caption{Deterministic $50$-action evaluation of all nine incompressible policies (windowed error against $\varepsilon=0.8\%$).}
\label{tab:re100seeds}
\centering
\begin{tabular}{llccccc}
\hline
Algorithm & Seed & $\langle\bar e\rangle$ & $\max\bar e$ & steps $\bar e>\varepsilon$ & $\langle w\rangle$ & $\langle c\rangle$ \\
\hline
TD3  & 42 & $0.38\%$ & $0.79\%$ & $0/50$  & $1.05$ & $1.045$ \\
     & 43 & $0.24\%$ & $0.79\%$ & $0/50$  & $1.43$ & $1.020$ \\
     & 44 & $0.18\%$ & $0.79\%$ & $0/50$  & $1.00$ & $1.049$ \\
DDPG & 42 & $0.33\%$ & $0.79\%$ & $0/50$  & $1.10$ & $1.041$ \\
     & 43 & $0.19\%$ & $0.79\%$ & $0/50$  & $1.02$ & $1.050$ \\
     & 44 & $0.32\%$ & $0.79\%$ & $0/50$  & $1.06$ & $1.044$ \\
PPO  & 42 & $3.56\%$ & $5.67\%$ & $42/50$ & $2.07$ & $0.983$ \\
     & 43 & $0.17\%$ & $0.79\%$ & $0/50$  & $1.07$ & $1.045$ \\
     & 44 & $0.30\%$ & $0.79\%$ & $0/50$  & $1.26$ & $1.030$ \\
\hline
\end{tabular}
\end{table}

\section{Solver settings per case}\label{app:solver}
Tables~\ref{tab:solver} and~\ref{tab:solverfv} disclose the solver-side configuration of the four main cases --- the two lattice Boltzmann cases in the former, the two finite-volume cases in the latter --- as specified in the run property files; the fluidic-pinball transfer case of Appendix~\ref{app:pinball} reuses the Case~I numerics unchanged, differing only in geometry, domain ($x/D\in[-10,30]$, $y/D\in[-10,10]$), and adaptation band ($10\leftrightarrow11$).

\begin{table}[pos=H]
\caption{Solver configuration of the lattice Boltzmann cases (values as set in the run property files).}
\label{tab:solver}
\centering
\small
\begin{tabular}{lll}
\hline
 & Case I (cylinder) & Case II (airfoil) \\
\hline
discretization & D2Q9 lattice Boltzmann & D2Q9 lattice Boltzmann \\
collision & BGK & BGK \\
wall treatment & interpolated bounce-back (Bouzidi) & interpolated bounce-back (Bouzidi) \\
refinement interface & Eitel-Amor & Eitel-Amor \\
time integration & LB stream--collide & LB stream--collide \\
$M$ & $0.1$ & $0.1$ \\
$Re$ (solver / on $D$) & $100$ / $100$ & $1000$ / $1000$ (on $c=8$) \\
domain & $40\,D$ box ($\times1.55$) & $33.75c\times15c$ box ($\times1.28$) \\
level range $l_{\min}\!\to\!l_{\max}$ & $9\to10$ & $10\to12$ (ref.: uniform $12$) \\
resolution at $l_{\max}$ & $16.5$ cells per $D$ & $94.8$ cells per $c$ \\
sensors (agent-facing) & vorticity & vorticity \\
adaptation interval & $100$ steps & $100$ steps \\
solver steps per action & $400$ & $250$ \\
far-field treatment & LB sponge ($10\,D$, $\sigma=0.2$) & LB sponge ($\sigma=0.2$, up to $1.25c$) \\
force sampling & every step & every step \\
solver ranks (train / eval) & $39$ & $40$ \\
\hline
\end{tabular}
\end{table}

\begin{table}[pos=H]
\caption{Solver configuration of the finite-volume cases (values as set in the run property files).}
\label{tab:solverfv}
\centering
\small
\begin{tabular}{lll}
\hline
 & Case III (transonic cylinder) & Case IV (3D cylinder) \\
\hline
discretization & finite volume, cut cell & finite volume, cut cell \\
convective flux & AUSM, central split ($\chi=0$) & AUSM ($\chi=0.5$ at interfaces) \\
wall treatment & cut cell & cut cell \\
viscous flux & five-point central & three-point central \\
time integration & 5-stage RK, CFL $0.25$ & 5-stage RK, CFL $1.0$ \\
RK coefficients & $(0.059,0.14,0.273,0.5,1)$ & $(0.25,\frac16,0.375,0.5,1)$ \\
$M$ & $0.85$ & $0.1$ \\
$Re$ (solver / on $D$) & $20$ / $240$ ($D=12\,L_{\mathrm{ref}}$) & $100$ / $100$ \\
domain & $140\,L_{\mathrm{ref}}$ box ($\times1.1$) & $32\times16\times4\,D$, $z$-periodic \\
level range $l_{\min}\!\to\!l_{\max}$ & $9\to11$ & $7\to9$ (ref.: uniform $9$) \\
resolution at $l_{\max}$ & --- & $16$ cells per $D$ \\
sensors (agent-facing) & vorticity $+$ pressure deriv. & interface $+$ vorticity \\
adaptation interval & $200$ steps & $100$ steps \\
solver steps per action & $600$ & $400$ \\
far-field treatment & sponge on cut-off bnd.\ ($\sigma=0.5$) & sponge ($\sigma=0.5$) \\
force sampling & every step & every step \\
solver ranks (train / eval) & $64$ / $23$--$24$ & $47$--$128$ \\
\hline
\end{tabular}
\end{table}

Two conventions require care when reproducing the cases. First, the transonic solver Reynolds number is defined on the unit reference length while the cylinder diameter spans $12$ reference units, so the physical $Re_D$ equals twelve times the property-file value ($Re=20\Rightarrow Re_D=240$; the Reynolds sweep scales this property accordingly), and all force coefficients read from the solver are divided by $D=12$ before comparison. Second, both FV cases determine the time step from the CFL condition (Eq.~\eqref{eq:cfl}); the transonic case uses the inflow-angle boundary condition of its reference configuration on the cut-off far-field boundaries, with the sponge attached to the same boundary set. Complete property files for every chain of every case (including the reference, adjustment, fixed-weight baseline, and bracketing chains of Sections~\ref{sec:statictransfer} and \ref{sec:tzhstatics}) are archived with the data.

\section{Computational cost}\label{app:cost}
All computations of this study (training, references, baselines, and evaluations) were performed on a single dual-socket node ($2\times$ AMD EPYC 9V94, $256$ cores, $755$\,GB RAM); no cluster-scale resources were used. The itemization below totals approximately $1.2\times10^{4}$ core-hours, with the single most expensive artifact being not the learning but the three-dimensional reference solution. All wall times are taken from run logs; campaigns sharing the node concurrently may carry a moderate slowdown relative to exclusive execution.

\paragraph{Training campaigns}
Table~\ref{tab:cost} lists every training campaign. Each environment transition costs one actuation block of solver steps plus the (negligible) agent update; the per-episode wall time therefore tracks the solver throughput anchors of the configurations: $\approx0.5$\,ms per step for the two-dimensional lattice Boltzmann chain on $39$ solver ranks, a few ms per step for the airfoil chain ($\approx4\times10^5$ cells) on $40$ ranks ($\approx21$\,s per $30$-action episode), $9.3$\,ms per step for the transonic finite-volume chain with dynamic load balancing on $64$ ranks, and $\approx0.1$\,s per step for the three-dimensional adaptive chain on $47$ ranks. The three-dimensional case requires \emph{no} training at all: its policy is the Case~I checkpoint transferred zero-shot. This is the central economy of the global-weight formulation: the expensive configuration is reached by inference, not by training.

\begin{table}[pos=H]
\caption{Training-campaign cost. Ranks are agent$+$solver; campaigns within a row ran concurrently on the shared node. All campaigns train all three algorithms from seed $42$; repetition rows add the further seeds (Appendix~\ref{app:settings}); the two Case~III campaigns differ in episode horizon ($10$ vs.\ $22$ actions).}
\label{tab:cost}
\centering
\begin{tabular}{lcccc}
\hline
Campaign & Episodes $\times$ actions $\times$ steps & Ranks & Per episode & Wall per campaign \\
\hline
Case I, main & $\approx\!480\times25\times400$ & $1+39$ & $\approx60$\,s & $7.5$--$8$\,h \\
Case I, reps & idem & $6\times(1+39)$ & --- & $\approx10$\,h \\
Case II, airfoil & $400$--$484\times30\times250$ & $3\times(1{+}40)$ & $\approx21$\,s & $\approx3$\,h each \\
Case III, first & $\le\!116\times10\times600$ & $1+64$ & $\approx2$\,min & $3$--$4$\,h \\
Case III, main & $146$--$194\times22\times600$ & $1+64$ & $1.5$--$2$\,min & $4$--$7$\,h \\
Case III, reps & idem & $1+64$ & idem & $4$--$7$\,h \\
Case IV & \multicolumn{4}{c}{no training (zero-shot transfer of the Case~I policy)} \\
\hline
\end{tabular}
\end{table}

\paragraph{Reference solutions}
The tolerance reward requires one uniformly refined reference trajectory per case (Section~\ref{sec:mdp}), a one-time cost that dominates everything else at scale. In Case~I the full per-Reynolds pipeline (grid generation, warm-up of both chains, $75$-window reference collection) costs $\approx20$\,min on $\approx100$ ranks, so the entire nine-condition reference set amounts to $\approx300$ core-hours. The Case~III reference and its horizon extensions are hour-scale runs on $64$ ranks. The Case~IV reference ($9.6$ million cells advanced through warm-up plus the $50$-window evaluation segment on $128$ ranks) consumed $\approx32$\,h of wall time ($\approx3{,}200$ core-hours), roughly two orders of magnitude above the adaptive chain it certifies. It is the costliest single artifact of the study and the clearest argument for replacing offline references by online error estimators in deployment. The airfoil case requires one uniformly refined $l=12$ reference chain ($4.56$ million cells advanced over the full $37{,}500$-step window on $40$ ranks), which dominates that case's one-time cost.

\paragraph{Baseline calibration and evaluation}
The fixed-weight baselines carry their own, usually unreported, cost. The Case~I static sweep is cheap ($7$ chains of $\approx25$\,s each), but the Case~III calibration map required $17$ chains of $45{,}800$ steps at $24$ ranks ($\approx20$\,min each, $\approx160$ core-hours in total), of which five terminated in solver crashes. This is precisely the per-condition calibration effort, reference chains included, that a transferable learned schedule amortizes. The airfoil statics are cheap by comparison: three $150$-action constant-weight chains of $\approx15$\,min each. Deterministic evaluation is comparatively inexpensive: a $50$-action rollout costs $15$--$25$\,s ($1+39$ ranks) in Case~I, the $150$-action airfoil protocol $\approx15$\,min ($1{+}40$ ranks), $5$--$10$\,min in Case~III, and $\approx36$\,min in Case~IV, so the complete nine-condition sweeps and multi-seed test matrices of this paper add only a few hundred core-hours combined.

\section{Ablation evidence for the reward safeguards}\label{app:run3}
\begin{figure}[pos=H]
\centering
\includegraphics[width=\linewidth]{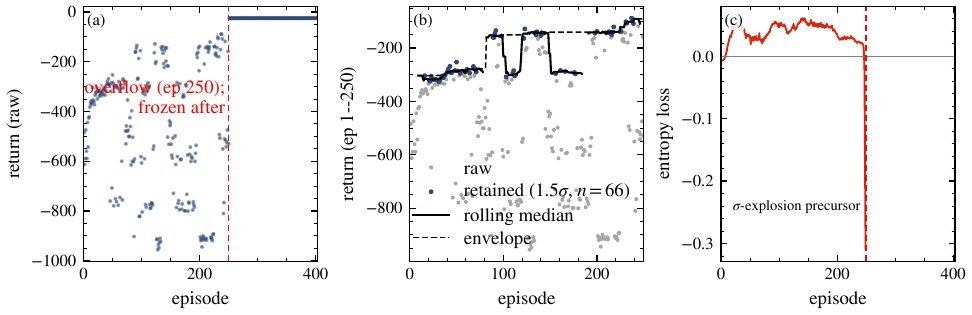}
\caption{Ablation campaign under the unsafeguarded hard-hinge reward: training curve with annotated outlier treatment, the $\sigma$-explosion precursor, and the post-overflow frozen-episode segment excluded from statistics.}
\label{fig:run3}
\end{figure}

The necessity of each safeguard in Eq.~\eqref{eq:reward} is established by removing them. This appendix documents a campaign trained with the unsafeguarded variant: hard hinge $\max(0,\bar e_t-\varepsilon)$, no penalty cap, no global rescaling. The run (Figure~\ref{fig:run3}) improves for roughly $350$ episodes and then terminates abruptly. The PPO policy standard deviation, inflated by the entropy bonus and not protected by a structural lower clamp in this variant, grows until the squashed actions saturate. Advantage estimates on the hinge discontinuity, whose slope jumps by $\lambda/\varepsilon$ exactly at the constraint boundary (the optimum the policy is converging to), produce gradient spikes, and the run ends in numerical overflow of the policy loss. Two artifacts of this run are methodologically relevant. First, after the overflow the training loop continues to log syntactically valid but \emph{frozen} episodes (bitwise-identical returns from a policy whose parameters have overflowed); such spurious episodes are detected by testing for exact return repetition and must be excluded before any curve statistics are computed. Second, the training curve shown applies an annotated outlier treatment ($1.5\sigma$ rolling criterion, marked in the figure), with the raw data retained in the archive. The three safeguards of Eq.~\eqref{eq:reward} (softplus edge of width $0.25\,\varepsilon$, penalty cap at $5$, global divisor), plus the structural lower clamp on the PPO policy standard deviation, eliminate this failure mode in all campaigns of the main text.

\section{Statistical and signal-processing methods}\label{app:stats}
\paragraph{Error metrics}
The instantaneous error $e_t$ of Eq.~\eqref{eq:error} is evaluated once per actuation at the window end; the windowed error $\bar e_t$ averages the last three values. All violation counts in this paper are computed on $\bar e_t$, consistently with the reward. The airfoil case replaces the three-value window by a $K=10$ block window: the mean of the last ten actuation-block drags is compared against the reference block means ($\approx2{,}500$ steps, one shedding period), which renders the statistic shedding-phase independent; every airfoil schedule, learned or static, and the reference are scored identically under this variant (Section~\ref{sec:nacasetup}). Window-indexed comparison against the reference chain is a comparison of statistically stationary levels: reference and policy chains are separate simulations whose shedding phases decorrelate regardless of the initial condition, so the phase-mismatch contribution (bounded by the force-oscillation amplitude, $0.3$--$0.4\%$ relative in the cases studied) is part of the tolerance budget by design, and tolerances were calibrated above this floor.

\paragraph{Spectral estimates}
Strouhal numbers are obtained from the force time series (sampled every solver step) by a periodogram with a parabolic interpolation of the logarithmic magnitude around the discrete peak, which removes the bin-quantization error that renders short-window estimates insensitive to mesh effects (Section~\ref{sec:case1}). Slow trends in force traces are displayed using a $201$-step centered rolling median; captions state wherever this smoothing is applied.

\paragraph{Display smoothing}
Error and cell-count traces in time-series figures are smoothed for display by cascaded anchored moving averages (window sequences of $5$ then $3$ actions, or $7/5/3$ where stated) whose window shrinks at the series start, so every trace begins at its raw first-window value; per-window values are spline-rendered where noted. Shaded bands are rolling min--max envelopes. Cell-count panels of the Reynolds-sweep figures are displayed as equalized-amplitude sinusoids at the dominant excursion frequency, with the true frequency, phase, and mean level preserved. All quantitative values in the text and tables are computed from the unprocessed series.

\paragraph{Domain-acoustic common mode}
The transonic force signals carry a slow oscillation (period $\approx33{,}500$ steps, amplitude $\pm1\%$) that modulates drag and lift coherently and appears identically in the uniformly refined reference chains, identifying it as a domain-acoustic standing mode rather than a mesh or policy effect. Quantitative comparisons remove this common mode from the policy and reference signals by identical narrow-band demodulation before errors are formed; display variants that rescale the reconstruction for visual uniformity are marked as such in their captions.

\paragraph{Chaotic decorrelation floor}
The pointwise comparison horizon of Section~\ref{sec:discussion} is quantified by duplicate rollouts: identical weight schedules, identical restart snapshots, differing only in the MPI partition count. The pointwise relative drag difference between such twins grows to $0.05$--$0.075\%$ after roughly $40$ actions in the transonic configuration, which bounds the horizon over which trajectory-wise error control is well posed.

\section{Crash forensics and engineering safeguards}\label{app:crash}
Solver-in-the-loop training is only practical if isolated failures do not destroy multi-day campaigns. The safeguards used here are reported as engineering results in their own right.
\begin{enumerate}
\item \emph{Crash-tolerant episode loop.} Every episode is an independent MPMD launch; networks, optimizers, and replay buffers persist through per-episode checkpoints. A crashed episode is discarded and training resumes from the last checkpoint, with a circuit breaker aborting the campaign after $25$ accumulated crashes. On resume, the exploration random state is re-derived from the training progress and process identity: a fixed seed would replay an identical exploration sequence onto the identical restart snapshot and silently collapse sample diversity.
\item \emph{Reproducible-crash forensics.} The $Re_D=180$ instability of Section~\ref{sec:blindspot} was diagnosed by exploiting determinism rather than fighting it: the crashed fixed-weight chains terminate at the same shear-layer cell across independent restart phases and partitions, which locates the failure, and a bisection over constant weight vectors isolated the stability threshold to the interval between $(1.5,1.2)$ (stable) and $(1.7,1.35)$ (unstable).
\item \emph{References at distant conditions.} Reference chains at Reynolds numbers far from the training point are initialized by a two-stage frozen-weight ladder (adapt at the source condition, freeze the mesh, jump the parameter, re-adapt after transients decay), which avoids the transient crashes that direct restarts at the target condition produce.
\item \emph{Restart hygiene.} Two operational invariants proved critical: the restart time step declared to the solver must match the snapshot's internal step (a mismatch silently executes a zero-step main loop and deadlocks the MPMD handshake), and output scratch memory must be sized for the largest solution write, which otherwise terminates multi-day runs at the first output after a restart.
\end{enumerate}

\section{Domain-independence test for Case III}\label{app:xldomain}
\begin{figure}[pos=H]
\centering
\includegraphics[width=0.82\linewidth]{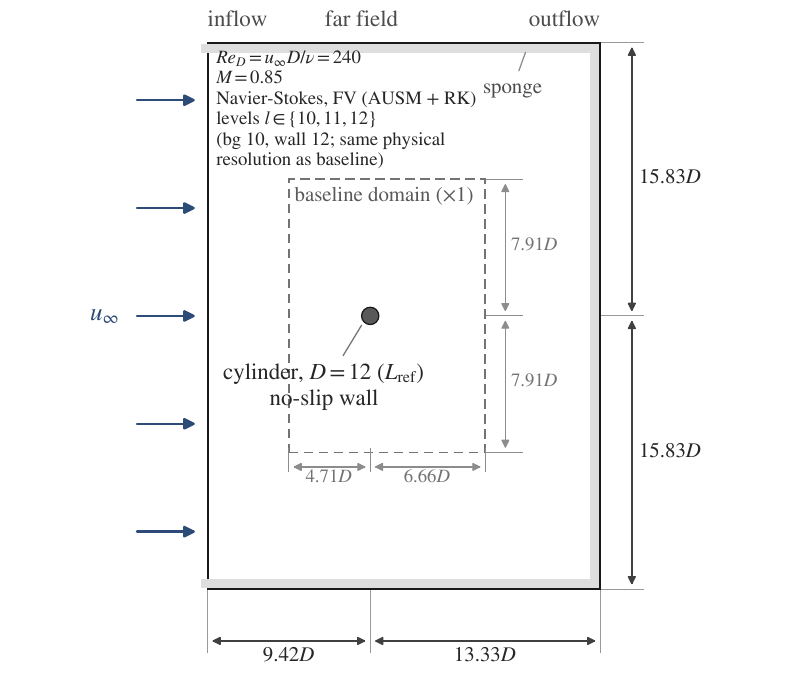}
\caption{Domain-independence configuration for Case~III: the main-text domain (dashed, $\times$1) inside the enlarged domain (solid, $\times$2 about the cylinder centre). All refinement levels are raised by one so every physical cell size is unchanged (background $l=10$, wall band $l=12$, adaptation band $10\leftrightarrow12\equiv$ physical $9\leftrightarrow11$); dimensions are cylinder-centre-to-wall distances in units of $D$ (baseline gray, enlarged black).}
\label{fig:xlsetup}
\end{figure}

All Case~III chains of the main text live in one fixed domain, so a policy that had learned the domain's specific acoustics or blockage rather than the flow would be indistinguishable from a successful one at the training point. This appendix repeats the reference chain and the deployed-policy evaluation on a domain enlarged by a factor of two about the cylinder centre (Figure~\ref{fig:xlsetup}). Every refinement level is raised by one --- background $l=10$, wall band $l=12$, adaptation band $10\leftrightarrow12$ --- so that all physical cell sizes are unchanged and the enlarged domain is resolved exactly as the original; the time step, set by the base level, is identical, and step counts map one-to-one between the domains. Solver binary, numerics, sponge treatment, and load balancing are those of the main-text chains. A fresh development run ($10^5$ steps, including the same inflow-angle ramp) is followed by a $w=(1,1)$ maximum-refinement-strength reference chain over the same window length as the main-text reference, from which the drag references are sampled at the actuation cadence.

The drag level itself is domain-independent at the resolution of the study: in the stationary window the reference chains give mean $\overline{C_d}=1.9401$ (main-text domain) versus $1.9485$ (enlarged), a shift of $+0.44\%$. The slow domain-acoustic oscillation of Section~\ref{sec:tzhsweep} changes character in the larger domain (the stationary-window drag standard deviation grows from $0.021$ to $0.106$), but the mean drag is unaffected.

\begin{figure}[pos=H]
\centering
\includegraphics[width=\linewidth]{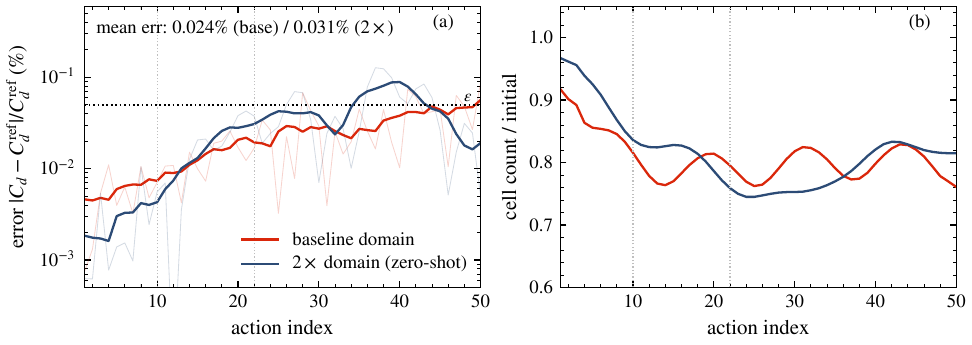}
\caption{Zero-shot domain transfer of the Case~III policy: $50$-action deterministic rollouts of the identical checkpoint on the main-text and enlarged domains (error traces: 7-action moving average bold, raw faint; display smoothing per Appendix~\ref{app:stats}). (a)~Windowed drag error against the domain's own reference; both domains sit at the $\varepsilon$ floor. (b)~Cell count relative to the initial mesh; the mesh saving is preserved.}
\label{fig:xltransfer}
\end{figure}

\begin{figure}[pos=H]
\centering
\includegraphics[width=0.4\linewidth]{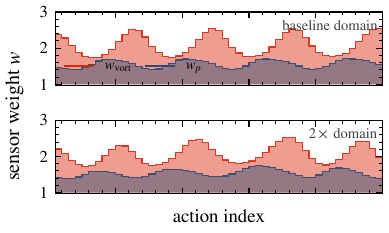}
\caption{Action trajectories of the transferred policy on the main-text domain (top) and the enlarged domain (bottom); red $w_\omega$, blue $w_p$. The shedding-phase-locked modulation of Section~\ref{sec:phaselock} reappears essentially unchanged.}
\label{fig:xlactions}
\end{figure}

\begin{figure}[pos=H]
\centering
\includegraphics[width=\linewidth]{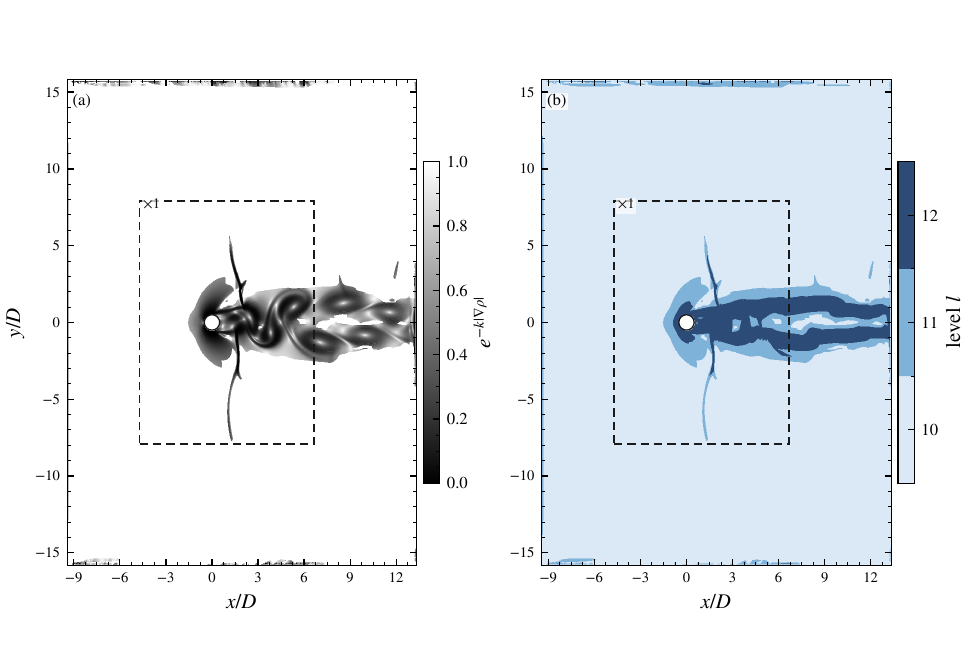}
\caption{Enlarged domain, end state of the transferred $50$-action rollout, full-domain view (dashed box: main-text $\times$1 domain). (a) Numerical schlieren $e^{-k|\nabla\rho|}$; (b) instantaneous refinement level ($l\in\{10,11,12\}\equiv$ physical $\{9,10,11\}$): the finest band tracks the bow shock, the separating shear layers, and the vortex cores as in the training domain (Figure~\ref{fig:case2field}), and follows the outward-propagating shock fronts across the enlarged far field, while $91\%$ of the domain area stays at background level. Leaf-cell-resolution rendering of a restart snapshot.}
\label{fig:xlfield}
\end{figure}

The deployed 22-action PPO policy of Section~\ref{sec:case2} was then evaluated zero-shot on the enlarged domain: $50$ deterministic actions from the domain's own reference restart, error referenced block-index-aligned to the domain's own $w=(1,1)$ chain, with the probe layout and every reward knob frozen to the training version. Table~\ref{tab:xldomain} and Figures~\ref{fig:xltransfer}--\ref{fig:xlfield} give the result. The transferred rollout is statistically indistinguishable from the in-domain one, and from the training-point row (a $75$-action evaluation) of Table~\ref{tab:tzhsweep}: the mean windowed error moves from $0.024\%$ to $0.031\%$, both at the $\varepsilon=0.05\%$ floor; the mean weights from $(2.09,1.56)$ to $(2.07,1.54)$; the relative cell count from $0.81$ to $0.82$; and the action trajectories are nearly coincident, the shedding-phase-locked modulation of Section~\ref{sec:phaselock} reappearing essentially unchanged. The policy's operating point --- error floor, cost plateau, and modulation schedule --- transfers intact, indicating that it encodes a response to the flow rather than to the domain boundaries.

Figure~\ref{fig:xlfield} renders the end state of the transferred rollout over the full enlarged domain. The refinement pattern is the informative part: the policy-controlled mesh holds the finest band ($l=12$) on the bow shock, the separating shear layers, and the vortex cores exactly as in the training domain (Figure~\ref{fig:case2field}), and follows the outward-propagating shock fronts across the enlarged far field wherever they go, while the bulk of the added volume --- the region outside the dashed $\times$1 box --- remains at the background level. The enlarged domain costs cells only where the flow actually lives.

\begin{table}[pos=H]
\caption{Zero-shot domain transfer of the Case~III policy ($50$ actions, $\varepsilon=0.05\%$, each domain against its own $w=(1,1)$ reference).}
\label{tab:xldomain}
\centering
\begin{tabular}{lcccccc}
\hline
Domain & $\langle\bar e\rangle$ & $\max\bar e$ & steps $\bar e>\varepsilon$ & $\langle w_\omega\rangle$ & $\langle w_p\rangle$ & $\langle c\rangle$ \\
\hline
main text ($\times$1) & $0.024\%$ & $0.087\%$ & $5/50$  & $2.09$ & $1.56$ & $0.81$ \\
enlarged ($\times$2)  & $0.031\%$ & $0.127\%$ & $12/50$ & $2.07$ & $1.54$ & $0.82$ \\
\hline
\end{tabular}
\end{table}

\section{Cross-geometry transfer: fluidic pinball}\label{app:pinball}
\begin{figure}[pos=H]
\centering
\includegraphics{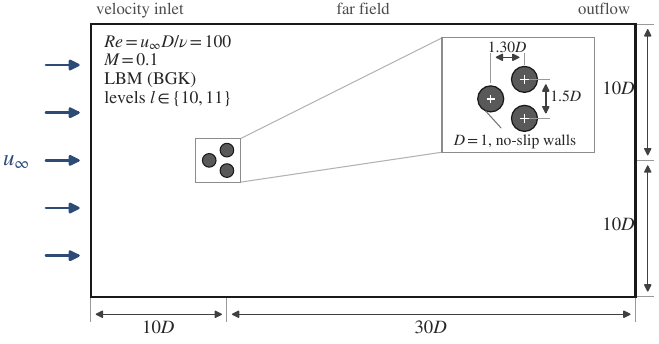}
\caption{Computational setup of the fluidic-pinball transfer case. Domain, boundary conditions, and numerics are those of Case~I (Figure~\ref{fig:case1setup}); the single cylinder is replaced by three cylinders of diameter $D$ in equilateral-triangle arrangement with side $1.5D$ (zoom inset): upstream center at $(-1.30,0)$, downstream pair at $(0,\pm0.75)$. Adaptation band $l\in\{10,11\}$, referenced to a uniform $l=11$ chain.}
\label{fig:pinballsetup}
\end{figure}

As a complement to the dimensional transfer of Section~\ref{sec:case3}, the Case~I policies were transferred zero-shot to a different \emph{geometry}: the fluidic pinball, three cylinders of diameter $D$ in triangular arrangement (upstream cylinder at $(-1.30,0)$, downstream pair at $(0,\pm0.75)$), at $Re=100$ with the lattice Boltzmann solver, adaptation band $10\leftrightarrow11$, and the Case~I tolerance machinery referenced to a uniformly refined $l=11$ chain. At this Reynolds number the confined pinball wake is convectively unstable: the near field is steady while perturbations amplify downstream into a waviness of the merged wake, so the AMR-relevant dynamics live in exactly the region the probe layout covers; the probe-placement pipeline of Section~\ref{sec:obs} transferred unchanged, with two probes displaced out of the enlarged solid region by its geometry gate. Figure~\ref{fig:pinballsetup} sketches the configuration.

\begin{figure}[pos=H]
\centering
\includegraphics[width=\linewidth]{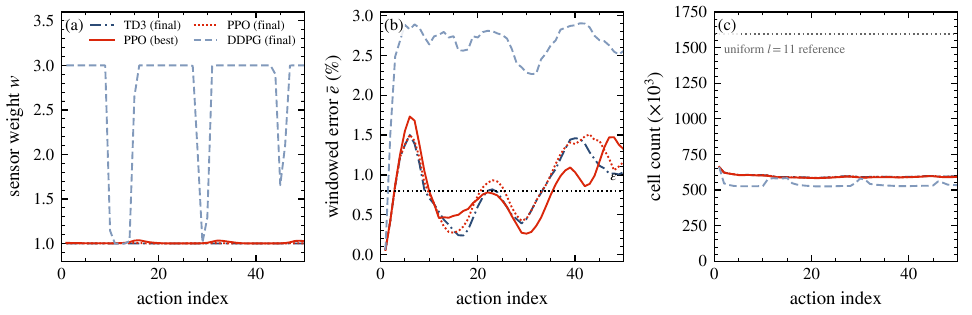}
\caption{Zero-shot geometry transfer to the fluidic pinball: action trajectories, windowed error, and cell counts of the four transferred policies. The healthy policies collapse onto the accuracy-preserving refine-everything corner; the pathological DDPG checkpoint collapses to the unsafe coarse side.}
\label{fig:pinball}
\end{figure}

Table~\ref{tab:pinball} and Figure~\ref{fig:pinball} summarize four transferred policies over $50$ deterministic actions. The three healthy checkpoints (TD3, PPO best, PPO final) reproduce the conservative collapse of the near-static transfer (cf.\ the TD3 reference of Section~\ref{sec:case3}): collapse onto the refinement bound $w\approx1$, mean windowed error at the inherent discretization floor of the configuration ($\approx0.84\%$, the static gap between the $10\leftrightarrow11$ band and the uniform $l=11$ reference), and mesh cost pinned at the refine-everything corner, which still represents a $63\%$ saving over the uniform reference ($5.97\times10^{5}$ vs.\ $1.60\times10^{6}$ cells), again delivered by the baseline AMR. The fourth checkpoint is the controlled exception: the DDPG policy whose critic pathology was already visible in-distribution (Section~\ref{sec:case1}) transfers onto the \emph{unsafe} coarse side ($\langle w\rangle=2.66$, mean error $2.64\%$, three times the tolerance), and its characteristic fixed-phase action event (a ninth-action excursion present in its cylinder rollouts) reappears at the same action index on the new geometry, identifying it as an internal clock behavior of the damaged policy rather than a flow response. The practical conclusion mirrors the main text: healthy tolerance-trained policies degrade conservatively across geometry shifts, pathological ones do not, and a single deterministic pre-deployment rollout distinguishes the two at negligible cost.

\begin{table}[pos=H]
\caption{Zero-shot geometry transfer to the fluidic pinball ($50$ actions, $\varepsilon=0.8\%$, reference: uniform $l=11$). The error floor of $\approx0.84\%$ is the inherent static discretization gap of the $10\leftrightarrow11$ band on this configuration.}
\label{tab:pinball}
\centering
\begin{tabular}{lccccc}
\hline
Policy & $\langle w\rangle$ & $\langle\bar e\rangle$ & $\max\bar e$ & cells & transfer mode \\
\hline
TD3 (final)  & $1.00$ & $0.84\%$ & $4.21\%$ & $5.97\times10^{5}$ & safe collapse (refine-everything corner) \\
PPO (best)   & $1.01$ & $0.83\%$ & $4.23\%$ & $5.95\times10^{5}$ & safe collapse \\
PPO (final)  & $1.00$ & $0.90\%$ & $4.22\%$ & $5.97\times10^{5}$ & safe collapse \\
DDPG (final) & $2.66$ & $2.64\%$ & $4.03\%$ & $5.42\times10^{5}$ & \emph{unsafe} collapse (coarse side) \\
\hline
\end{tabular}
\end{table}

\bibliographystyle{cas-model2-names}
\bibliography{references}

@book{anderson1995computational,
  author    = {Anderson, J. D.},
  title     = {Computational Fluid Dynamics: The Basics with Applications},
  publisher = {McGraw-Hill},
  address   = {New York},
  year      = {1995}
}

@book{lomax2001fundamentals,
  author    = {Lomax, H. and Pulliam, T. H. and Zingg, D. W.},
  title     = {Fundamentals of Computational Fluid Dynamics},
  publisher = {Springer},
  address   = {Berlin},
  year      = {2001}
}

@book{plewa2005adaptive,
  editor    = {Plewa, T. and Linde, T. and Weirs, V. G.},
  title     = {Adaptive Mesh Refinement: Theory and Applications},
  publisher = {Springer},
  address   = {Berlin},
  year      = {2005}
}

@article{berger1984adaptive,
  author  = {Berger, M. J. and Oliger, J.},
  title   = {Adaptive Mesh Refinement for Hyperbolic Partial Differential Equations},
  journal = {Journal of Computational Physics},
  volume  = {53},
  number  = {3},
  pages   = {484--512},
  year    = {1984}
}

@article{zhang2019amrex,
  author  = {Zhang, W. and Almgren, A. and Beckner, V. and others},
  title   = {AMReX: A Framework for Block-Structured Adaptive Mesh Refinement},
  journal = {The Journal of Open Source Software},
  volume  = {4},
  number  = {37},
  pages   = {1370},
  year    = {2019}
}

@article{babuska1978posteriori,
  author  = {Babu{\v s}ka, I. and Rheinboldt, W. C.},
  title   = {A-Posteriori Error Estimates for the Finite Element Method},
  journal = {International Journal for Numerical Methods in Engineering},
  volume  = {12},
  number  = {10},
  pages   = {1597--1615},
  year    = {1978},
  doi     = {10.1002/nme.1620121010}
}

@article{dwyer1980adaptive,
  author  = {Dwyer, H. A. and Kee, R. J. and Sanders, B. R.},
  title   = {Adaptive Grid Method for Problems in Fluid Mechanics and Heat Transfer},
  journal = {AIAA Journal},
  volume  = {18},
  number  = {10},
  pages   = {1205--1212},
  year    = {1980}
}

@incollection{orszag1979spectral,
  author    = {Orszag, S. A.},
  title     = {Spectral Methods for Problems in Complex Geometries},
  booktitle = {Numerical Methods for Partial Differential Equations},
  publisher = {Academic Press},
  pages    = {271--298},
  address   = {New York},
  year      = {1979}
}

@article{brackbill1982adaptive,
  author  = {Brackbill, J. U. and Saltzman, J. S.},
  title   = {Adaptive Zoning for Singular Problems in Two Dimensions},
  journal = {Journal of Computational Physics},
  volume  = {46},
  number  = {3},
  pages   = {342--368},
  year    = {1982}
}

@article{keppens2003adaptive,
  author  = {Keppens, R. and Nool, M. and T{\'o}th, G. and others},
  title   = {Adaptive Mesh Refinement for Conservative Systems: Multi-Dimensional Efficiency Evaluation},
  journal = {Computer Physics Communications},
  volume  = {153},
  number  = {3},
  pages   = {317--339},
  year    = {2003}
}

@article{brunton2020machine,
  author  = {Brunton, S. L. and Noack, B. R. and Koumoutsakos, P.},
  title   = {Machine Learning for Fluid Mechanics},
  journal = {Annual Review of Fluid Mechanics},
  volume  = {52},
  pages   = {477--508},
  year    = {2020}
}

@article{huergo2025reinforcement,
  author  = {Huergo, D. and De Frutos, M. and Jan{\'e}, E. and others},
  title   = {Reinforcement Learning for Anisotropic p-Adaptation and Error Estimation in High-Order Solvers},
  journal = {Journal of Computational Physics},
  volume  = {536},
  pages   = {114080},
  year    = {2025}
}

@article{zhu2025unstructured,
  author  = {Zhu, Y. and Zhao, S. and Zhou, Y. and others},
  title   = {An Unstructured Adaptive Mesh Refinement for Steady Flows Based on Physics-Informed Neural Networks},
  journal = {Journal of Computational Physics},
  volume  = {540},
  pages   = {114283},
  year    = {2025}
}

@inproceedings{obiolssales2023adarnet,
  author    = {Obiols-Sales, O. and Vishnu, A. and Malaya, N. and others},
  title     = {{ADARNet}: Deep Learning Predicts Adaptive Mesh Refinement},
  booktitle = {Proceedings of the 52nd International Conference on Parallel Processing},
  publisher = {ACM},
  address   = {New York},
  pages     = {524--534},
  year      = {2023}
}

@article{freymuth2023swarm,
  author  = {Freymuth, N. and Dahlinger, P. and W{\"u}rth, T. and others},
  title   = {Swarm Reinforcement Learning for Adaptive Mesh Refinement},
  journal = {Advances in Neural Information Processing Systems},
  volume  = {36},
  pages   = {73312--73347},
  year    = {2023}
}

@inproceedings{yang2023reinforcement,
  author    = {Yang, J. and Dzanic, T. and Petersen, B. and others},
  title     = {Reinforcement Learning for Adaptive Mesh Refinement},
  booktitle = {Proceedings of the International Conference on Artificial Intelligence and Statistics},
  publisher = {PMLR},
  pages     = {5997--6014},
  year      = {2023}
}

@misc{maia2024,
  author = {{Institute of Aerodynamics, RWTH Aachen University}},
  title  = {m-AIA},
  year   = {2024},
  howpublished = {\url{https://doi.org/10.5281/zenodo.13350586}}
}

@book{kruger2017lattice,
  author    = {Kr{\"u}ger, T. and Kusumaatmaja, H. and Kuzmin, A. and others},
  title     = {The Lattice Boltzmann Method: Principles and Practice},
  publisher = {Springer},
  address   = {Cham},
  year      = {2017}
}

@article{bhatnagar1954model,
  author  = {Bhatnagar, P. L. and Gross, E. P. and Krook, M.},
  title   = {A Model for Collision Processes in Gases. {I}. Small Amplitude Processes in Charged and Neutral One-Component Systems},
  journal = {Physical Review},
  volume  = {94},
  number  = {3},
  pages   = {511--525},
  year    = {1954}
}

@article{berger1989local,
  author  = {Berger, M. J. and Colella, P.},
  title   = {Local Adaptive Mesh Refinement for Shock Hydrodynamics},
  journal = {Journal of Computational Physics},
  volume  = {82},
  number  = {1},
  pages   = {64--84},
  year    = {1989}
}

@article{schulman2017proximal,
  author  = {Schulman, J. and Wolski, F. and Dhariwal, P. and others},
  title   = {Proximal Policy Optimization Algorithms},
  journal = {arXiv preprint arXiv:1707.06347},
  year    = {2017}
}

@article{schulman2015high,
  author  = {Schulman, J. and Moritz, P. and Levine, S. and others},
  title   = {High-Dimensional Continuous Control Using Generalized Advantage Estimation},
  journal = {arXiv preprint arXiv:1506.02438},
  year    = {2015}
}

@article{lagemann2026hydrogym,
  author  = {Lagemann, C. and Mokbel, S. and Gondrum, M. and others},
  title   = {The {HydroGym} Reinforcement Learning Platform for Fluid Dynamics},
  journal = {Nature},
  volume  = {657},
  pages   = {369--376},
  year    = {2026},
  doi     = {10.1038/s41586-026-10917-6}
}

@article{chen2022review,
  author  = {Chen, W. L. and Huang, Y. and Chen, C. and others},
  title   = {Review of Active Control of Circular Cylinder Flow},
  journal = {Ocean Engineering},
  volume  = {258},
  pages   = {111840},
  year    = {2022}
}

@article{liou1993flux,
  author  = {Liou, M.-S. and Steffen, C. J.},
  title   = {A New Flux Splitting Scheme},
  journal = {Journal of Computational Physics},
  volume  = {107},
  number  = {1},
  pages   = {23--39},
  year    = {1993}
}

@article{venkatakrishnan1995convergence,
  author  = {Venkatakrishnan, V.},
  title   = {Convergence to steady state solutions of the {E}uler equations on unstructured grids with limiters},
  journal = {Journal of Computational Physics},
  volume  = {118},
  pages   = {120--130},
  year    = {1995},
  doi     = {10.1006/jcph.1995.1084}
}

@article{geier2017cumulant,
  author  = {Geier, M. and Pasquali, A. and Sch{\"o}nherr, M.},
  title   = {Parametrization of the cumulant lattice {B}oltzmann method for fourth order accurate diffusion {P}art {I}: Derivation and validation},
  journal = {Journal of Computational Physics},
  volume  = {348},
  doi     = {10.1016/j.jcp.2017.05.040},
  pages   = {862--888},
  year    = {2017}
}

@article{kennedy2000lowstorage,
  author  = {Kennedy, Christopher A. and Carpenter, Mark H. and Lewis, Robert M.},
  title   = {Low-storage, explicit Runge--Kutta schemes for the compressible Navier--Stokes equations},
  journal = {Applied Numerical Mathematics},
  volume  = {35},
  number  = {3},
  pages   = {177--219},
  year    = {2000},
  doi     = {10.1016/S0168-9274(99)00141-5}
}

@article{nie2008galilean,
  author  = {Nie, X. B. and Shan, X. and Chen, H.},
  title   = {Galilean invariance of lattice Boltzmann models},
  journal = {Europhysics Letters},
  volume  = {81},
  number  = {3},
  pages   = {34005},
  year    = {2008},
  doi     = {10.1209/0295-5075/81/34005}
}

@techreport{slotnick2014cfd,
  author      = {Slotnick, J. and Khodadoust, A. and Alonso, J. and others},
  title       = {{CFD} Vision 2030 Study: A Path to Revolutionary Computational Aerosciences},
  institution = {NASA Langley Research Center},
  number      = {NASA/CR-2014-218178},
  year        = {2014}
}

@article{weller1998openfoam,
  author  = {Weller, H. G. and Tabor, G. and Jasak, H. and Fureby, C.},
  title   = {A Tensorial Approach to Computational Continuum Mechanics Using Object-Oriented Techniques},
  journal = {Computers in Physics},
  volume  = {12},
  number  = {6},
  pages   = {620--631},
  year    = {1998}
}

@article{economon2016su2,
  author  = {Economon, T. D. and Palacios, F. and Copeland, S. R. and Lukaczyk, T. W. and Alonso, J. J.},
  title   = {{SU2}: An Open-Source Suite for Multiphysics Simulation and Design},
  journal = {AIAA Journal},
  volume  = {54},
  number  = {3},
  pages   = {828--846},
  year    = {2016},
  doi     = {10.2514/1.J053813}
}

@article{raissi2019physics,
  author  = {Raissi, M. and Perdikaris, P. and Karniadakis, G. E.},
  title   = {Physics-Informed Neural Networks: A Deep Learning Framework for Solving Forward and Inverse Problems Involving Nonlinear Partial Differential Equations},
  journal = {Journal of Computational Physics},
  volume  = {378},
  pages   = {686--707},
  year    = {2019}
}

@article{lillicrap2016continuous,
  author  = {Lillicrap, T. P. and Hunt, J. J. and Pritzel, A. and others},
  title   = {Continuous Control with Deep Reinforcement Learning},
  journal = {arXiv preprint arXiv:1509.02971},
  year    = {2016}
}

@article{qian1992lattice,
  author  = {Qian, Y.-H. and d'Humi{\`e}res, D. and Lallemand, P.},
  title   = {Lattice {BGK} Models for {N}avier--{S}tokes Equation},
  journal = {Europhysics Letters},
  volume  = {17},
  number  = {6},
  pages   = {479--484},
  year    = {1992},
  doi     = {10.1209/0295-5075/17/6/001}
}

@article{chen1998lattice,
  author  = {Chen, S. and Doolen, G. D.},
  title   = {Lattice Boltzmann Method for Fluid Flows},
  journal = {Annual Review of Fluid Mechanics},
  volume  = {30},
  pages   = {329--364},
  year    = {1998}
}

@article{shan2006kinetic,
  author  = {Shan, X. and Yuan, X.-F. and Chen, H.},
  title   = {Kinetic Theory Representation of Hydrodynamics: A Way Beyond the {N}avier--{S}tokes Equation},
  journal = {Journal of Fluid Mechanics},
  volume  = {550},
  pages   = {413--441},
  year    = {2006}
}

@article{marie2009comparison,
  author  = {Mari{\'e}, S. and Ricot, D. and Sagaut, P.},
  title   = {Comparison Between Lattice {B}oltzmann Method and {N}avier--{S}tokes High Order Schemes for Compressible Aeroacoustics},
  journal = {Journal of Computational Physics},
  volume  = {228},
  number  = {4},
  pages   = {1056--1070},
  year    = {2009},
  doi     = {10.1016/j.jcp.2008.10.021}
}

@article{vanleer1979towards,
  author  = {van Leer, B.},
  title   = {Towards the Ultimate Conservative Difference Scheme. {V}. {A} Second Order Sequel to {G}odunov's Method},
  journal = {Journal of Computational Physics},
  volume  = {32},
  number  = {1},
  pages   = {101--136},
  year    = {1979},
  doi     = {10.1016/0021-9991(79)90145-1}
}

@article{khokhlov1998fully,
  author  = {Khokhlov, A. M.},
  title   = {Fully Threaded Tree Algorithms for Adaptive Refinement Fluid Dynamics Simulations},
  journal = {Journal of Computational Physics},
  volume  = {143},
  number  = {2},
  pages   = {519--543},
  year    = {1998}
}

@article{macneice2000paramesh,
  author  = {MacNeice, P. and Olson, K. M. and Mobarry, C. and de Fainchtein, R. and Packer, C.},
  title   = {{PARAMESH}: A Parallel Adaptive Mesh Refinement Community Toolkit},
  journal = {Computer Physics Communications},
  volume  = {126},
  number  = {3},
  pages   = {330--354},
  year    = {2000},
  doi     = {10.1016/S0010-4655(99)00501-9}
}

@article{burstedde2011p4est,
  author  = {Burstedde, C. and Wilcox, L. C. and Ghattas, O.},
  title   = {{p4est}: Scalable Algorithms for Parallel Adaptive Mesh Refinement on Forests of Octrees},
  journal = {SIAM Journal on Scientific Computing},
  volume  = {33},
  number  = {3},
  pages   = {1103--1133},
  year    = {2011},
  doi     = {10.1137/100791634}
}

@article{kochkov2021machine,
  author  = {Kochkov, D. and Smith, J. A. and Alieva, A. and Wang, Q. and Brenner, M. P. and Hoyer, S.},
  title   = {Machine Learning--Accelerated Computational Fluid Dynamics},
  journal = {Proceedings of the National Academy of Sciences},
  volume  = {118},
  number  = {21},
  pages   = {e2101784118},
  year    = {2021}
}

@article{rabault2019artificial,
  author  = {Rabault, J. and Kuchta, M. and Jensen, A. and R{\'e}glade, U. and Cerardi, N.},
  title   = {Artificial neural networks trained through deep reinforcement learning discover control strategies for active flow control},
  journal = {Journal of Fluid Mechanics},
  volume  = {865},
  doi     = {10.1017/jfm.2019.62},
  pages   = {281--302},
  year    = {2019}
}

@article{viquerat2022review,
  author  = {Viquerat, J. and Meliga, P. and Larcher, A. and Hachem, E.},
  title   = {A review on deep reinforcement learning for fluid mechanics: An update},
  journal = {Physics of Fluids},
  volume  = {34},
  number  = {11},
  pages   = {111301},
  doi     = {10.1063/5.0128446},
  year    = {2022}
}

@article{kirk2023survey,
  author  = {Kirk, R. and Zhang, A. and Grefenstette, E. and Rockt{\"a}schel, T.},
  title   = {A Survey of Zero-Shot Generalisation in Deep Reinforcement Learning},
  journal = {Journal of Artificial Intelligence Research},
  volume  = {76},
  pages   = {201--264},
  year    = {2023}
}

@inproceedings{tobin2017domain,
  author    = {Tobin, J. and Fong, R. and Ray, A. and Schneider, J. and Zaremba, W. and Abbeel, P.},
  title     = {Domain Randomization for Transferring Deep Neural Networks from Simulation to the Real World},
  booktitle = {Proceedings of the IEEE/RSJ International Conference on Intelligent Robots and Systems},
  publisher = {IEEE},
  address   = {Piscataway, NJ},
  pages     = {23--30},
  year      = {2017}
}

@article{foucart2023deep,
  author  = {Foucart, C. and Charous, A. and Lermusiaux, P. F. J.},
  title   = {Deep Reinforcement Learning for Adaptive Mesh Refinement},
  journal = {Journal of Computational Physics},
  volume  = {491},
  pages   = {112381},
  year    = {2023},
  doi     = {10.1016/j.jcp.2023.112381}
}

@article{tao2026rlamr,
  author  = {Tao, Yihan and Gondrum, Miro and Meinke, Matthias and Kou, Jiaqing},
  title   = {Reinforcement-Learning-Based Dynamic Adaptive Mesh Intelligent Refinement Method},
  journal = {Chinese Journal of Theoretical and Applied Mechanics},
  year    = {2026},
  note    = {in Chinese}
}

@article{manohar2018data,
  author  = {Manohar, K. and Brunton, B. W. and Kutz, J. N. and Brunton, S. L.},
  title   = {Data-driven sparse sensor placement for reconstruction: demonstrating the benefits of exploiting known patterns},
  journal = {IEEE Control Systems Magazine},
  volume  = {38},
  number  = {3},
  pages   = {63--86},
  year    = {2018}
}

@article{drmac2016qdeim,
  author  = {Drma{\v c}, Z. and Gugercin, S.},
  title   = {A new selection operator for the discrete empirical interpolation method---improved a priori error bound and extensions},
  journal = {SIAM Journal on Scientific Computing},
  volume  = {38},
  number  = {2},
  pages   = {A631--A648},
  year    = {2016}
}

@inproceedings{fujimoto2018addressing,
  author    = {Fujimoto, S. and van Hoof, H. and Meger, D.},
  title     = {Addressing function approximation error in actor-critic methods},
  booktitle = {Proceedings of the 35th International Conference on Machine Learning},
  volume    = {80},
  pages     = {1587--1596},
  year      = {2018}
}

@article{kang2027residual,
  author  = {Kang, J. and Oh, M. and Son, J. and Jeon, J. and Lee, S.},
  title   = {Heteroscedastic residual learning for dynamic adaptive mesh refinement in bluff-body wake flows},
  journal = {Journal of Computational Physics},
  volume  = {570},
  pages   = {115596},
  year    = {2027},
  doi     = {10.1016/j.jcp.2026.115596}
}

@article{yan2025crossdomain,
  author  = {Yan, L. and Wang, Q. and Hu, G. and Chen, W. and Noack, B. R.},
  title   = {Deep reinforcement cross-domain transfer learning of active flow control for three-dimensional bluff body flow},
  journal = {Journal of Computational Physics},
  volume  = {529},
  pages   = {113893},
  year    = {2025},
  doi     = {10.1016/j.jcp.2025.113893}
}

@article{tonti2025navigation,
  author  = {Tonti, F. and Rabault, J. and Vinuesa, R.},
  title   = {Navigation in a simplified urban flow through deep reinforcement learning},
  journal = {Journal of Computational Physics},
  volume  = {538},
  pages   = {114194},
  year    = {2025},
  doi     = {10.1016/j.jcp.2025.114194}
}

@article{williamson1996vortex,
  author  = {Williamson, C. H. K.},
  title   = {Vortex dynamics in the cylinder wake},
  journal = {Annual Review of Fluid Mechanics},
  volume  = {28},
  pages   = {477--539},
  year    = {1996},
  doi     = {10.1146/annurev.fl.28.010196.002401}
}

@article{eitel2013lattice,
  author  = {Eitel-Amor, G. and Meinke, M. and Schr{\"o}der, W.},
  title   = {A lattice-{B}oltzmann method with hierarchically refined meshes},
  journal = {Computers \& Fluids},
  volume  = {75},
  pages   = {127--139},
  year    = {2013},
  doi     = {10.1016/j.compfluid.2013.01.013}
}

@article{dupuis2003theory,
  author  = {Dupuis, A. and Chopard, B.},
  title   = {Theory and applications of an alternative lattice {B}oltzmann grid refinement algorithm},
  journal = {Physical Review E},
  volume  = {67},
  pages   = {066707},
  year    = {2003},
  doi     = {10.1103/PhysRevE.67.066707}
}

@article{bouzidi2001momentum,
  author  = {Bouzidi, M. and Firdaouss, M. and Lallemand, P.},
  title   = {Momentum transfer of a {B}oltzmann-lattice fluid with boundaries},
  journal = {Physics of Fluids},
  volume  = {13},
  number  = {11},
  pages   = {3452--3459},
  year    = {2001},
  doi     = {10.1063/1.1399290}
}

\end{document}